%% file: main.tex
\pdfoutput=1
\documentclass[aps,preprint,amsmath,amssymb,t1,10pt]{revtex4}

\usepackage{graphicx}
\usepackage{epstopdf}
\usepackage{xcolor}
\usepackage{slashed}
\usepackage{multirow}
\usepackage{booktabs} 
\usepackage{adjustbox}
\usepackage{rotating}
\usepackage{subcaption}
\usepackage{float}
\usepackage{makecell}
\usepackage{comment}

\usepackage{hyperref}
\definecolor{nicered}{rgb}{.7,.1,.1}
\definecolor{nicegreen}{rgb}{.1,.5,.1}
\definecolor{darkblue}{rgb}{0,0,.5}
\hypersetup{colorlinks, citecolor=nicegreen,linkcolor=nicered, urlcolor=darkblue}

\def\ttt#1{\texttt{\small #1}}

\newcommand{\gaga}{\gamma\gamma}

\newcommand{\sqrts}{\!\sqrt{s}}

\newcommand{\sqrtsnn}{\!\sqrt{s_{_\text{NN}}}}

\newcommand{\pT}{p_\text{T}}

\providecommand{\mgg}{m_{\gaga}}

\newcommand{\LumiInt}{\mathcal{L}_{\mathrm{int}}}

\newcommand{\madgraph}{\textsc{MadGraph5\_aMC@NLO}}
\newcommand{\mgshort}{\textsc{MG5\_aMC}}
\newcommand{\gammaUPC}{\ttt{gamma-UPC}}
\newcommand{\delphes}{\ttt{DELPHES}}
\newcommand{\superchic}{\textsc{Superchic}}

\usepackage{xspace}

\newcommand*{\cm}{c.m.\@\xspace}

\date{October 2025}

\begin{document}

\draft
\title{Bounds on anomalous neutral quartic gauge couplings via\\ light-by-light scattering in ultraperipheral p-p, p-Pb, and Pb-Pb\\ collisions at the LHC and FCC-hh}
\author{M. Tekin}
\email[]{wustafaatekin@gmail.com}
\affiliation{Department of Physics, Bolu Abant Izzet Baysal University, 14280, Bolu, T\"{u}rkiye}
\author{A. Senol}
\email[Corresponding author: ]{senol\_a@ibu.edu.tr}
\affiliation{Department of Physics, Bolu Abant Izzet Baysal University, 14280, Bolu, T\"{u}rkiye}
\author{H. Denizli}
\email[]{denizli\_h@ibu.edu.tr}
\affiliation{Department of Physics, Bolu Abant Izzet Baysal University, 14280, Bolu, T\"{u}rkiye}
\author{M. K{\"o}ksal}
\email[]{mkoksal@cumhuriyet.edu.tr}
\affiliation{Department of Physics, Sivas Cumhuriyet University, 58140, Sivas, T\"{u}rkiye}
\affiliation{Sivas Cumhuriyet University Nanophotonics Application and Research Center (CUNAM), 58140, Sivas, T\"{u}rkiye}
\author{David d'Enterria}
\email[ ]{david.denterria@cern.ch}
\affiliation{CERN, EP Department, Geneva, Switzerland}

\begin{abstract}
\vspace{0.5cm}
We study the potential of ultraperipheral collisions (UPCs) of protons (p) and lead ions (Pb) at the high-luminosity phase of the CERN Large Hadron Collider (HL-LHC) as well as at the Future Circular Collider (FCC-hh) to constrain anomalous neutral quartic gauge couplings (aQGCs) through light-by-light (LbL) scattering, $\gaga\to\gaga$. Possible deviations from the Standard Model (SM) are parametrized using a dimension-8 effective Lagrangian with two independent four-photon couplings, $\zeta_1$ and $\zeta_2$. Exclusive diphoton production in p-p, p-Pb, and Pb-Pb collisions is simulated using \gammaUPC\ photon fluxes interfaced with \madgraph, while detector response effects are accounted for through parametrized simulations. By exploiting the diphoton invariant mass and acoplanarity, together with the forward-proton acceptance in  p-p collisions, we derive expected $95\%$ confidence-level limits and $3\sigma$ (evidence) and $5\sigma$ (discovery) reaches in the $(\zeta_1,\zeta_2)$ plane. We also translate these results into bounds on the conventional dimension-8 $f_{T,i}/\Lambda^4$ coefficients. The strongest sensitivity is obtained for the process $\rm pp\to p\,\gaga\,p$, with expected one-parameter limits of $|\zeta_1|<1.4\times10^{-3}$~TeV$^{-4}$ and $|\zeta_2|<3.0\times10^{-3}$~TeV$^{-4}$ at the HL-LHC and $|\zeta_1|<2.7\times10^{-6}$~TeV$^{-4}$ and $|\zeta_2|<5.6\times10^{-6}$~TeV$^{-4}$ at the FCC-hh. These correspond to improvements over the current LHC limits by factors of up to $50$ and $3\times10^{4}$, respectively.
\end{abstract}

\date{\today}
\maketitle

\tableofcontents

\section{Introduction}
\label{sec:introduction}

Gauge-boson self-interactions provide a stringent test of the
non-Abelian structure of the Standard Model (SM) and a sensitive probe
of physics beyond the SM (BSM). Triple and quartic gauge couplings
have been studied extensively at high-energy colliders, with
particular emphasis on processes involving charged electroweak gauge
bosons. Interactions among neutral gauge bosons ($\gamma$, $Z$), by
contrast, remain 
less constrained experimentally~\cite{CMS:2021jji,Chapon:2009hh}. 
Since the SM contains no tree-level four-photon vertex, photon-photon
scattering is well suited to isolating BSM modifications of the
electromagnetic gauge sector~\cite{dEnterria:2013zqi}.

Light-by-light (LbL) scattering, $\gaga\to\gaga$, is
forbidden at tree level in quantum electrodynamics (QED) and proceeds
in the SM only through loops of charged particles, namely charged
fermions and, at sufficiently high energies, the W boson. Its
loop-induced nature results in small cross sections but also in a
theoretically clean prediction. The corresponding amplitudes have been
studied since the early days of QED~\cite{Euler:1935zz,Heisenberg:1936nmg,Karplus:1950zz},
and higher-order QCD and QED corrections have been computed more
recently~\cite{Bern:2001dg,Bardin:2009gq,AH:2023kor,AH:2023ewe,Bondarenko:2024qee,Shao:2025bma,AbdulHameed:2026utd,Bargiela:2026tcn}.
Any additional virtual contribution to the $\gaga\to\gaga$
amplitude would therefore manifest itself as a deviation from a
precisely known SM expectation. In particular, heavy charged states can generate 
effective four-photon interactions when integrated out, while new resonant 
states can contribute directly to the LbL process, making LbL scattering 
a sensitive probe of a wide variety of BSM 
scenarios~\cite{Jikia:1993tc,Cheung:1999ja,Davoudiasl:1999di,dEnterria:2013zqi,Fichet:2014uka,Knapen:2016moh,Ellis:2017edi,Baldenegro:2018hng,Inan:2020gfu,Horvat:2020ycy,dEnterria:2021ljz,Haring:2022sdp,dEnterria:2022sut,dEnterria:2023npy,RebelloTeles:2023uig,Inan:2025kmr,Mitsou:2026gvp}.

In  ultraperipheral collisions (UPCs) at colliders, the impact parameter exceeds
the sum of the radii of the colliding hadrons, suppressing hadronic interactions 
while allowing the intense electromagnetic fields of the charged beams to act as 
sources of quasireal photons~\cite{Baltz:2007kq}, thereby providing a unique 
opportunity to study a broad range of photon-photon processes~\cite{Shao:2022cly}.
The experimental accessibility of LbL scattering at hadron colliders
through UPCs was demonstrated in
Ref.~\cite{dEnterria:2013zqi}.  Within the equivalent photon approximation
(EPA)~\cite{vonWeizsacker:1934nji,Williams:1934ad}, such collisions can
be described in terms of photon-photon interactions with known $\gamma$
fluxes~\cite{Brodsky:1971ud,Budnev:1975poe}. Since the photon flux of a
nucleus of charge $Z$ scales roughly as $Z^2$, the two-photon luminosity in
Pb-Pb collisions is enhanced by a factor $Z^4\approx4.5\times10^{7}$
with respect to p-p collisions. This enhancement enabled the first
evidence for, and subsequent observation of, LbL scattering in Pb-Pb
UPCs by the ATLAS and CMS
Collaborations~\cite{ATLAS:2017fur,CMS:2018erd,ATLAS:2019azn,CMS:2024bnt}.
More recently, the CMS+TOTEM and ATLAS Collaborations have extended
these studies to high-mass exclusive diphoton production in p-p
collisions with tagged forward protons in the PPS~\cite{CMS:2021ncv} or AFP~\cite{ATLAS:2016lsc} detectors inside the LHC tunnel at about 200~m from the interaction point, 
thereby gaining direct access to the high-energy regime of the process~\cite{TOTEM:2021zxa,TOTEM:2023ewz,ATLAS:2023zfc}. 
  
The aforementioned measurements demonstrate that photon-photon collisions in UPCs can be
used not only to test SM predictions, but also to search for small
anomalous contributions to the four-photon interaction. A model-independent description of deviations due to anomalous quartic gauge couplings (aQGCs) is provided by effective field theory (EFT). Assuming that the new states responsible for the deviation are heavy compared with the probed energy scale and
contribute only through virtual exchanges, their low-energy effects can
be encoded in higher-dimensional operators. For the
$\gaga\to\gaga$ process, the leading effects are
described by two independent dimension-8 four-photon
couplings~\cite{Gupta:2011be,Fichet:2014uka} in the effective
Lagrangian
\begin{equation}
\mathcal{L}_{4\gamma}
=
\zeta_1
F_{\mu\nu}F^{\mu\nu}
F_{\rho\sigma}F^{\rho\sigma}
+
\zeta_2
F_{\mu\nu}F^{\nu\rho}
F_{\rho\lambda}F^{\lambda\mu},
\label{eq:intro_L4gamma}
\end{equation}
where $F_{\mu\nu}$ is the electromagnetic field-strength tensor. The
couplings $\zeta_1$ and $\zeta_2$ have mass dimension $-4$ and
parametrize genuine four-photon contact interactions, providing a
description of a broad class of BSM scenarios without committing to a
specific ultraviolet completion. Because the induced amplitude grows
with the $\gaga$ center-of-mass (\cm) energy, the high-mass region of
the diphoton spectrum is particularly sensitive to these
couplings~\cite{Fichet:2014uka,Baldenegro:2018hng}. The most stringent
experimental constraints to date have been obtained by the CMS and
TOTEM Collaborations from exclusive diphoton production with tagged
protons, $|\zeta_1|<0.073$~TeV$^{-4}$ and
$|\zeta_2|<0.15$~TeV$^{-4}$ at $95\%$ confidence level (CL)~\cite{TOTEM:2023ewz}.

The sensitivity of a given diphoton final state to $\zeta_1$ and $\zeta_2$ depends on the photon flux, the accessible photon-photon \cm\ energy, and the integrated
luminosity. Lead-lead (Pb-Pb) collisions benefit from the large coherent photon flux of the lead nucleus, but the larger nuclear radius (which reduces the energy of the coherent photon emission) and the lower beam energy per nucleon and integrated luminosity limit the photon-photon \cm\ energy reach. Proton-proton (p-p) collisions offer much harder photon spectra and integrated luminosities larger by several orders of magnitude, at the price of a smaller photon flux. The p-Pb configuration lies in between, combining the enhanced photon flux of the lead nucleus with the harder photon spectrum of the proton. Comparing the three collision systems within a common framework makes
it possible to identify the most favorable collider configuration for searches for  neutral aQGCs.

Such a comparison can be carried out for the high-energy and
high-luminosity programs envisaged at the CERN HL-LHC and Future Circular hadron-hadron Collider (FCC-hh). The HL-LHC will operate at a p-p \cm\ energy of
$\sqrts=14$~TeV integrating a luminosity of up to $\LumiInt = 3$~ab$^{-1}$ per ATLAS/CMS experiment~\cite{ATLAS:2025eii}, while the FCC-hh was originally designed for $\sqrts=100$~TeV and $\LumiInt = 20$~ab$^{-1}$ for two general-purpose experiments~\cite{FCC:2018vvp}. In this work, we adopt the nominal energy of about $85$~TeV considered in the latest feasibility study~\cite{FCC:2025lpp}. The beam parameters and integrated luminosities of the six configurations considered are summarized in
Table~\ref{tab:system_summary}. For p-Pb collisions at the HL-LHC, we assume an integrated luminosity of $\LumiInt=10$~pb$^{-1}$, ten times the original nominal value, in line with the proposed high-luminosity proton-nucleus program for the machine~\cite{dEnterria:2025jgm}. The maximum photon-photon \cm\ energy
ranges from about $160$~GeV in Pb-Pb collisions at the HL-LHC to about
$30$~TeV in p-p collisions at the FCC-hh, allowing the sensitivity to
$\zeta_1$ and $\zeta_2$ to be studied over more than two orders of
magnitude in energy while retaining the characteristic features of
each collision mode.

\begin{table}[htpb!]
\begin{ruledtabular}
\caption{Summary of the kinematic and luminosity parameters relevant for  Pb-Pb, p-Pb, and p-p UPCs at the HL-LHC and FCC-hh. Shown are the nucleon-nucleon \cm\ energy ($\sqrtsnn$), integrated luminosity ($\LumiInt$), beam energies, Lorentz boost factor ($\gamma_\mathrm{L}$), effective charge radius ($R_A$), maximum photon energy ($E_{\gamma}^{\max}$), and maximum photon-photon \cm\ energy ($\sqrt{s_{\gaga}^{\max}}$).
}
\label{tab:system_summary}
\begin{tabular}{clccccccc}
 & System  & $\sqrtsnn$ & $\LumiInt$ & $E_\text{beam1}$+$E_\text{beam2}$ & $\gamma_\mathrm{L}$ & $R_A$ (fm) & $E_{\gamma}^{\max}$ & $\sqrt{s_{\gaga}^{\max}}$\\\hline
 & Pb-Pb & 5.52 TeV & 20 nb$^{-1}$ & 2.76+2.76 TeV & 2960 & 7.1 & 80 GeV & 160 GeV\\
HL-LHC & p-Pb & 8.8 TeV & 10 pb$^{-1}$  & 7.0+2.76 TeV & 7450,2960 & 0.7, 7.1 & 2.45  TeV, 130 GeV & 2.6 TeV\\
 & p-p & 14 TeV & 6 ab$^{-1}$ & 7.0 +7.0 TeV & 7450 & 0.7  & 2.45 TeV & 4.5 TeV\\\hline
 & Pb-Pb & 33.5 TeV & 110 nb$^{-1}$ & 16.75 + 16.75 TeV & 21 100 & 7.1 & 600 GeV & 1.2 TeV\\
FCC-hh & p-Pb & 53.4 TeV & 29 pb$^{-1}$ & 42.5 + 16.75 TeV & 53300, 21100 & 0.7,7.1 & 15.2 TeV, 600 GeV & 15.8 TeV\\
 & p-p & 85 TeV & 30 ab$^{-1}$ & 42.5 + 42.5 TeV & 53300 & 0.7 & 15.2 TeV & 30.5 TeV\\
\end{tabular}
\end{ruledtabular}
\end{table}

\begin{figure}[htbp]
\centering
\includegraphics[scale=0.25]{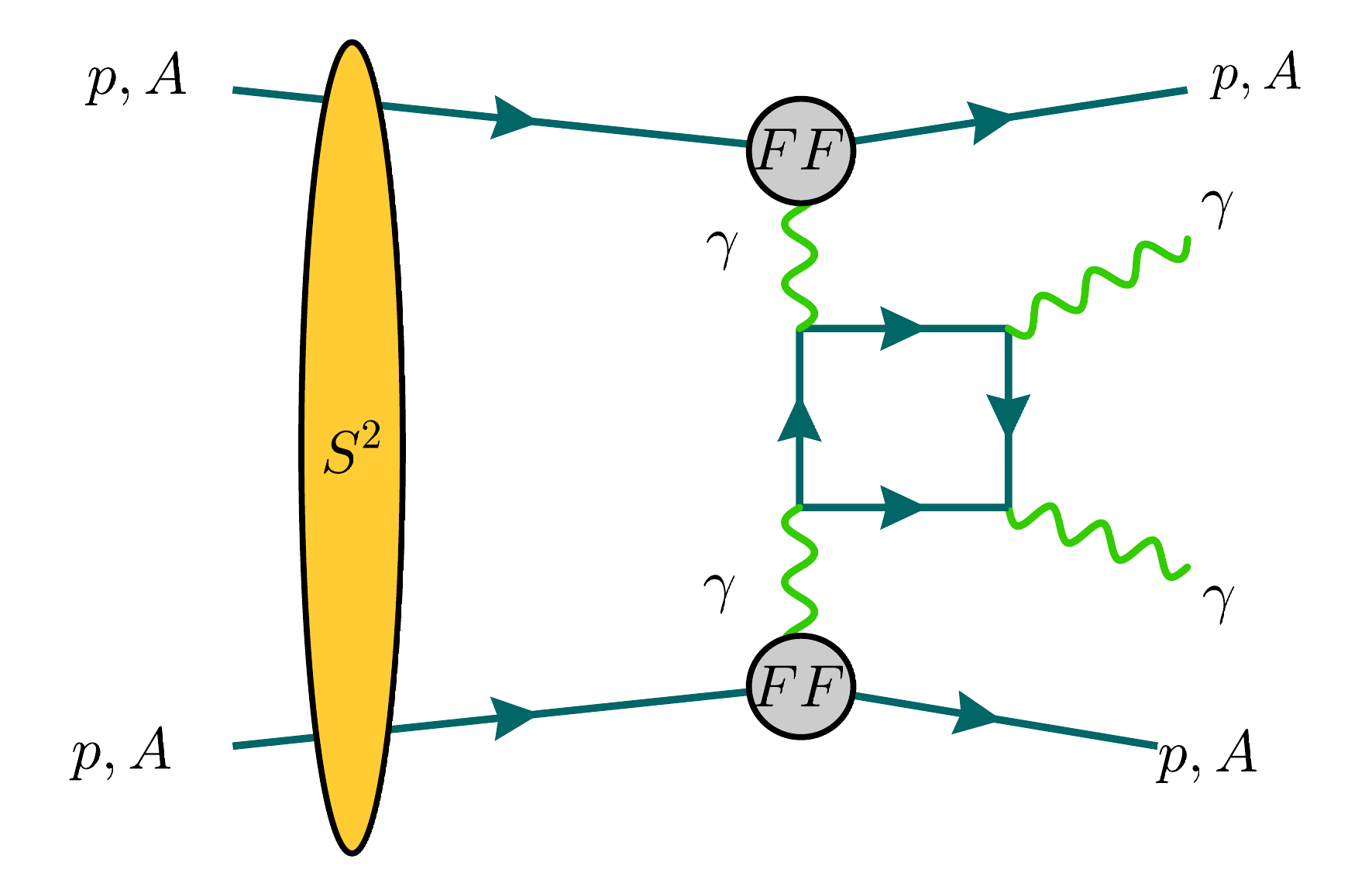}
\includegraphics[scale=0.25]{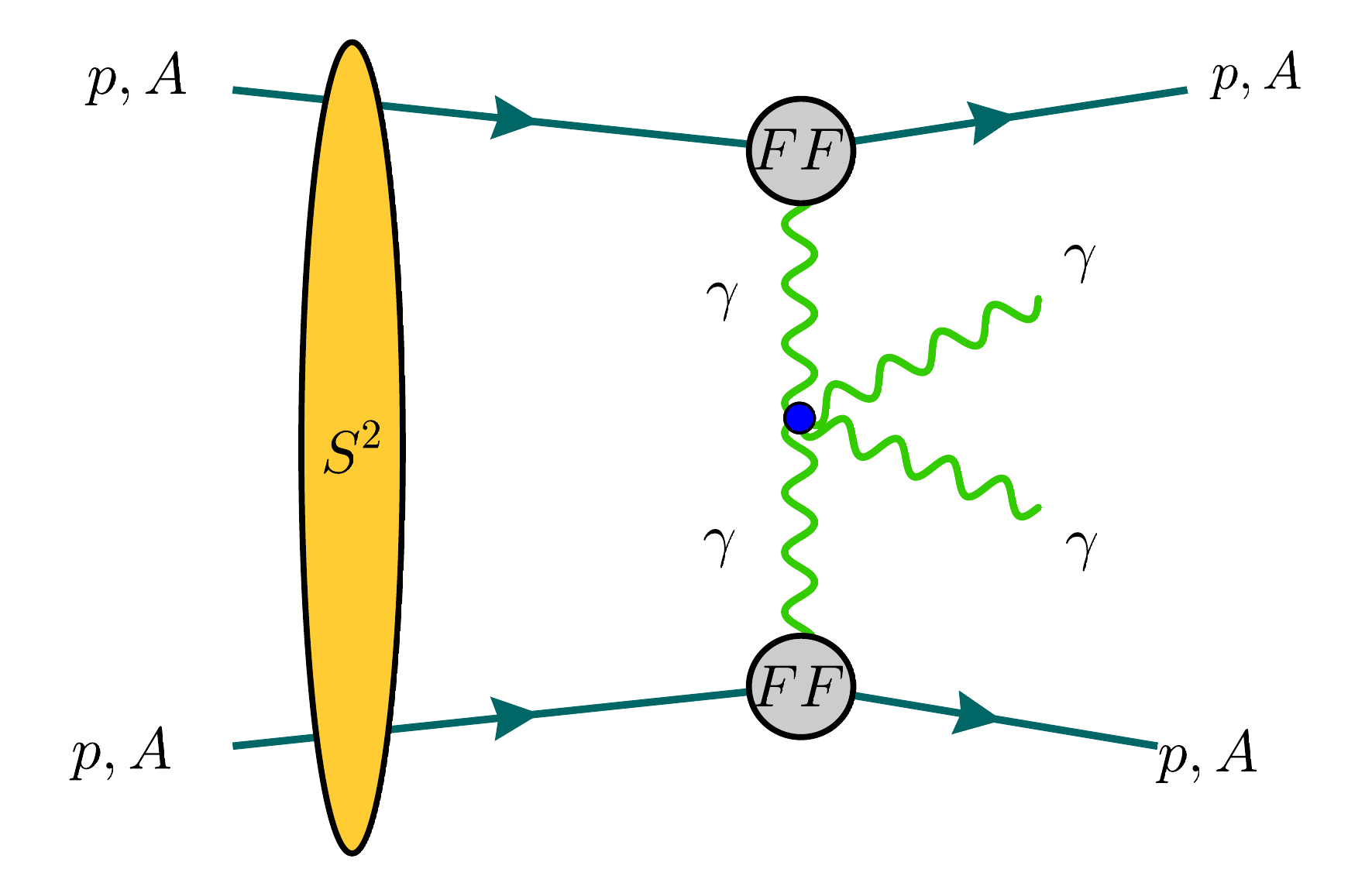}
\caption{Representative diagrams for the exclusive LbL
scattering process, $\gaga\rightarrow\gaga$, in
 Pb-Pb, p-Pb, and p-p UPCs. The electromagnetic
fields of the incoming hadrons are described within the equivalent
photon approximation, including the corresponding form factors ($FF$)
and survival probability factor ($S^2$). The left panel shows the
loop-induced SM contribution, while the right panel
illustrates the anomalous four-photon interaction described by the
effective couplings $\zeta_1$ and $\zeta_2$.}
\label{fig:upc_diagrams}
\end{figure}

In this work, we investigate the sensitivity of exclusive LbL scattering,
\begin{equation}
A_1 A_2 \rightarrow A_1+\gaga+A_2,
\qquad
\gaga\rightarrow\gaga,
\end{equation}
to anomalous four-photon interactions in Pb-Pb, p-Pb,
and p-p UPCs at the HL-LHC and FCC-hh. Representative diagrams for
the SM and aQGC contributions are shown in
Fig.~\ref{fig:upc_diagrams}. The photon fluxes associated with the incoming protons and nuclei, and corresponding survival probabilities, are taken from the \gammaUPC\ program~\cite{Shao:2022cly}, while the hard $\gaga\to\gaga$ subprocesses, including both the loop-induced SM contribution and the anomalous interactions described by Eq.~\eqref{eq:intro_L4gamma}, are implemented in the \madgraph\ framework (labeled \mgshort\ hereafter)~\cite{Alwall:2014hca}. For p-p collisions, we also consider diphoton central exclusive production (CEP) via gluon fusion, $gg\to\gaga$, as an additional background, modeled using the \superchic\ Monte Carlo event generator~\cite{Khoze:2004ak,Harland-Lang:2015cta,Harland-Lang:2020veo}.
We identify the kinematic observables that best separate the aQGC signal from the SM LbL and CEP backgrounds, derive the expected exclusion limits and evidence/discovery reaches
in the $(\zeta_1,\zeta_2)$ plane, and translate them into bounds on the
more conventional dimension-8 coefficients $f_{T,i}/\Lambda^4$~\cite{Eboli:2003nq,Degrande:2013rea}.

The paper is organized as follows. Section~\ref{sec:analysis} describes
the theoretical framework, the photon fluxes, the event generation and
detector simulation, and the statistical procedure, and validates the
full setup by reproducing the CMS+TOTEM limits from Run~2. The event
selection, kinematic distributions, and expected sensitivities at the
HL-LHC and the FCC-hh are presented in Secs.~\ref{subsec:HL-LHC}
and~\ref{sec:FCC-hh}, respectively. Section~\ref{sec:comparison}
summarizes the limits obtained for all six collision configurations and
compares them with the current CMS+TOTEM bounds, and our conclusions are
given in Sec.~\ref{sec:conclusions}.

\section{Theoretical framework and analysis setup}
\label{sec:analysis}

\subsection{Anomalous four-photon interactions}
\label{subsec:theory}

We implement the effective Lagrangian of Eq.~\eqref{eq:intro_L4gamma}
in \textsc{FeynRules}~\cite{Alloul:2013bka}, which derives the
corresponding Feynman rules and exports them as a model in the
Universal FeynRules Output (UFO) format. This UFO model is then used in
\mgshort\ to compute the
cross sections and generate events for arbitrary values of $\zeta_1$
and $\zeta_2$. The unpolarized differential cross section of the purely
aQGC contribution reads~\cite{Fichet:2014uka}
\begin{equation}
\frac{d\sigma_\mathrm{aQGC}}{d\Omega}
=
\frac{1}{16\pi^2s}
\left(s^2+t^2+st\right)^2
\left(
48\zeta_1^2
+40\zeta_1\zeta_2
+11\zeta_2^2
\right),
\label{eq:diff_xsec_aQGC}
\end{equation}
where $s$ and $t$ are the Mandelstam variables of the
$\gaga\to\gaga$ subprocess. The strategy of the present analysis follows from two properties of
Eq.~\eqref{eq:diff_xsec_aQGC}. First, the integrated anomalous cross
section grows as $\sigma_\mathrm{aQGC}\propto s^{3}$, whereas the SM LbL
cross section at large scattering angles decreases with increasing
photon-photon energy. The aQGC contribution is therefore
concentrated at large diphoton invariant masses and transverse momenta.
Second, the dependence on the couplings factorizes from the kinematics
and is given by a positive-definite quadratic form in $\zeta_1$ and
$\zeta_2$. As a consequence, the shapes of all kinematic distributions
are identical for any combination of the two couplings, only the
normalization differs, and the ratio of the one-parameter sensitivities
is fixed to $|\zeta_2|/|\zeta_1|\simeq\sqrt{48/11}\simeq2.1$,
independently of the collision system and of the event selection. The
mixed term $40\zeta_1\zeta_2$ induces a correlation between the two
couplings, which is discussed in Sec.~\ref{subsec:stat}.

The anomalous signal is defined as the pure dimension-8 contribution,
Eq.~\eqref{eq:diff_xsec_aQGC}, while the loop-induced SM LbL process
is treated as an independent background. The interference between the
SM and aQGC amplitudes is neglected. This approximation is
justified in the high-mass region that drives the sensitivity, where
the anomalous contribution clearly dominates over the SM one.

For comparison with other studies, the constraints are also expressed
in terms of the dimension-8 operators of the conventional EFT basis
of anomalous quartic gauge couplings~\cite{Eboli:2003nq,Degrande:2013rea}.
The pure four-photon vertex receives contributions from the transverse
operators $\mathcal{O}_{T,i}$ with $i=0,1,2,5,6,7,8,9$, built from the
$SU(2)_L$ and $U(1)_Y$ field-strength tensors. After electroweak
symmetry breaking, the hypercharge field strength decomposes as
\begin{equation}
B_{\mu\nu}
=
c_W F_{\mu\nu}
-
s_W Z_{\mu\nu},
\end{equation}
with $c_W=\cos\theta_W$ and $s_W=\sin\theta_W$. The two operators
built exclusively from $B_{\mu\nu}$,
\begin{equation}
\mathcal{O}_{T8}
=
B_{\mu\nu}B^{\mu\nu}
B_{\alpha\beta}B^{\alpha\beta}
\qquad\text{and}\qquad
\mathcal{O}_{T9}
=
B_{\alpha\mu}B^{\mu\beta}
B_{\beta\nu}B^{\nu\alpha},
\end{equation}
have the same Lorentz structure as the $\zeta_1$ and $\zeta_2$ terms of
Eq.~\eqref{eq:intro_L4gamma}, respectively. Retaining only the
four-photon component, they yield
\begin{equation}
\zeta_1
=
c_W^4\,
\frac{f_{T8}}{\Lambda^4},
\qquad
\zeta_2
=
c_W^4\,
\frac{f_{T9}}{\Lambda^4},
\label{eq:zeta_ft_relation}
\end{equation}
or, equivalently,
\begin{equation}
\frac{f_{T8}}{\Lambda^4}
=
\frac{\zeta_1}{c_W^4},
\qquad
\frac{f_{T9}}{\Lambda^4}
=
\frac{\zeta_2}{c_W^4}.
\label{eq:ft_zeta_relation}
\end{equation}
More generally, including the operators that contain the $SU(2)_L$
field strength, the four-photon couplings receive the contributions
\begin{eqnarray}
\zeta_1 &=& \frac{1}{\Lambda^4}\left[s_W^4\left(f_{T0}+f_{T1}\right)
+s_W^2c_W^2\left(f_{T5}+f_{T6}\right)+c_W^4 f_{T8}\right],
\nonumber\\
\zeta_2 &=& \frac{1}{\Lambda^4}\left[s_W^4 f_{T2}
+s_W^2c_W^2 f_{T7}+c_W^4 f_{T9}\right],
\label{eq:zeta_fTi_general}
\end{eqnarray}
which reduce to Eq.~\eqref{eq:zeta_ft_relation} when only $f_{T8}$ and
$f_{T9}$ are nonzero. These relations allow the constraints derived in
the $(\zeta_1,\zeta_2)$ parametrization to be translated directly into
bounds on each coefficient $f_{T,i}/\Lambda^4$, assuming that only one
of them is nonzero at a time. Throughout this work we use
$s_W^2\simeq0.223$.

\subsection{Photon fluxes and exclusive cross sections}
\label{subsec:fluxes}

The characteristic photon-energy reach of each hadron beam is determined by the coherence condition for photon emission, which is governed by the effective charge radius $R_A$ of the emitting hadron~\cite{Baltz:2007kq}. 
The maximum photon energy is approximately given by
\begin{equation}
E_\gamma^{\max}\approx\frac{\gamma_\mathrm{L}}{R_A},
\label{eq:egamma_max}
\end{equation}
where $\gamma_\mathrm{L}$ is the Lorentz factor of the emitting hadron. The corresponding maximum photon energies and photon-photon center-of-mass energies are listed in Table~\ref{tab:system_summary}. In the p-Pb configuration, the photon fluxes from the proton and lead nucleus are treated separately, using their respective charge radii and Lorentz factors.

\begin{figure}[htbp!]
    \centering
    \includegraphics[scale=0.4]{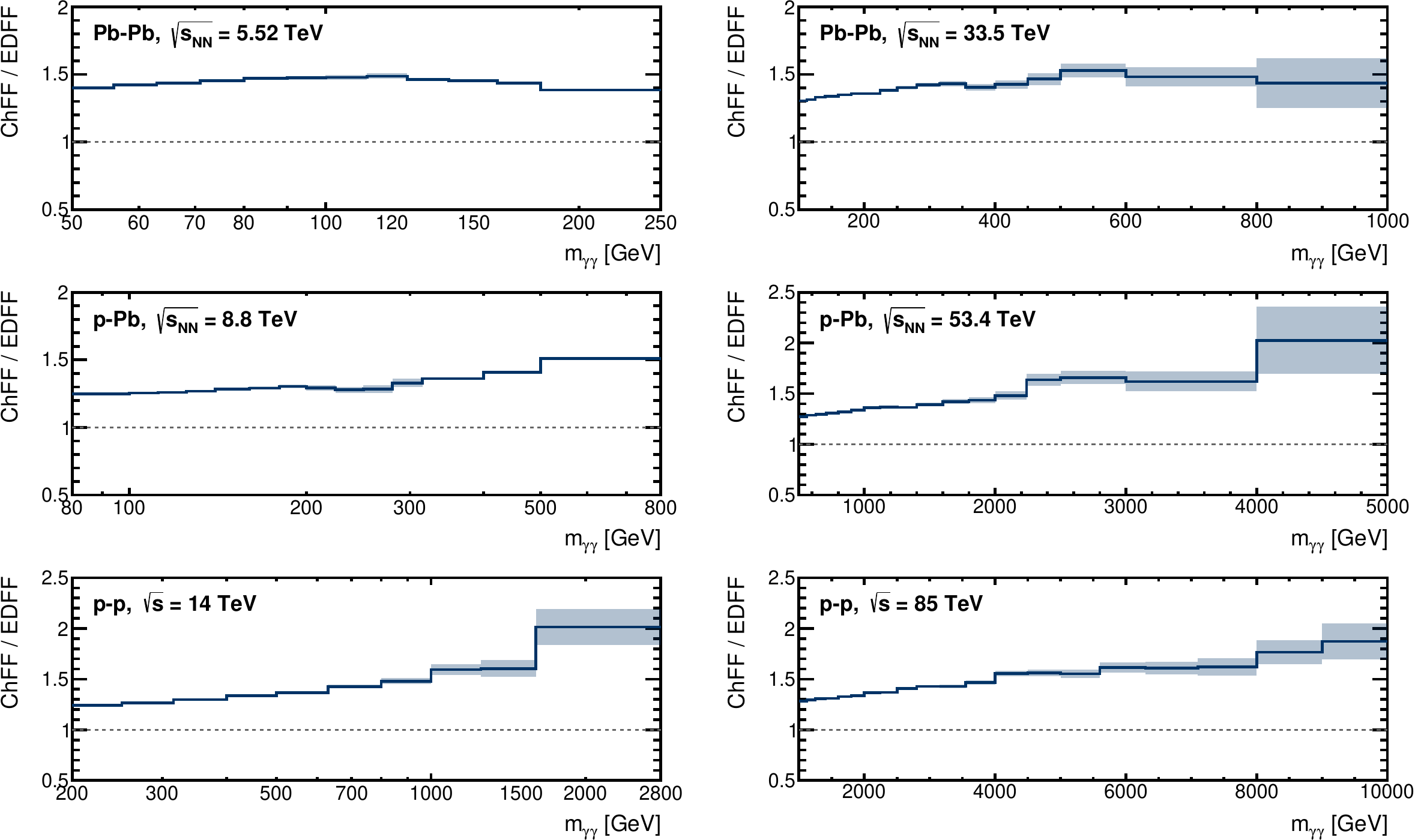}
    \caption{Ratio of ChFF/EDFF photon-photon cross sections as a function of \cm\ energy $m_{\gaga}$ for Pb-Pb, p-Pb, and p-p UPCs at the HL-LHC (left) and FCC-hh (right).}
    \label{fig:flux_ratio}
\end{figure}

The photon fluxes are calculated in the EPA using the \gammaUPC\ code, which provides impact-parameter-dependent elastic photon fluxes for protons and nuclei, together with their corresponding hadronic survival probabilities. Among the available photon-flux prescriptions, we adopt the charge form factor (ChFF) throughout this analysis. The ChFF photon flux is derived from the electric charge distribution of the emitting hadron and determines the photon number density as a function of the photon energy $E_\gamma$ and impact parameter $b$~\cite{Shao:2022cly}. Compared with the simpler electric-dipole form factor (EDFF), the ChFF has been shown to provide a better description of both the absolute normalization and the shape of the photon-photon differential cross sections measured at the LHC~\cite{Shao:2024dmk}. The differences between the photon-photon cross sections obtained with the two prescriptions are of the order of $20\%$ at low masses. At the high diphoton masses of relevance for this study, however, the differences become more pronounced: the ChFF photon flux probes substantially smaller impact parameters than the EDFF, leading to enhancements of up to a factor of two in the photon-photon cross sections for very heavy final states (Fig.~\ref{fig:flux_ratio}). In addition, to account for the small virtualities of the colliding photons, their fluxes are further smeared in the transverse direction following Ref.~\cite{Shao:2024dmk}. Accounting for both effects (realistic photon flux and virtualities) is essential for obtaining quantitatively reliable predictions in high-mass UPC searches, as discussed in this paper.

The exclusive cross section is obtained by folding the elementary
$\gaga\to\gaga$ cross section with the effective
two-photon luminosity,
\begin{equation}
\sigma_{A_1A_2\rightarrow A_1+\gaga+A_2}
=
\int dE_{\gamma_1}\,dE_{\gamma_2}\,
\frac{d^2N_{\gaga}^{A_1A_2}}
{dE_{\gamma_1}dE_{\gamma_2}}\,
\hat{\sigma}_{\gaga\rightarrow\gaga},
\label{eq:upc_xsec}
\end{equation}
where $\hat{\sigma}_{\gaga\rightarrow\gaga}$ is the hard
subprocess cross section, computed with \mgshort\ for the SM and BSM scenarios, and the two-photon distribution is obtained from the convolution of the impact-parameter-dependent photon fluxes of the two incoming hadrons, including their survival probability. The same prescription is applied to all collision systems at both colliders.

\subsection{Event generation, backgrounds, and detector simulation}
\label{subsec:simulation}

The SM loop-induced and aQGC $\gaga\to\gaga$
processes are computed with \mgshort\ interfaced with
\gammaUPC, within the same computational framework and with
identical generator-level requirements. The aQGC samples are
generated for benchmark values of $\zeta_1$ alone, $\zeta_2$ alone, and
$\zeta_1=\zeta_2$, chosen separately for each collision system
according to its expected sensitivity. Owing to the factorized coupling
dependence of Eq.~\eqref{eq:diff_xsec_aQGC}, the signal yield at any
other point of the $(\zeta_1,\zeta_2)$ plane follows from these three
samples by quadratic rescaling. The events are stored in the Les
Houches Event (LHE) format. To account for the small transverse momenta
of the incoming quasireal photons, the LHE events are processed with
the $k_T$-smearing procedure of Ref.~\cite{Shao:2024dmk}, which
generates a realistic acoplanarity of the diphoton system. The smeared
events are then passed through a fast detector simulation with
\delphes~\cite{deFavereau:2013fsa} in order to account for
detector acceptance and resolution effects. For the HL-LHC, the default
\delphes\ card \texttt{delphes\_card\_HLLHC.tcl} is used, while
the FCC-hh detector is modeled with the \texttt{FCChh\_I.tcl} card. The
same detector-level treatment is applied to the signal and background
samples.

In p-p collisions, an additional irreducible background arises from 
the diphoton CEP via gluon fusion, $gg\to\gaga$. In this process, 
a color-singlet two-gluon exchange leaves 
both protons intact, producing a central diphoton system accompanied by 
large rapidity gaps~\cite{Khoze:2004ak}. In heavy-ion UPCs, this diffractive 
contribution is negligible compared with LbL scattering, whose cross section 
benefits from a $Z^4$ enhancement. We therefore neglect it in the Pb-Pb and p-Pb analyses.
The CEP contribution is computed with the \superchic\ code
and the generated events are passed through the same detector
simulation and event selection as the photon-induced samples. This
process mimics the exclusive LbL
topology, but its cross section falls steeply with the diphoton
invariant mass because of the rapidly decreasing proton survival factor 
and the Sudakov suppression of additional radiation. It is therefore
relevant only at the lowest masses considered and becomes negligible in
the high-mass region that drives the sensitivity. 

Exclusive photon-photon events are characterized by two back-to-back
photons with balanced transverse momenta, since the incoming photons
carry very small transverse momenta. This is quantified by the diphoton
acoplanarity,
\begin{equation}
A_\phi^{\gaga}=1-\frac{|\Delta\phi_{\gaga}|}{\pi},
\label{eq:acoplanarity}
\end{equation}
where $\Delta\phi_{\gaga}$ is the azimuthal separation of the
two photons. A stringent requirement on $A_\phi^{\gaga}$ is imposed in all collision systems to suppress diphoton production mechanisms initiated by parton-parton, rather than photon-photon, collisions. In p-p collisions, the intact protons can be
detected by forward proton spectrometers installed far from the
interaction point~\cite{LHCForwardPhysicsWorkingGroup:2016ote,Royon:2022qnx}.
The fractional momentum losses of the two protons can be reconstructed
from the central diphoton system as
\begin{equation}
\xi^{\pm}_{\gaga}=\frac{m_{\gaga}}{\sqrts}\,
e^{\pm y_{\gaga}},
\label{eq:xi_def}
\end{equation}
where $y_{\gaga}$ is the diphoton rapidity. Requiring both
$\xi^{\pm}_{\gaga}$ to lie within the acceptance of the forward
spectrometers emulates the double-tag condition and, for centrally
produced systems, restricts the diphoton mass to the window
$\xi_{\min}\sqrts\lesssim m_{\gaga}\lesssim\xi_{\max}\sqrts$.
In the high-pileup environment of p-p collisions, the matching between
the kinematics of the central system and that of the tagged protons
can be used to reject accidental coincidences with pileup protons.
In addition, for the large photon transverse momenta
considered here, the exclusivity of the events can be enforced as in
recent CMS analyses~\cite{CMS:2024qjo,CMS:2026job}, by requiring two
isolated, back-to-back objects without additional tracks associated
with their vertex, which allows the full integrated luminosity of
high-pileup runs to be exploited.  Backgrounds from accidental pileup coincidences are not simulated explicitly in this study. Instead, the impact of proton-tagger inefficiencies is realistically quantified below, based on existing LHC experimental analyses.

\subsection{Statistical analysis}
\label{subsec:stat}

After the full event selection, the diphoton invariant-mass
distributions are integrated over the signal region to obtain the
expected numbers of background and signal events. The background yield
is given by
\begin{equation}
N_B =
\int_{m_{\gaga}^{\min}}^{m_{\gaga}^{\max}}
\frac{dN_\mathrm{SM}}{dm_{\gaga}}\,
dm_{\gaga},
\label{eq:NB}
\end{equation}
where $dN_\mathrm{SM}/dm_{\gaga}$ includes the SM LbL contribution
and, for p-p collisions, the CEP $gg\to\gaga$ contribution. The
signal yield at a given point of the coupling plane is
\begin{equation}
N_S(\zeta_1,\zeta_2) =
\int_{m_{\gaga}^{\min}}^{m_{\gaga}^{\max}}
\frac{dN_\mathrm{BSM}(\zeta_1,\zeta_2)}
{dm_{\gaga}}\,
dm_{\gaga}.
\label{eq:NS}
\end{equation}
Since the integration is performed after all selection requirements,
both yields include the corresponding acceptances and efficiencies.

The coupling dependence of the signal yield follows from the structure
of the aQGC amplitude,
\begin{equation}
\mathcal{M}_\mathrm{BSM}
=
\zeta_1\,\mathcal{M}_1
+
\zeta_2\,\mathcal{M}_2 ,
\label{eq:amplitude_bsm}
\end{equation}
which gives
\begin{equation}
|\mathcal{M}_\mathrm{BSM}|^2
=
\zeta_1^2|\mathcal{M}_1|^2
+
\zeta_2^2|\mathcal{M}_2|^2
+
2\zeta_1\zeta_2
\,\mathrm{Re}
\left(
\mathcal{M}_1\mathcal{M}_2^{*}
\right).
\label{eq:matrix_element_expansion}
\end{equation}
The signal yield therefore contains the individual $\zeta_1^2$ and
$\zeta_2^2$ contributions together with a mixed term arising from the
interference between the two anomalous amplitudes, in accordance with
Eq.~\eqref{eq:diff_xsec_aQGC}.

In the absence of systematic uncertainties, the expected exclusion
significance is evaluated as~\cite{Cowan:2010js}
\begin{equation}
SS_\mathrm{excl}=\sqrt{2\left[
N_S
-N_B \ln\left(
1+\frac{N_S}{N_B}
\right)
\right]
},
\label{eq:SS_excl}
\end{equation}
while the evidence and discovery reach is quantified by the Asimov significance
\begin{equation}
SS_\mathrm{disc}
=
\sqrt{
2\left[
(N_S+N_B)
\ln\left(
1+\frac{N_S}{N_B}
\right)
-N_S
\right]
}.
\label{eq:SS_disc}
\end{equation}
A simultaneous two-dimensional scan over the $(\zeta_1,\zeta_2)$ plane
is performed. The expected $95\%$ CL exclusion contour is defined by
$SS_\mathrm{excl}=1.645$, while the $3\sigma$ (evidence) and $5\sigma$ (discovery)
contours correspond to $SS_\mathrm{disc}=3$ and $5$, respectively. The
one-parameter sensitivities are obtained along the axes of the coupling
plane, i.e., by varying one coupling with the other set to zero.

The two-dimensional treatment is important because the sensitivities to
$\zeta_1$ and $\zeta_2$ are correlated. Since the quadratic form in
Eq.~\eqref{eq:diff_xsec_aQGC} is positive definite, the contours of
constant signal yield are closed ellipses centered at the SM point
$(\zeta_1,\zeta_2)=(0,0)$. The positive mixed term enhances the signal
when both couplings have the same sign and reduces it when they have
opposite signs. The ellipses are therefore tilted, with their major
axis lying in the quadrants with $\zeta_1\zeta_2<0$, approximately
along the direction $\zeta_2\simeq-2.3\,\zeta_1$, and with an axis
ratio of about five. The orientation of the contours is thus fixed by
the operator structure, whereas their size is determined by the
statistical power of each collision system.

In addition to the Asimov significance discussed above, we also
derive upper limits based on the modified-frequentist $\rm CL_{s}$ method~\cite{Junk:1999kv,Read:2002hq}, commonly employed by LHC experimental analyses~\cite{ATLAS:2011tau}. The two methods yield similar upper bounds, as shown below.

\subsection{Setup validation: Reproduction of current LHC limits}
\label{subsec:validation}

The most direct experimental benchmark for the study and projections presented in this work is the CMS+TOTEM search for high-mass exclusive diphoton production in
p-p collisions at $\sqrts=13$~TeV~\cite{TOTEM:2023ewz}. Using
$103$~fb$^{-1}$ of Run-2 data, and requiring two photons with
$\pT^\gamma>100$~GeV and $m_{\gaga}>350$~GeV, whose kinematics are
consistent with two tagged forward protons, this analysis set the
observed $95\%$ CL limits $|\zeta_1|<0.073$~TeV$^{-4}$ and
$|\zeta_2|<0.15$~TeV$^{-4}$ when the two couplings are constrained
individually.
In order to validate the MC samples, analysis chain, and statistical methods used in this work, we first reproduce with our setup the aQGC limits derived by the CMS+TOTEM search. 

The BSM aQGC signals and SM LbL background samples are first generated with FPMC (Forward Physics Monte Carlo generator~\cite{Boonekamp:2011ky}), which was used in the CMS+TOTEM analysis. At generator level, we impose $\pT^\gamma>100~\mathrm{GeV}$ and $0.035<\xi_p<0.18$, with detector effects simulated using \delphes\ with the dedicated CMS detector card ($\texttt{delphes\_card\_CMS.tcl}$).
We subsequently apply the CMS+TOTEM fiducial selection, requiring exactly two back-to-back photons with $\pT^\gamma>100~\mathrm{GeV}$ and $|\eta|<2.5$, an invariant mass $m_{\gaga}>350~\mathrm{GeV}$, and proton fractional momentum losses satisfying $0.035<\xi_{\gaga}^{\pm}<0.15~(0.18)$. The expected event yields are obtained by integrating the $d\sigma/dm_{\gaga}$ distributions after selections, and multiplying them with the $\LumiInt=103~\mathrm{fb^{-1}}$ integrated luminosity.
Since the proton-taggers response is not simulated in \delphes, we account for it by applying the luminosity-weighted average of the PPS efficiency and acceptance over the 2016--2018 data-taking periods, $\langle\varepsilon\times A\rangle_\mathrm{PPS}=0.118$~\cite{TOTEM:2023ewz}, to both the signal and background yields.
To obtain the 95\% CL limits, we use two statistical approaches: (i) the Asimov approximation given by Eq.~(\ref{eq:SS_excl}), and (ii) a Poisson counting experiment with the $\rm CL_{s}$ method. Then, two background hypotheses are considered: the predicted SM $\gaga\to\gaga$ event yields from our own background samples $N_B(\gaga\to\gaga)$, and the expected background counts $N_B=1.10$ actually measured by the CMS+TOTEM setup, which also contain additional potential non-exclusive and pileup contributions.
Table~\ref{tab:fpmc_val} summarizes the limits obtained for the four combinations of event selection and statistical methods studied. Applying only the fiducial selection with the Asimov approximation (method \#1) does not reproduce the published limits, since the reduced PPS efficiency is not accounted for. Once the PPS efficiency is applied to the yields and the $\mathrm{CL_{s}}$ method with $N_B=1.10$ is used (method \#4), we obtain $|\zeta_{1}| < 0.071~\mathrm{TeV}^{-4}$ and $|\zeta_{2}| < 0.148 ~\mathrm{TeV^{-4}}$, in very good agreement with the CMS+TOTEM observed limits of $0.073$ and $0.15~\mathrm{TeV}^{-4}$. 

\begin{table}[h!]
    \caption{Expected 95\% CL limits on $|\zeta_{1}|$ and $|\zeta_{2}|$ couplings ($\mathrm{TeV}^{-4}$) obtained with the FPMC generator in p-p UPCs at $\sqrts = 13~\mathrm{TeV}$, for the four combinations of selection and statistical treatment discussed in the text.}
    \centering
    \begin{ruledtabular}
        \begin{tabular}{clcccc}
             & & \multicolumn{2}{c}{$N_B(\gaga\to\gaga)$} & \multicolumn{2}{c}{$N_B = 1.10$~(CMS+TOTEM)~\cite{TOTEM:2023ewz}}  \\
             \cline{3-4}\cline{5-6}
             \# & Method &  $|\zeta_{1}|$ & $|\zeta_{2}|$ & $|\zeta_{1}|$ & $|\zeta_{2}|$ \\
            \hline
             1 & Fiducial, $\langle\varepsilon\times A\rangle_\mathrm{PPS} = 100\%$, Asimov & 0.015 & 0.032 & 0.020 & 0.042 \\
             2 & Fiducial, $\langle\varepsilon\times A\rangle_\mathrm{PPS} = 11.8\%$, Asimov &0.044 & 0.087 & 0.058 & 0.121 \\
             3 & Fiducial, $\langle\varepsilon\times A\rangle_\mathrm{PPS}=100\%$, $\rm CL_{s}$ &0.021 &0.044 & 0.024 &0.051 \\ 
             4 &  Fiducial, $\langle\varepsilon\times A\rangle_\mathrm{PPS} = 11.8\%$, $\rm CL_{s}$ &0.061 &0.127 &0.071 &0.148 \\
        \end{tabular}
    \end{ruledtabular}
    \label{tab:fpmc_val}
\end{table}

We repeat the analysis using the event-generation setup adopted throughout this study, based on \gammaUPC$\,+\,$\mgshort\ and the ChFF photon flux and (small) virtualities. Detector effects are again simulated using the dedicated CMS \delphes\ card ($\texttt{delphes\_card\_CMS.tcl}$), and the same fiducial selection, PPS efficiency, integrated luminosity and statistical treatment are applied. The resulting limits are reported in Table~\ref{tab:mg5_val} for the four methods.
Including the realistic PPS efficiency and using the $\mathrm{CL}_s$ method, with $N_B=1.10$ background events (method~\#4), we obtain $|\zeta_1|<0.050~\mathrm{TeV}^{-4}$ and $|\zeta_2|<0.104~\mathrm{TeV}^{-4}$. These limits are approximately 1.4 times stronger than the CMS+TOTEM expected limits obtained with FPMC (Table~\ref{tab:fpmc_val}). The differences likely come from the more realistic $\gamma$ fluxes, survival probabilities, and LbL box matrix elements implemented in our \gammaUPC$\,+\,$\mgshort\ codes. Given that our setup has been extensively validated against LHC measurements of photon-photon interactions~\cite{Shao:2022cly,Shao:2024dmk}, we regard our newer MC as providing a more reliable basis for the LbL cross sections and aQGC limits projections.

\begin{table}[h!]
    \caption{Expected 95\% CL limits on $|\zeta_{1}|$ and $|\zeta_{2}|$  couplings ($\mathrm{TeV}^{-4}$) obtained with \gammaUPC$\,+\,$\mgshort\ (ChFF photon flux) in p-p UPCs at $\sqrts = 13~\mathrm{TeV}$, for the four combinations of selection and statistical treatment discussed in the text.}
    \label{tab:mg5_val}
    \centering
    \begin{ruledtabular}
    \begin{tabular}{clcccc}
         &  &   \multicolumn{2}{c}{$N_B(\gaga\to\gaga)$} & \multicolumn{2}{c}{$N_B=1.10$ (CMS+TOTEM)~\cite{TOTEM:2023ewz}}\\
         \cline{3-4}\cline{5-6}
         \# & Method & $|\zeta_{1}|$ & $|\zeta_{2}|$ & $|\zeta_{1}|$ & $|\zeta_{2}|$ \\
         \hline
         1 & Fiducial, $\langle\varepsilon\times A\rangle_\mathrm{PPS} = 100\%$, Asimov &0.011 &0.022 & 0.014 &0.029 \\
         2 & Fiducial,  $\langle\varepsilon\times A\rangle_\mathrm{PPS} = 11.8\%$, Asimov &0.029 &0.061 &0.041 & 0.085 \\
         3 & Fiducial, $\langle\varepsilon\times A\rangle_\mathrm{PPS} = 100\%$, $\mathrm{CL_{s}}$ &0.015 &0.031 &0.017 & 0.036 \\
         4 & Fiducial,  $\langle\varepsilon\times A\rangle_\mathrm{PPS} = 11.8\%$, $\mathrm{CL_{s}}$ &0.043 &0.089 &0.050 &0.104 \\        
    \end{tabular}
    \end{ruledtabular}
\end{table}

\section{aQGC results at the HL-LHC}
\label{subsec:HL-LHC}

\subsection{Event selection and cross sections}
\label{subsec:hllhc_selection}

The generator-level requirements and the final selection criteria
adopted for the three HL-LHC collision systems are summarized in
Table~\ref{tab:hllhc_cut_table}. At generator level, a common
fiducial region is defined by requiring photons with
$\pT^\gamma>10$~GeV within the central acceptance $|\eta^\gamma|<2.5$,
while the minimum diphoton invariant mass is set to $m_{\gaga}>50$, $80$, and $200$~GeV for Pb-Pb, p-Pb, and p-p collisions, respectively, according to the
increasing photon-photon \cm\ energy reach of each system. It is worth noting that the ATLAS and CMS detectors are expected to provide extended pseudorapidity coverage for photon reconstruction (beyond $|\eta^\gamma|=2.5$) during the HL-LHC phase. However, the substantially higher pileup levels will also pose additional experimental challenges. We therefore restrict our analysis to central rapidities, in line with current experimental practice. The resulting limits can thus be regarded as somewhat conservative estimates.
For the limit setting, exactly two photons with $A_\phi^{\gaga}<0.01$
are required, and the invariant-mass thresholds are raised to
$m_{\gaga}>120$, $160$, and $500$~GeV, respectively, more sensitive to the heavy BSM physics describable in terms of EFT aQGCs. In p-p
collisions, both protons are additionally required to lie within the
forward-proton acceptance, $0.02<\xi^{\pm}_{\gaga}<0.20$. The
same requirements are applied to both signal and background samples.
These selection criteria retain the majority of the aQGC signal and LbL background events while mimicking the experimental selections adopted in LHC analyses to suppress irreducible backgrounds.

\begin{table}[htbp]
\centering
\caption{Generator-level and subsequent event-selection requirements for the analysis of exclusive $\gaga\to\gaga$ production in Pb-Pb, p-Pb, and p-p UPCs at the HL-LHC. The event-level limit-setting procedure requires exactly two photons satisfying the specified diphoton low-acoplanarity and high-invariant-mass requirements, together with proton tagging $\xi_{\gaga}^\pm$ cuts in the p-p case.
\label{tab:hllhc_cut_table}
}
\begin{ruledtabular}
\begin{tabular}{lccc}
Selection Type  & Pb-Pb (5.5~TeV)  & p-Pb (8.8~TeV)  & p-p (14 TeV) \\
\hline
\multirow{3}{*}{Generator level}
   & $\pT^{\gamma} > 10~\mathrm{GeV}$ & $\pT^{\gamma} > 10~\mathrm{GeV}$ & $\pT^{\gamma} > 10~\mathrm{GeV}$ \\
   & $|\eta^\gamma| < 2.5$  & $|\eta^\gamma| < 2.5$  & $|\eta^\gamma| < 2.5$ \\
     & $ \mgg > 50 $ GeV  & $\mgg > 80$ GeV  & $\mgg > 200$ GeV \\\hline 
 \multirow{4}{*}{Limit setting}
 & $N_\gamma = 2$  & $N_\gamma = 2$  & $N_\gamma = 2$\\
 & $A^{\gaga}_{\phi} < 0.01$ & $A^{\gaga}_{\phi} < 0.01$ & $A^{\gaga}_{\phi} < 0.01$ \\
  & - & - & $ 0.02< \xi_{\gaga}^{\pm} < 0.20$ \\
  & $\mgg > 120~\mathrm{GeV} $  & $\mgg > 160$ GeV  & $\mgg > 500$ GeV 
\end{tabular}
\end{ruledtabular}
\end{table}

The cross sections obtained after the generator-level requirements are
listed in Table~\ref{tab:hllhc_production_table}. The aQGC
benchmark values are $\zeta_{1,2}=1.0$~TeV$^{-4}$ for Pb-Pb and p-Pb
collisions and $\zeta_{1,2}=0.01$~TeV$^{-4}$ for p-p collisions. The
entries labeled (SM) correspond exclusively to the loop-induced
LbL contribution, evaluated with the same phase-space requirements and
photon-flux prescription as the aQGC samples. For all systems, the
ratio of the $\zeta_1$ and $\zeta_2$ cross sections is
$\sigma(\zeta_1)/\sigma(\zeta_2)\simeq4.4\simeq48/11$, and the
$\zeta_1=\zeta_2$ benchmark yields $\sigma\simeq(48+40+11)/48\,
\sigma(\zeta_1)\simeq2.06\,\sigma(\zeta_1)$, as expected from
Eq.~\eqref{eq:diff_xsec_aQGC}.

\begin{table}[htbp]
\centering
\caption{Generator-level cross sections for exclusive $\gaga\to\gaga$ production in
 Pb-Pb, p-Pb, and p-p UPCs at the HL-LHC for
the quoted $(\zeta_{1},\zeta_{2})$ anomalous-coupling benchmark points and for the SM
LbL prediction. The cross sections are evaluated after
applying the generator-level requirements listed in
Table~\ref{tab:hllhc_cut_table}. 
}
\begin{ruledtabular}
\begin{tabular}{clc}
Colliding System  & Exclusive diphoton process  & Cross section [pb] \\
\hline
\multirow{4}{*}{Pb-Pb}
   & $\gaga\to\gaga$ (SM)                   & 73.1 \\
   & $\gaga\to\gaga$ $(\zeta_1,\zeta_2)=(1.0,\,0.0)$~TeV$^{-4}$     & 2.5 \\
   & $\gaga\to\gaga$ $(\zeta_1,\zeta_2)=(0.0,\,1.0)$~TeV$^{-4}$     & 0.58 \\
   & $\gaga\to\gaga$ $(\zeta_1,\zeta_2)=(1.0,\,1.0)$~TeV$^{-4}$     & 5.2  \\
\hline
\multirow{4}{*}{p-Pb}
   & $\gaga\to\gaga$ (SM)                 & $0.022$ \\
   & $\gaga\to\gaga$ $(\zeta_1,\zeta_2)=(1.0,\,0.0)$~TeV$^{-4}$   & $4.15$ \\
   & $\gaga\to\gaga$ $(\zeta_1,\zeta_2)=(0.0,\,1.0)$~TeV$^{-4}$   & $0.95$ \\
   & $\gaga\to\gaga$ $(\zeta_1,\zeta_2)=(1.0,\,1.0)$~TeV$^{-4}$     & $8.55$ \\
\hline
\multirow{5}{*}{p-p}
   & $\gaga\to\gaga$ (SM)                   & $6.97\times10^{-6}$ \\
   & $gg\to\gaga$ (CEP) & $6.70\times10^{-6}$ \\
   & $\gaga\to\gaga$ $(\zeta_1,\zeta_2)=(0.01,\,0.0)$~TeV$^{-4}$ & $8.06\times10^{-4}$ \\
   & $\gaga\to\gaga$ $(\zeta_1,\zeta_2)=(0.0,\,0.01)$~TeV$^{-4}$ & $1.85\times10^{-4}$ \\
   & $\gaga\to\gaga$ $(\zeta_1,\zeta_2)=(0.01,\,0.01)$~TeV$^{-4}$    & $1.66\times10^{-3}$ \\
\end{tabular}
\end{ruledtabular}
\label{tab:hllhc_production_table}
\end{table}

The cross sections reflect the different photon-photon luminosities
and invariant-mass reaches of the three systems. In Pb-Pb collisions,
the $Z^4$-enhanced photon flux yields a large SM LbL cross section of
about $73$~pb for $m_{\gaga}>50$~GeV, whereas the aQGC cross
section remains small even for $\zeta_{1}=1$~TeV$^{-4}$ because of the
limited photon-photon \cm\ energy reach. For the integrated luminosity of
$20$~nb$^{-1}$, this corresponds to only about $1.5$ SM events and
$0.05$ aQGC events before the final selection. In p-Pb
collisions, the harder photon spectrum of the proton increases the
aQGC cross section to $4.15$~pb for the same benchmark, while the
SM cross section above $80$~GeV is reduced to $0.022$~pb. In p-p
collisions, the SM LbL cross section above $200$~GeV is only about $7$~ab, but the large integrated luminosity of $6$~ab$^{-1}$ and the
multi-TeV photon-photon \cm\ energy reach make this system the most
sensitive one to heavy BSM effects, with about $4.8\times10^3$ aQGC events expected
for $\zeta_1=0.01$~TeV$^{-4}$. For the high diphoton masses
of relevance here, the CEP $gg\to\gaga$ cross
section is comparable to the SM LbL one already at generator level.

\subsection{Kinematic distributions}
\label{subsec:hllhc_kinematics}

\begin{figure*}[htbp]
    \centering
    \includegraphics[width=0.32\textwidth]{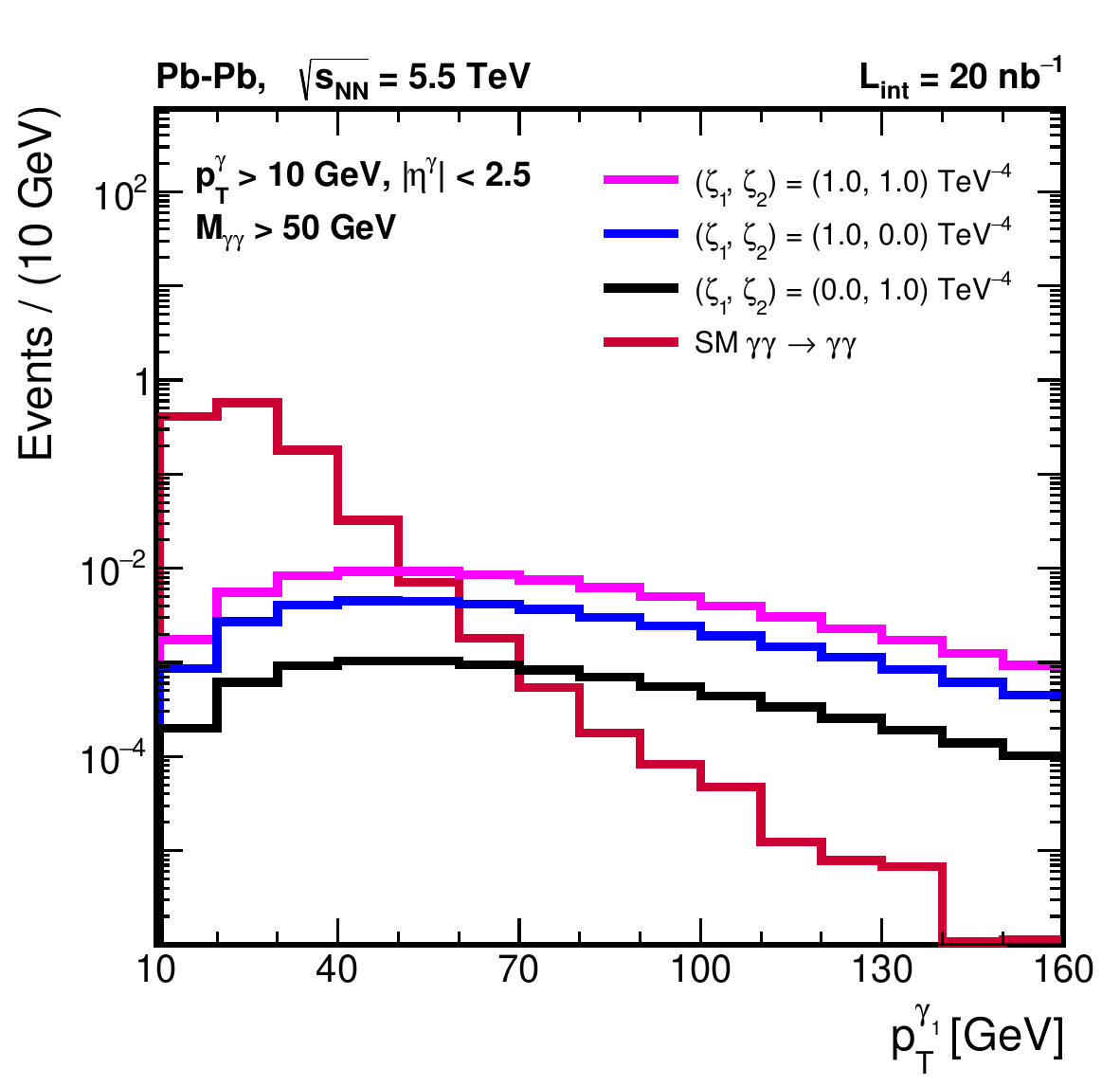}
    \includegraphics[width=0.32\textwidth]{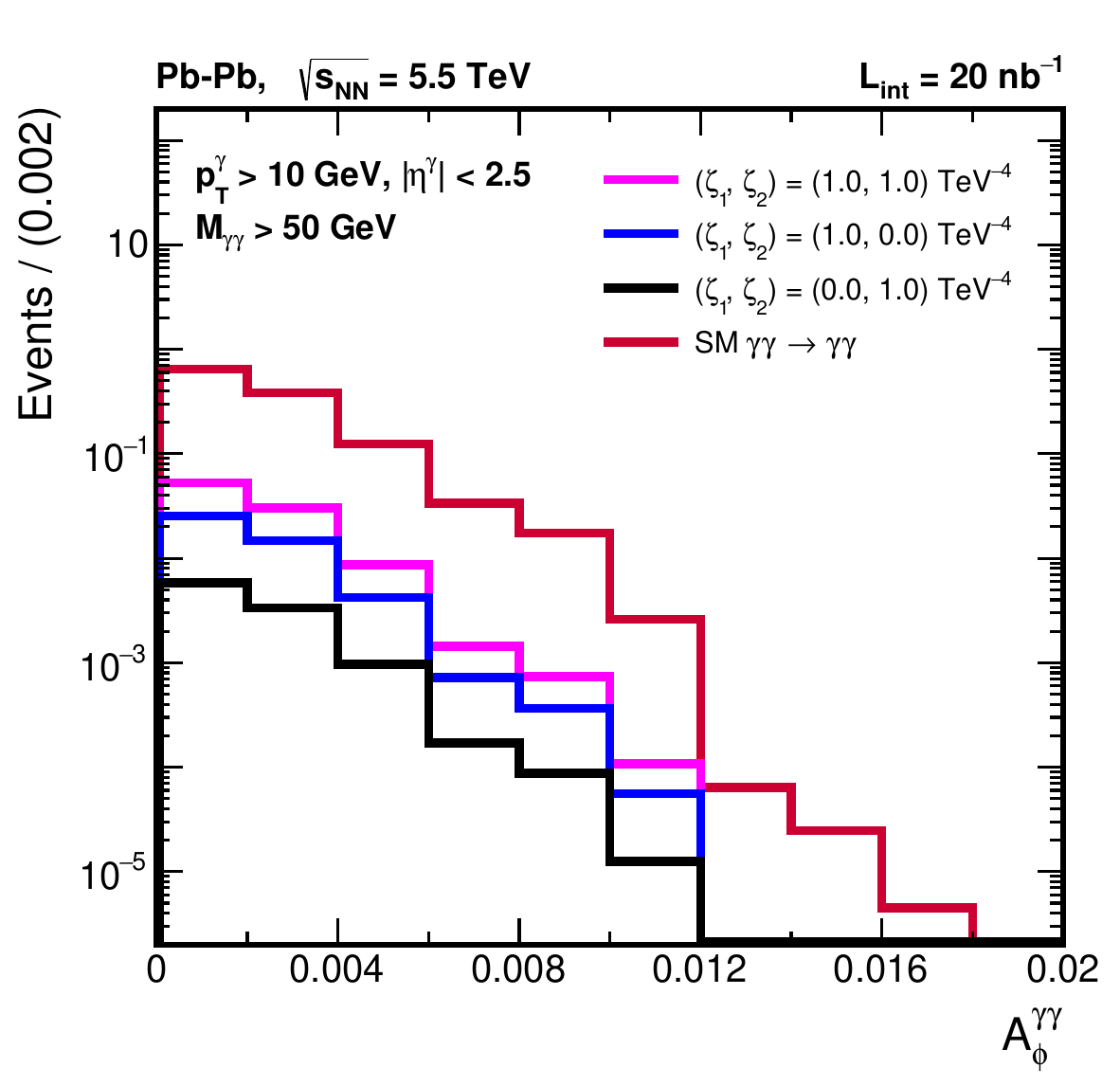}
    \includegraphics[width=0.32\textwidth]{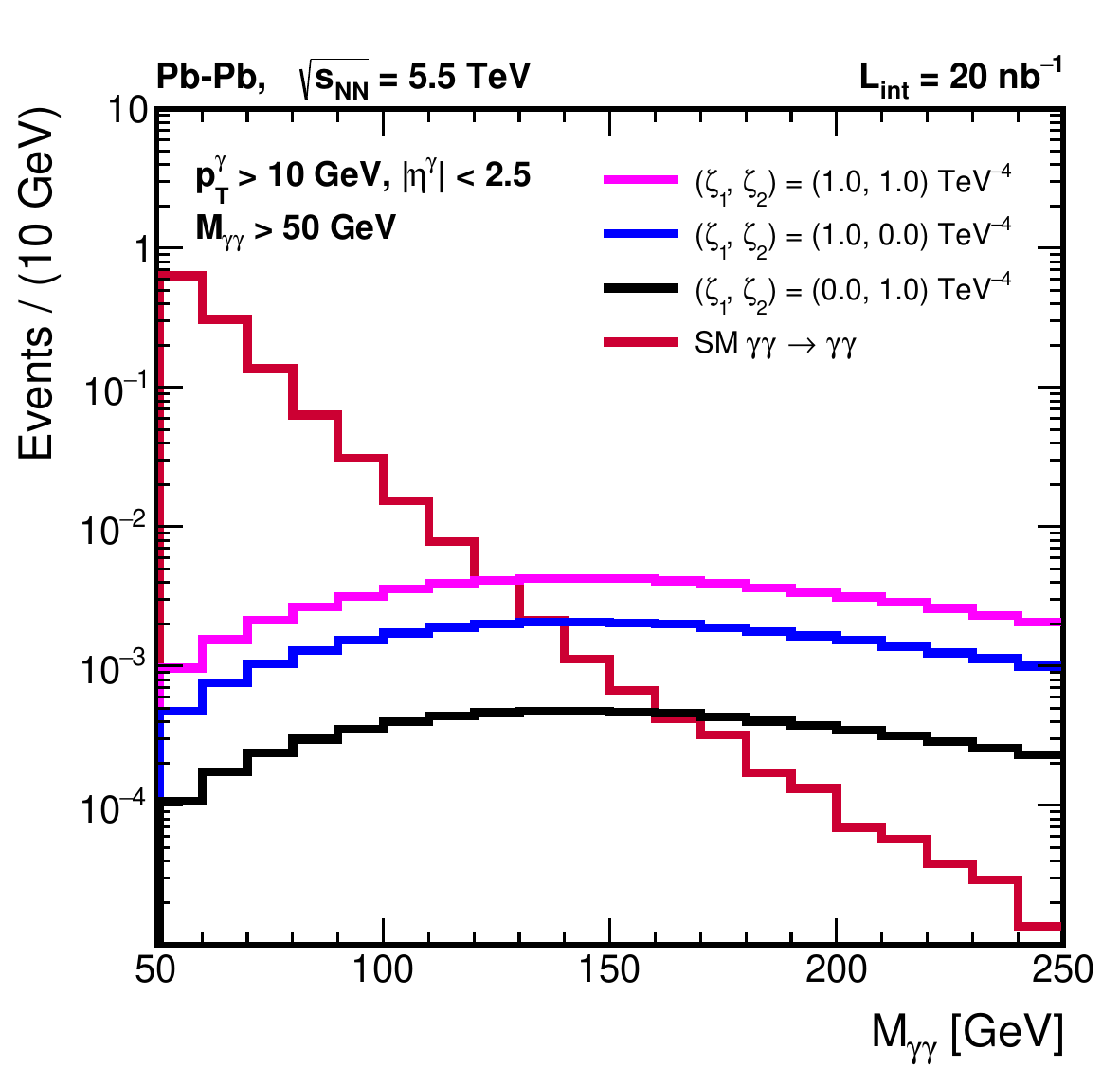}
    \caption{Kinematic distributions of the leading-photon transverse momentum,
    $\pT^{\gamma_1}$ (left), the diphoton acoplanarity, $A_{\phi}^{\gaga}$
    (centre), and the diphoton invariant mass, $m_{\gaga}$ (right), for the
    exclusive $\gaga\rightarrow\gaga$ process in Pb-Pb UPCs at the
    HL-LHC ($\sqrtsnn = 5.5$~TeV, $\LumiInt = 20$~nb$^{-1}$). The
    distributions are obtained after applying the generator-level requirements
    listed in Table~\ref{tab:hllhc_cut_table}. The red curves represent the
    loop-induced SM LbL contribution, while the blue, black, and magenta curves correspond to the
    benchmark $\zeta_1$, $\zeta_2$, and $\zeta_1=\zeta_2$ anomalous-couplings, respectively.}
    \label{fig:kinematic_pbpb_hllhc}
\end{figure*}

\begin{figure*}[htbp]
    \centering
    \includegraphics[width=0.32\textwidth]{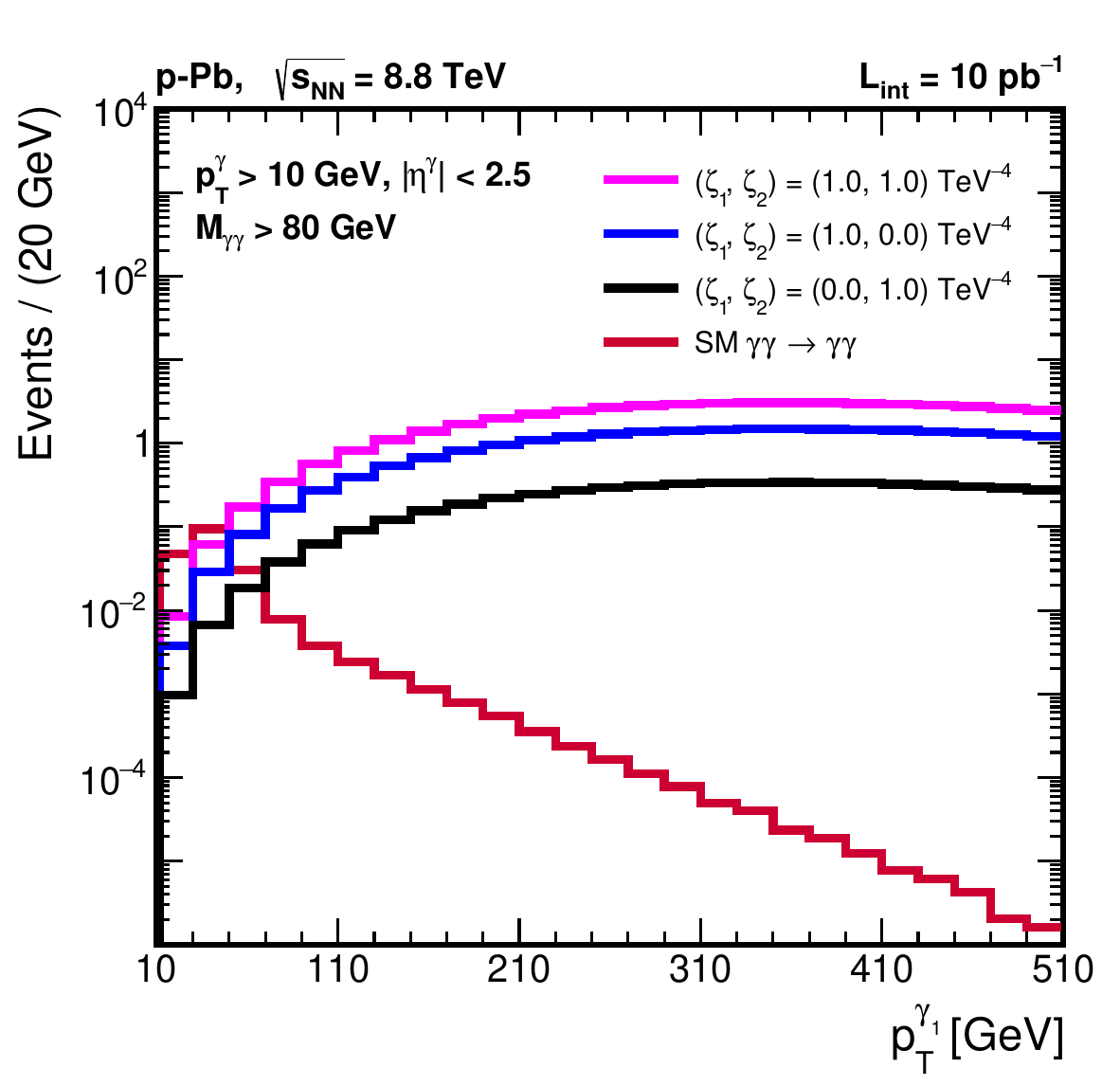}
    \includegraphics[width=0.32\textwidth]{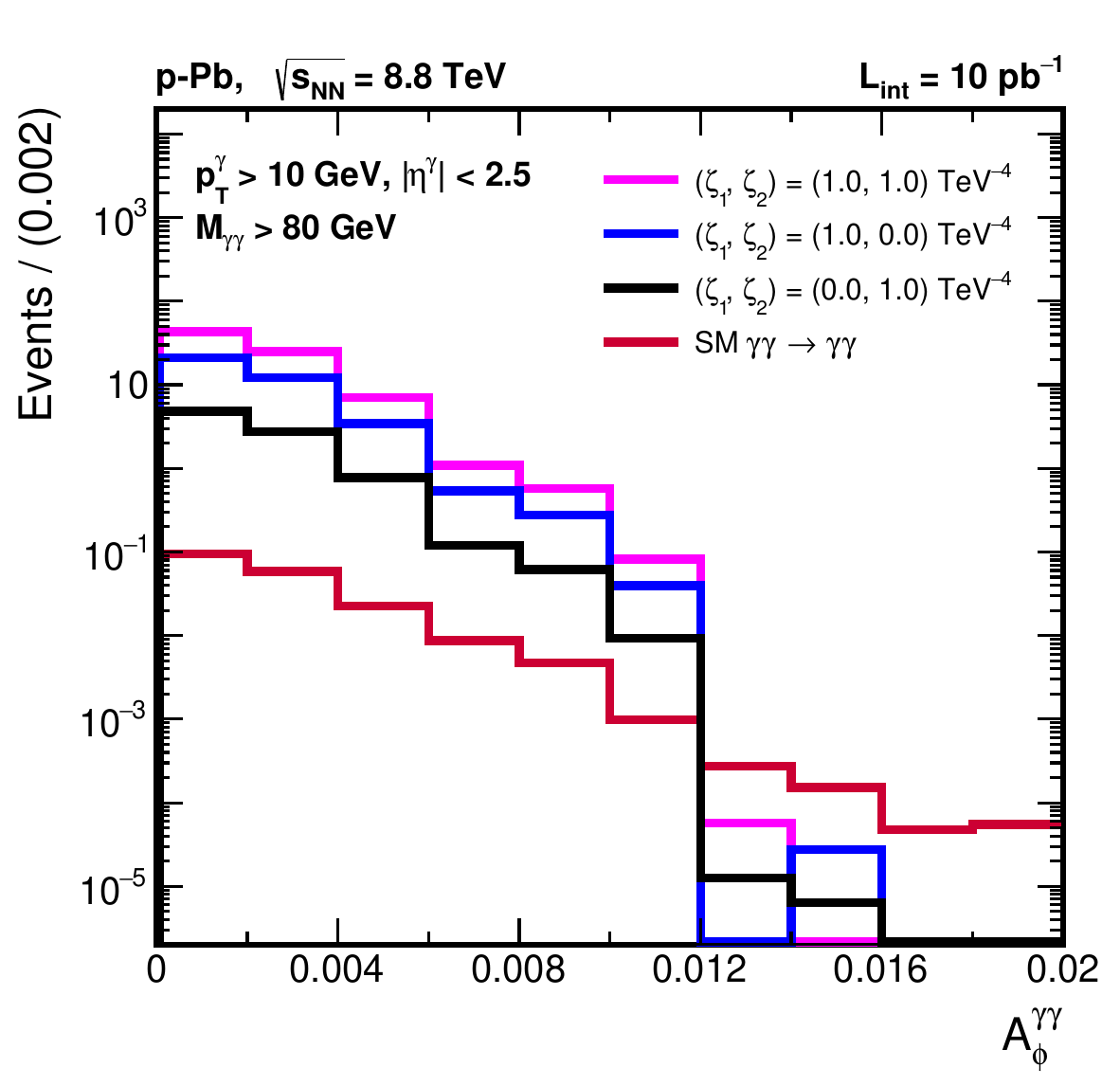}
    \includegraphics[width=0.32\textwidth]{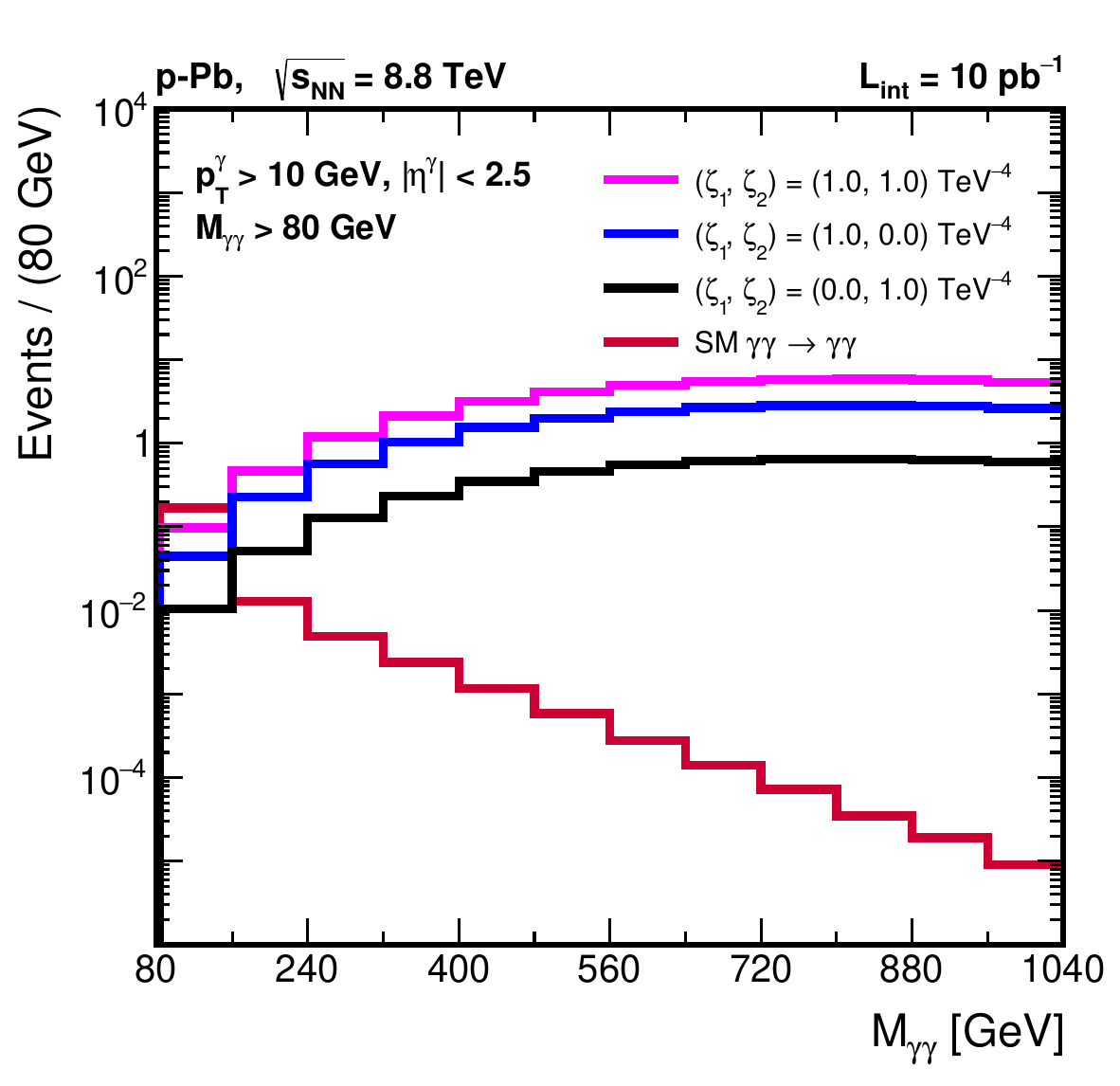}
    \caption{Kinematic distributions of the leading-photon transverse momentum,
    $\pT^{\gamma_1}$ (left), the diphoton acoplanarity, $A_{\phi}^{\gaga}$
    (centre), and the diphoton invariant mass, $m_{\gaga}$ (right), for the
    exclusive $\gaga\rightarrow\gaga$ process in p-Pb UPCs at the
    HL-LHC ($\sqrtsnn = 8.8$~TeV, $\LumiInt = 10$~pb$^{-1}$). The
    distributions are obtained after applying the generator-level requirements
    listed in Table~\ref{tab:hllhc_cut_table}. The red curves represent the
    loop-induced SM LbL contribution, while the blue, black, and magenta curves correspond to the benchmark
    $\zeta_1$, $\zeta_2$, and $\zeta_1=\zeta_2$ anomalous-couplings, respectively.}
    \label{fig:kinematic_ppb_hllhc}
\end{figure*}

\begin{figure}[htbp]
    \centering
    \includegraphics[width=0.38\textwidth]{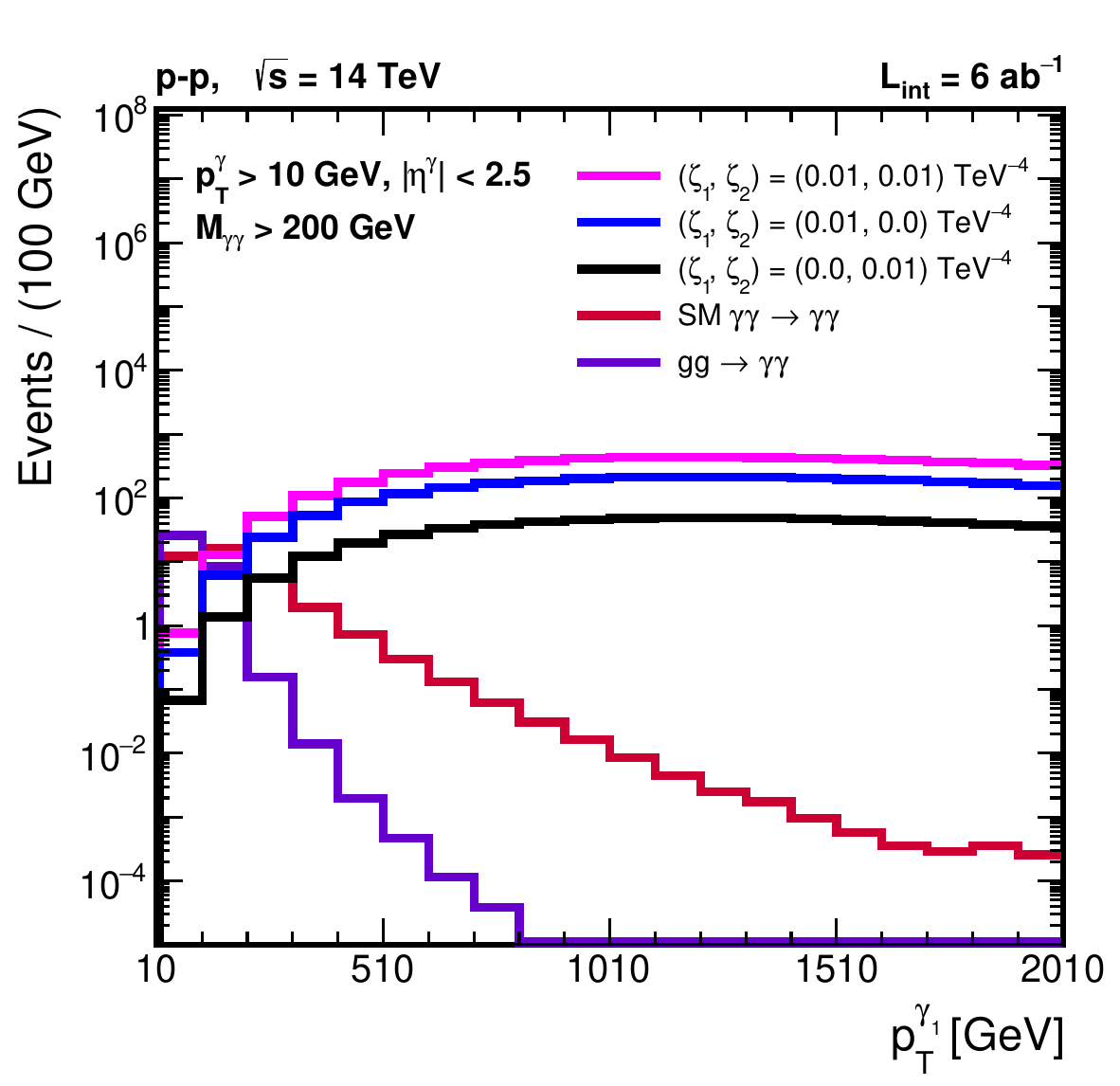}
    \includegraphics[width=0.38\textwidth]{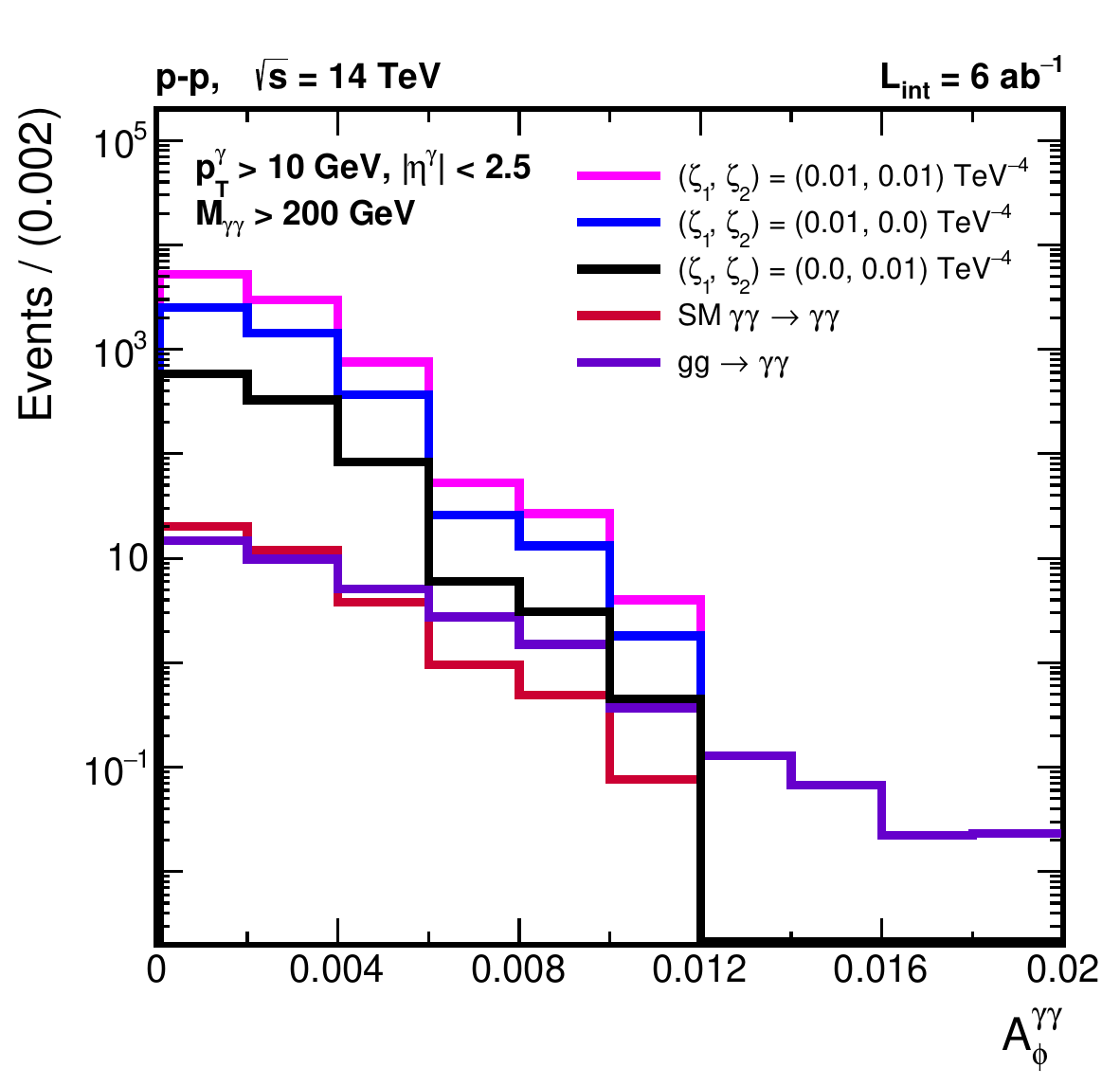}
    \includegraphics[width=0.38\textwidth]{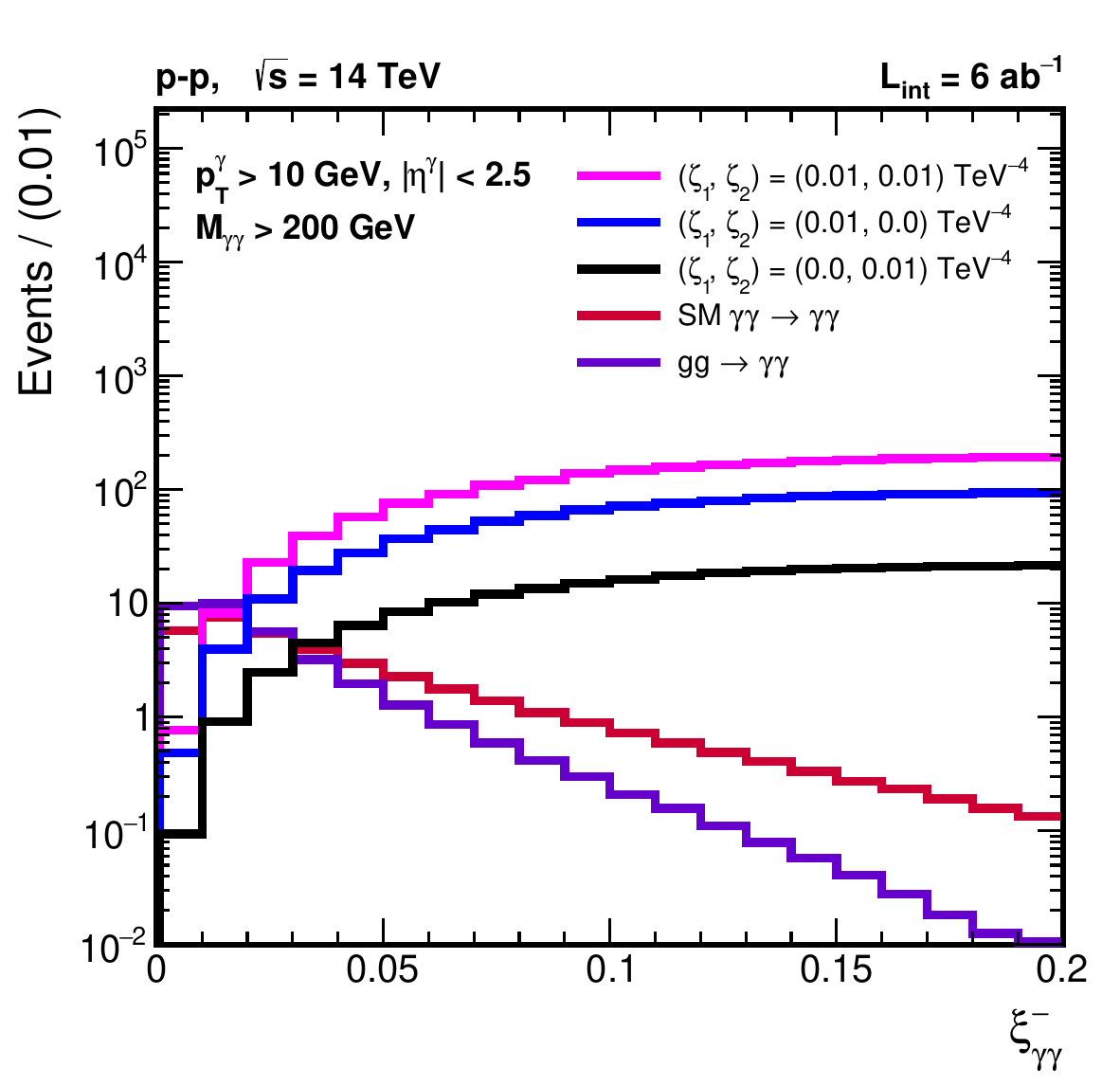}
    \includegraphics[width=0.38\textwidth]{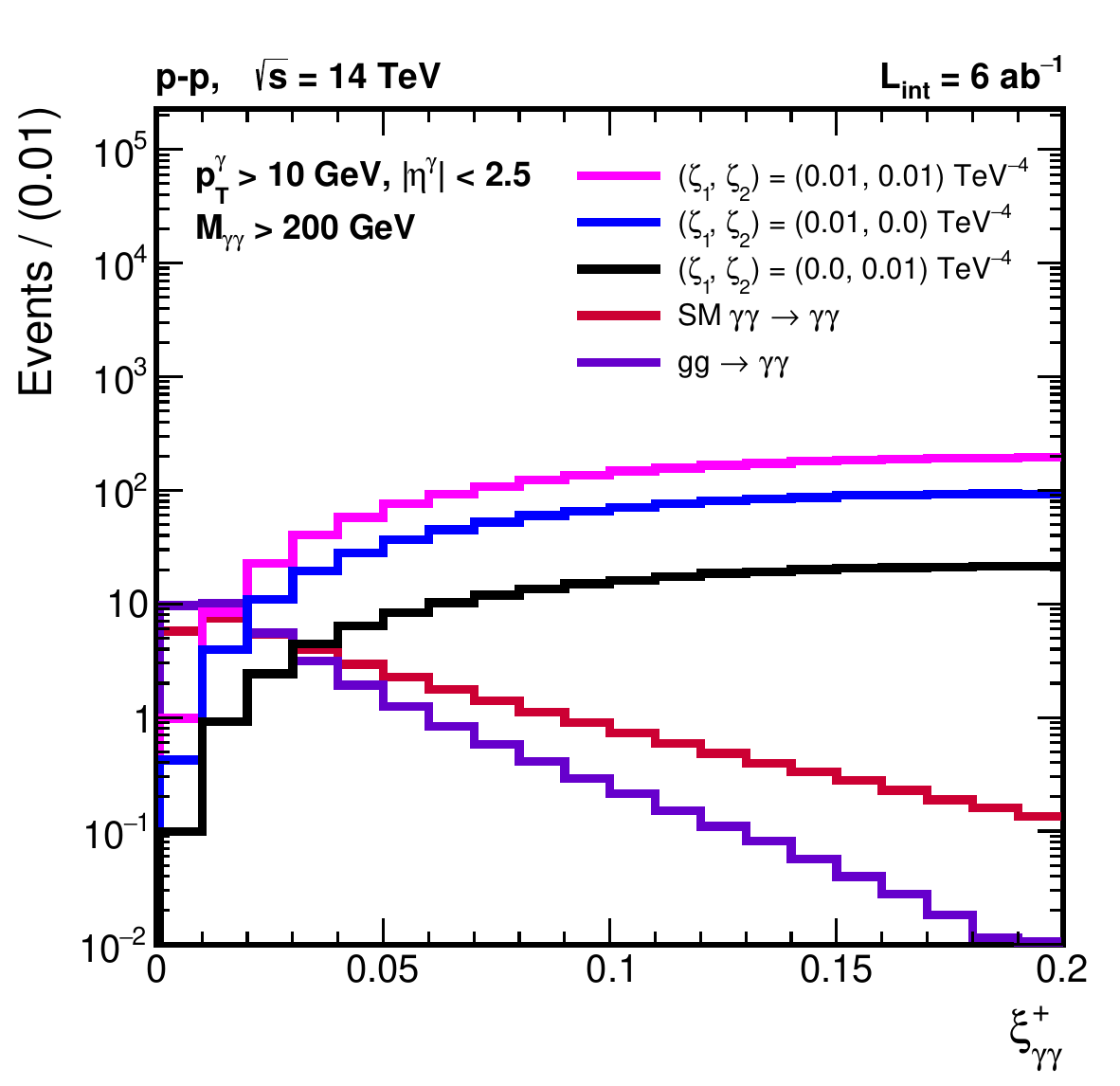}
\caption{Kinematic distributions for the single-photon $\pT^{\gamma}$,
acoplanarity $A^{\gaga}_{\phi}$, and the diphoton acceptance, $\xi^{\pm}_{\gaga}$ for the exclusive $\gaga\rightarrow\gaga$ and $gg\to\gaga$ process in p-p UPCs at the HL-LHC. 
The distributions are obtained after applying the generator-level requirements listed in Table~\ref{tab:hllhc_cut_table}. The red and violet curves show the SM backgrounds:
the loop-induced light-by-light scattering, $\gaga\rightarrow\gaga$,
and the central exclusive production, $gg\rightarrow\gaga$, respectively, while the blue, black, and magenta curves correspond to the 
benchmark $\zeta_1$, $\zeta_2$, and $\zeta_1=\zeta_2$ anomalous-couplings, respectively.}
    \label{fig:kinematic_pp_hllhc}
\end{figure}

\begin{figure}[htbp]
    \centering
    \includegraphics[width=0.38\textwidth]{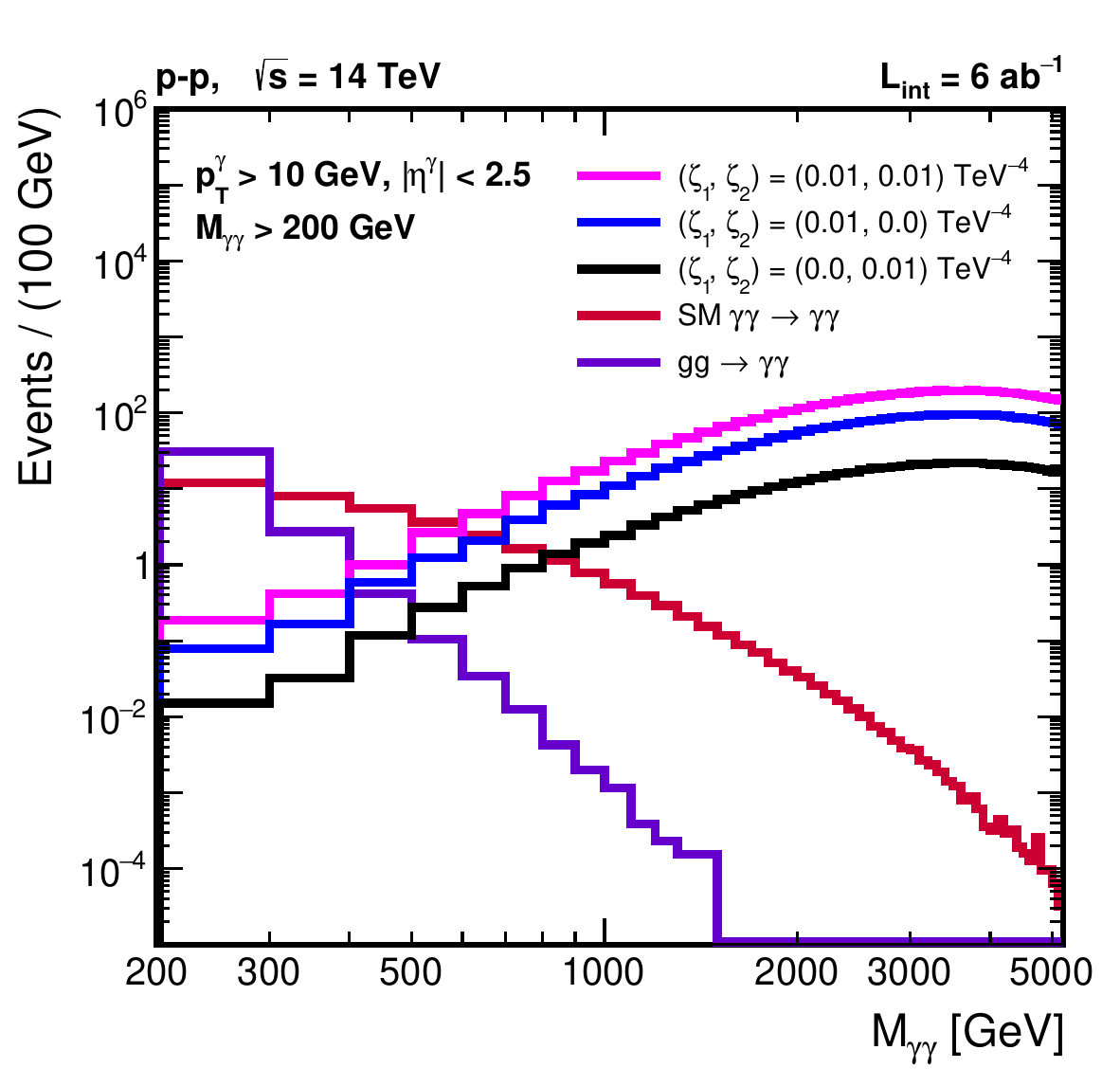}
    \includegraphics[width=0.38\textwidth]{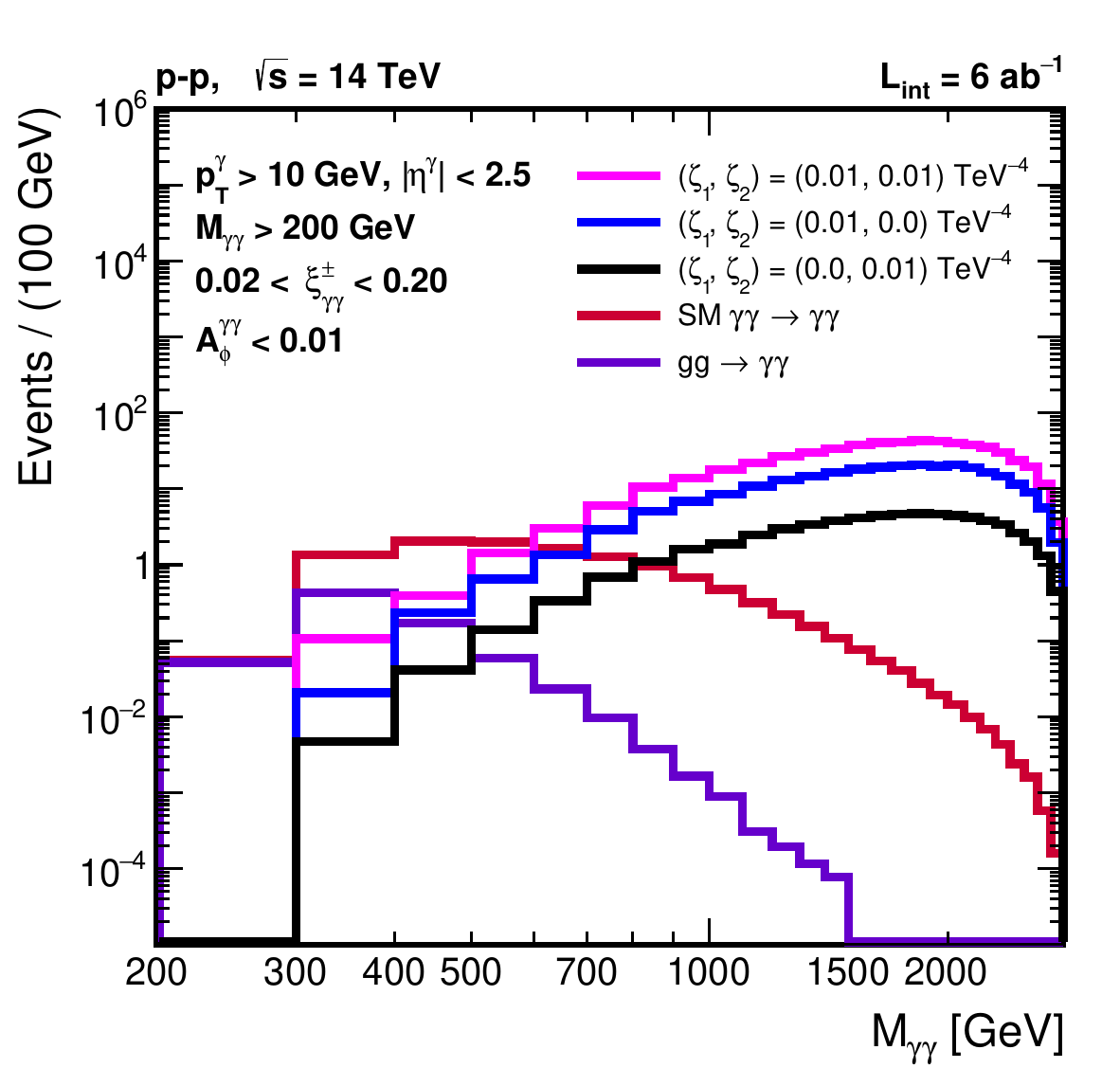}
    \caption{Diphoton invariant-mass distributions, $m_{\gaga}$, for the exclusive
$\gaga\rightarrow\gaga$ and $gg\rightarrow\gaga$ processes in
p-p collisions at the HL-LHC ($\sqrts = 14$~TeV, $\LumiInt = 6$~ab$^{-1}$).
The left panel shows the distributions after applying the generator-level
requirements listed in Table~\ref{tab:hllhc_cut_table}, while the right panel shows
them after additionally requiring both protons to be within the forward-proton
acceptance, $0.02 < \xi^{\pm}_{\gaga} < 0.20$, together with
$A_{\phi}^{\gaga} < 0.01$.}
    \label{fig:mass_pp_hllhc}
\end{figure}

The distributions of the leading-photon transverse momentum, the
diphoton acoplanarity, and the diphoton invariant mass at the
generator-level are shown in
Figs.~\ref{fig:kinematic_pbpb_hllhc} and~\ref{fig:kinematic_ppb_hllhc}
for Pb-Pb and p-Pb collisions, respectively. The corresponding
distributions for p-p collisions, including the reconstructed
fractional momentum losses $\xi^{\pm}_{\gaga}$ of
Eq.~\eqref{eq:xi_def}, are shown in Fig.~\ref{fig:kinematic_pp_hllhc},
and the p-p diphoton invariant-mass spectra before and after the
forward-proton and acoplanarity event-level requirements for LbL
and aQGC events are displayed in Fig.~\ref{fig:mass_pp_hllhc}.


Clear differences between the SM and aQGC processes are apparent 
in all three systems. The SM LbL contribution is concentrated
at low $\pT^{\gamma_1}$ and $m_{\gaga}$ and falls steeply with
increasing $\gaga$ \cm\ energy, reflecting both the loop-induced nature of the SM
amplitude and the rapidly decreasing photon-photon luminosity. The
aQGC contributions, in contrast, exhibit much harder spectra, in accordance with the $s^3$ growth of the dimension-8 cross section.
They remain approximately flat, or even rise, over a large part of the
accessible range and fall only when the $\gaga$ luminosity
vanishes near the kinematic limit. As a result, the aQGC signal
dominates over the SM background above a system-dependent crossover
mass. The $\zeta_1$, $\zeta_2$, and $\zeta_1=\zeta_2$ distributions
have identical shapes and differ only in normalization, as anticipated
in Sec.~\ref{subsec:theory}. The acoplanarity distributions of the aQGC signal and of the SM
LbL background are strongly peaked at small values, as expected for
exclusive $\gaga$ collisions, and are essentially contained within $A_\phi^{\gaga}\lesssim0.01$,
whereas the CEP background in p-p collisions exhibits a slightly
broader tail due to the somewhat larger virtuality involved in the
(color singlet) gluonic exchange. The requirement
$A_\phi^{\gaga}<0.01$ thus retains most of the exclusive signal
while providing the means to suppress non-exclusive and pileup 
backgrounds in a realistic experimental environment.

In Pb-Pb collisions, the accessible invariant-mass range is limited to
a few hundred GeV, and for the benchmark $\zeta_1=1$~TeV$^{-4}$ the
aQGC contribution exceeds the SM expectation only above
$m_{\gaga}\approx150$~GeV, where the expected event yields are
already very small. The p-Pb configuration extends the
invariant-mass reach and strongly reduces the SM background in the
high-mass region. In p-p collisions, the cuts on the $\xi^{\pm}_{\gaga}$
distributions enable the aQGC signal to populate the region of
large fractional momentum losses, well within the acceptance of forward
proton spectrometers, whereas the SM backgrounds accumulate at small
$\xi$. The requirement $0.02<\xi^{\pm}_{\gaga}<0.20$ restricts the
diphoton mass to the window $0.3\lesssim m_{\gaga}\lesssim2.8$~TeV
(Fig.~\ref{fig:mass_pp_hllhc}, right). In this window, the anomalous
contribution for $\zeta_{1,2}=0.01$~TeV$^{-4}$ exceeds the SM LbL
background by one to two orders of magnitude above
$m_{\gaga}\approx1$~TeV, while the CEP background is negligible
above a few hundred GeV. The diphoton invariant mass is thus the most
powerful discriminating observable and is used as the basis of the
statistical analysis, with the final thresholds listed in
Table~\ref{tab:hllhc_cut_table}.

\subsection{Expected sensitivities}
\label{subsec:hllhc_limits}

The expected sensitivities obtained with the statistical procedure of
Sec.~\ref{subsec:stat} are summarized in
Table~\ref{tab:hllhc_sensitivities}. For Pb-Pb collisions at
$\sqrtsnn=5.5$~TeV with $\LumiInt=20$~nb$^{-1}$,
the expected $95\%$ CL limits are $|\zeta_1|<8.03$~TeV$^{-4}$ and
$|\zeta_2|<16.8$~TeV$^{-4}$, while the $3\sigma$ evidence ($5\sigma$ discovery)
reaches are $7.31$ ($11.1$)~TeV$^{-4}$ for $\zeta_1$ and $15.3$
($23.2$)~TeV$^{-4}$ for $\zeta_2$. These relatively weak constraints
reflect the limited photon-photon \cm\ energy reach of the HL-LHC Pb-Pb
configuration, in which the energy-enhanced aQGC contribution
cannot fully develop. In this low-background regime, with less than
one expected SM event after the final selection, the $95\%$ CL
exclusion limit is numerically close to the $3\sigma$ evidence reach.
For p-Pb collisions at $\sqrtsnn=8.8$~TeV with
$\LumiInt=10$~pb$^{-1}$, the sensitivity improves by about
a factor of $30$, with expected $95\%$ CL limits of
$|\zeta_1|<0.26$~TeV$^{-4}$ and $|\zeta_2|<0.54$~TeV$^{-4}$, and
$3\sigma$ ($5\sigma$) reaches of $0.26$ ($0.38$)~TeV$^{-4}$ and
$0.53$ ($0.80$)~TeV$^{-4}$, respectively. This improvement originates
from the harder photon spectrum provided by the proton, which extends
the invariant-mass reach into the region where the aQGC
contribution is enhanced (Fig.~\ref{fig:kinematic_ppb_hllhc}).

\begin{table}[htbp!]
\centering
\caption{Expected sensitivities on the anomalous neutral quartic gauge couplings $\zeta_{1}$ and $\zeta_{2}$ [TeV$^{-4}$] from LbL scattering, in Pb-Pb, p-Pb, and p-p UPCs at the HL-LHC, for the indicated nucleon-nucleon \cm\ energies ($\sqrtsnn$) and integrated luminosities ($\LumiInt$).}
\label{tab:hllhc_sensitivities}
\begin{tabular}{c c c c c c }
\hline\hline
Collision & Parameters & Couplings [TeV$^{-4}$] & $3\sigma$ & $5\sigma$ & 95\% CL (Asimov)  \\
\hline
\multirow{2}{*}{Pb-Pb} & $\sqrtsnn = 5.5$ TeV & $(\zeta_1,\zeta_2)$ & $(7.31,~0.0)$ & $(11.08,~0.0)$ & $(8.03,~0.0)$ \\
                       & $\LumiInt = 20$ nb$^{-1}$ & $(\zeta_{1}, \zeta_{2})$ & (0.0, 15.27) & (0.0, 23.15) & (0.0, 16.77)  \\
\hline
\multirow{2}{*}{p-Pb}  & $\sqrtsnn = 8.8$ TeV & $(\zeta_1,\zeta_2)$ & (0.256, 0.0) & (0.383, 0.0) & (0.260, 0.0) \\
                       & $\LumiInt = 10$ pb$^{-1}$ & $(\zeta_1,\zeta_2)$ & (0.0, 0.534) & (0.0, 0.800) & (0.0, 0.543) \\
\hline
\multirow{2}{*}{p-p}    & $\sqrts = 14.0$ TeV & $(\zeta_1,\zeta_2)$ & $(1.90\times10^{-3},~0.0)$ & $(2.55\times10^{-3},~0.0)$ & $(1.43\times10^{-3},~0.0)$ \\
                       & $\LumiInt = 6$ ab$^{-1}$ & $(\zeta_1,\zeta_2)$ & $(0.0,~3.98\times10^{-3})$ & $(0.0,~ 5.34\times10^{-3})$ & $(0.0,~2.99\times10^{-3})$  \\
\hline\hline
\end{tabular}
\end{table}

The strongest sensitivity is obtained in p-p collisions at
$\sqrts=14$~TeV with $\LumiInt=6$~ab$^{-1}$. The expected
$95\%$ CL limits reach $|\zeta_1|<1.43\times10^{-3}$~TeV$^{-4}$ and
$|\zeta_2|<2.99\times10^{-3}$~TeV$^{-4}$, while the corresponding
$3\sigma$ ($5\sigma$) evidence (discovery) reaches are $1.90\times10^{-3}$
($2.55\times10^{-3}$)~TeV$^{-4}$ for $\zeta_1$ and $3.98\times10^{-3}$
($5.34\times10^{-3}$)~TeV$^{-4}$ for $\zeta_2$. These limits are more
than two orders of magnitude stronger than those obtained in p-Pb
collisions, owing to the combination of the multi-TeV photon-photon
\cm\ energy reach and an integrated luminosity larger by almost six orders
of magnitude. 
Table~\ref{tab:pp_limits_HL_LHC} shows the impact on the anomalous 
$|\zeta_1|$ and $|\zeta_2|$ couplings limits of reducing the assumed PPS reconstruction efficiency 
from 100\% to 80\% per arm, in line with current PPS performance studies~\cite{CMS-DP-2024-008}. 
The resulting limits are approximately 15\% weaker, comparable to the effect of using the 
CL$_{s}$ method instead of the Asimov statistical treatment.

\begin{table}[htbp!]
\caption{Expected 95\% CL limits on $|\zeta_{1}|$ and $|\zeta_{2}|$ couplings ($\mathrm{TeV}^{-4}$) obtained in p-p UPCs at HL-LHC 
for the four combinations of selection and statistical treatment discussed in the text.
\label{tab:pp_limits_HL_LHC}}
\centering    
\begin{ruledtabular}
\begin{tabular}{clcc}
 & & \multicolumn{2}{c}{HL-LHC (14~TeV, 6~ab$^{-1}$)} \\
\cline{3-4}
\# & Method & $|\zeta_1|$ & $|\zeta_2|$ \\
\colrule
1 & $\langle\varepsilon\times A\rangle_\mathrm{PPS} = 100\%$, Asimov & $1.43\times10^{-3}$ & $2.99\times10^{-3}$ \\
2 & $\langle\varepsilon\times A\rangle_\mathrm{PPS} = 65\%$, Asimov & $1.62\times10^{-3}$ & $3.40\times10^{-3}$ \\
3 & $\langle\varepsilon\times A\rangle_\mathrm{PPS} = 100\%$, CL$_s$ & $1.63\times10^{-3}$ & $3.41\times10^{-3}$ \\
4 & $\langle\varepsilon\times A\rangle_\mathrm{PPS} = 65\%$, CL$_s$ & $1.85\times10^{-3}$ & $3.87\times10^{-3}$ \\
\end{tabular}
\end{ruledtabular}
\end{table}

\begin{figure}[htbp!]
    \centering
    \includegraphics[width=0.85\textwidth]{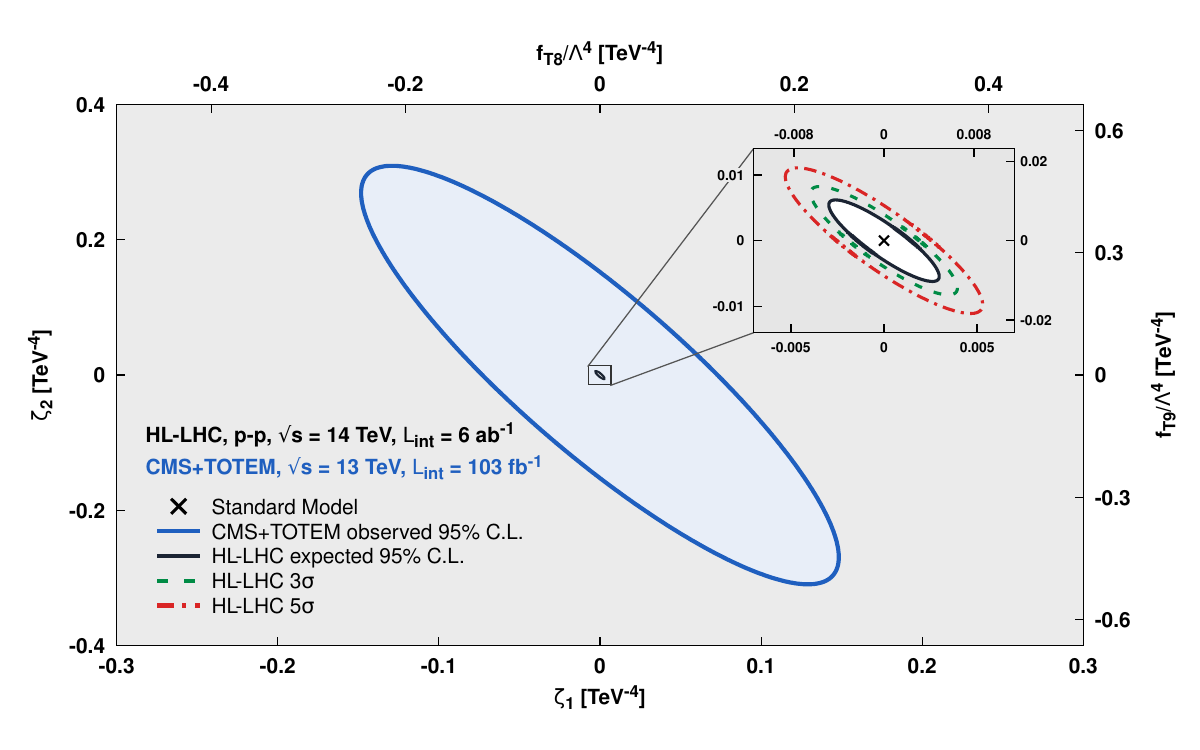}
    \caption{Expected bounds on the anomalous quartic gauge couplings in the $(\zeta_{1}, \zeta_{2})$ plane for exclusive diphoton production in p-p UPCs at HL-LHC. The solid dark curve shows the expected 95\% CL exclusion contour, while the green dashed and red dash-dotted curves show the $3\sigma$ (evidence) and $5\sigma$ (discovery) contours, respectively. The blue region displays the current CMS+TOTEM limits.}
    \label{fig:contour_pp_hllhc}
\end{figure}

The full two-dimensional results for p-p collisions are presented in Fig.~\ref{fig:contour_pp_hllhc}, 
which shows the expected $95\%$ CL exclusion contour, together with the $3\sigma$ evidence and 
$5\sigma$ discovery contours in the $(\zeta_1,\zeta_2)$ plane, compared to the current
best limits from CMS+TOTEM (blue area). The upper and right axes indicate the corresponding values of 
$f_{T8}/\Lambda^4$ and $f_{T9}/\Lambda^4$, respectively, obtained using Eq.~\eqref{eq:ft_zeta_relation}.
The projected limits represent a substantial improvement over the current bounds, 
with a sensitivity enhanced by a factor of approximately 50. As discussed in
Sec.~\ref{subsec:stat}, the contours are tilted ellipses elongated along
the direction $\zeta_1\zeta_2<0$, where a partial cancellation between
the $\zeta_1^2$, $\zeta_2^2$, and mixed terms reduces the aQGC
signal. Consequently, the allowed ranges of the couplings when both are
varied simultaneously are wider than the one-parameter limits. For instance, values of
$|\zeta_2|$ up to about $6\times10^{-3}$~TeV$^{-4}$ remain allowed at
$95\%$ CL for appropriate negative values of $\zeta_1$.

For all systems, the sensitivity to $\zeta_1$ is stronger than that to
$\zeta_2$ by a factor of $2.1$, as dictated by the relative
coefficients of the $\zeta_1^2$ and $\zeta_2^2$ terms in
Eq.~\eqref{eq:diff_xsec_aQGC}. These results indicate that the HL-LHC UPC 
program can provide strong constraints on anomalous
four-photon interactions, with p-p collisions with forward-proton
tagging offering the strongest projected sensitivity, while the
heavy-ion configurations, being limited by their photon-photon \cm\ energy
reach, play a complementary role.

\section{aQGC results at the FCC-hh}
\label{sec:FCC-hh}

\subsection{Event selection and cross sections}
\label{subsec:fcchh_selection}

The same analysis strategy described above for HL-LHC is applied to the three FCC-hh
collision configurations, whose beam parameters and integrated
luminosities are listed in Table~\ref{tab:system_summary}. The
substantially higher beam energies extend the photon-photon \cm\
energy reach to $\sqrt{s^{\max}_{\gaga}} \approx 1.2$, $16$, and $30$~TeV for Pb-Pb, p-Pb,
and p-p collisions, respectively, considerably increasing the sensitivity to the
energy-enhanced aQGC interactions.

The generator-level and limit-setting requirements are summarized in
Table~\ref{tab:fcchh_cut_table}. To exploit the larger kinematic reach,
the photon acceptance is extended to $|\eta^\gamma|<5.0$, and the
generator-level thresholds are raised to $\pT^\gamma>30$, $100$, and
$200$~GeV, together with $m_{\gaga}>100$, $500$, and $1000$~GeV,
for Pb-Pb, p-Pb, and p-p collisions, respectively. 
We note that the default calorimeter coverage of the FCC-hh detectors 
is expected to reach $|\eta|=6$ in reality, so the derived 
limits can be regarded as somewhat conservative.
For the limit setting, exactly two photons are required, with an
acoplanarity of $A_\phi^{\gaga}<0.01$ in Pb-Pb and p-Pb collisions and
$A_\phi^{\gaga}<0.004$ in p-p collisions. The final diphoton
invariant-mass thresholds are $m_{\gaga}>0.5$, $1$, and $6$~TeV for
Pb-Pb, p-Pb, and p-p collisions, respectively. In p-p collisions, both protons are additionally
required to be within the assumed forward-proton acceptance,
$0.04<\xi^{\pm}_{\gaga}<0.20$. These requirements restrict the
analysis to the high-energy part of the diphoton phase space, where the
aQGC contribution can be most effectively separated from the SM
backgrounds.

\begin{table}[htbp]
\centering
\caption{Generator-level and subsequent event-selection requirements for the analysis of exclusive $\gaga\to\gaga$ production in Pb-Pb, p-Pb, and p-p UPCs at FCC-hh. The event-level limit-setting procedure requires exactly two photons satisfying the specified diphoton low-acoplanarity and high-invariant-mass requirements, together with the listed proton tagging $\xi_{\gaga}^\pm$ cuts in the p-p case.
\label{tab:fcchh_cut_table}
}
\begin{ruledtabular}
\begin{tabular}{lccc}
Selection Type  & Pb-Pb (33.5~TeV) & p-Pb  (53.4~TeV) & p-p  (85~TeV)\\
\hline
\multirow{3}{*}{Generator level}
   & $\pT^{\gamma} > 30~\mathrm{GeV}$
   & $\pT^{\gamma} > 100~\mathrm{GeV}$
   & $\pT^{\gamma} > 200~\mathrm{GeV}$ \\
   & $|\eta^\gamma| < 5.0$
   & $|\eta^\gamma| < 5.0$
   & $|\eta^\gamma| < 5.0$ \\
   & $ \mgg > 100$ GeV
   & $ \mgg > 500$ GeV
   & $\mgg > 1000$ GeV \\
\hline
\multirow{4}{*}{Limit Setting}
   & $N_\gamma = 2$
   & $N_\gamma = 2$
   & $N_\gamma = 2$ \\
   & $A^{\gaga}_{\phi} < 0.01$
   & $A^{\gaga}_{\phi} < 0.01$
   & $A^{\gaga}_{\phi} < 0.004$\\
   & -
   & -
   & $ 0.04< \xi^{\pm}_{\gaga} < 0.20$ \\
   & $\mgg > 500$ GeV
   & $\mgg > 1000$ GeV
   & $\mgg > 6000$ GeV \\
\end{tabular}
\end{ruledtabular}
\end{table}

The cross sections after the generator-level requirements are given in
Table~\ref{tab:fcchh_production_table}. The larger \cm\ energy reach of the
FCC-hh allows considerably smaller benchmark couplings to be used than at the
HL-LHC, namely $\zeta_{1,2}=10^{-2}$, $10^{-3}$, and
$10^{-5}$~TeV$^{-4}$ for Pb-Pb, p-Pb, and p-p collisions,
respectively. As at the HL-LHC, the entries labeled (SM) contain only
the loop-induced LbL contribution. With the integrated luminosities of
Table~\ref{tab:system_summary}, the generator-level SM cross sections
correspond to about $18$, $0.8$, and $360$ events in Pb-Pb, p-Pb,
and p-p collisions, respectively. In p-p collisions, the CEP
$gg\to\gaga$ cross section above $1$~TeV is about $600$ times
smaller than the LbL one, confirming the strong
suppression of this background at high diphoton masses.

\begin{table}[htbp]
\centering
\caption{Generator-level cross sections for exclusive $\gaga\to\gaga$ production
in Pb-Pb, p-Pb, and p-p UPCs at the FCC-hh
for the anomalous-coupling benchmark points and for the SM
LbL contribution. 
\label{tab:fcchh_production_table}}

\begin{ruledtabular}
\begin{tabular}{clc}
Colliding System  & Exclusive diphoton process  & Gen-level cross section [pb] \\
\hline
\multirow{4}{*}{Pb-Pb, $\sqrtsnn = 33.5$~TeV}
   & $\gaga\to\gaga$ (SM)  & 167 \\
   & $\gaga\to\gaga$ $(\zeta_1,\zeta_2)=(0.01,\,0.0)$~TeV$^{-4}$ & 14.1 \\
   & $\gaga\to\gaga$ $(\zeta_1,\zeta_2)=(0.0,\,0.01)$~TeV$^{-4}$ & 3.23 \\
   & $\gaga\to\gaga$ $(\zeta_1,\zeta_2)=(0.01,\,0.01)$~TeV$^{-4}$ & 29.0  \\
\hline
\multirow{4}{*}{p-Pb, $\sqrtsnn = 53.4$~TeV}
   & $\gaga\to\gaga$ (SM) & $0.0292$ \\
   & $\gaga\to\gaga$ $(\zeta_1,\zeta_2)=(10^{-3},\,0.0)$~TeV$^{-4}$  & $0.338$ \\
   & $\gaga\to\gaga$ $(\zeta_1,\zeta_2)=(0.0,\,10^{-3})$~TeV$^{-4}$ & $0.0775$ \\
   & $\gaga\to\gaga$ $(\zeta_1,\zeta_2)=(10^{-3},\,10^{-3})$~TeV$^{-4}$  & $0.697$ \\
\hline
\multirow{5}{*}{p-p, $\sqrts = 85$~TeV}
   & $\gaga\to\gaga$ (SM)  & $1.20\times10^{-5}$ \\
   & $gg\to\gaga$ (CEP) &  $1.95\times10^{-8}$\\
   & $\gaga\to\gaga$ $(\zeta_1,\zeta_2)=(10^{-5},\,0.0)$~TeV$^{-4}$              & $3.76\times10^{-5}$ \\
   & $\gaga\to\gaga$ $(\zeta_1,\zeta_2)=(0.0,\,10^{-5})$~TeV$^{-4}$              & $8.62\times10^{-6}$ \\
   & $\gaga\to\gaga$ $(\zeta_1,\zeta_2)=(10^{-5},\,10^{-5})$~TeV$^{-4}$    & $7.76\times10^{-5}$ \\

\end{tabular}
\end{ruledtabular}
\end{table}

\subsection{Kinematic distributions}
\label{subsec:fcchh_kinematics}

\begin{figure*}[htbp]
    \centering
    \includegraphics[width=0.32\textwidth]{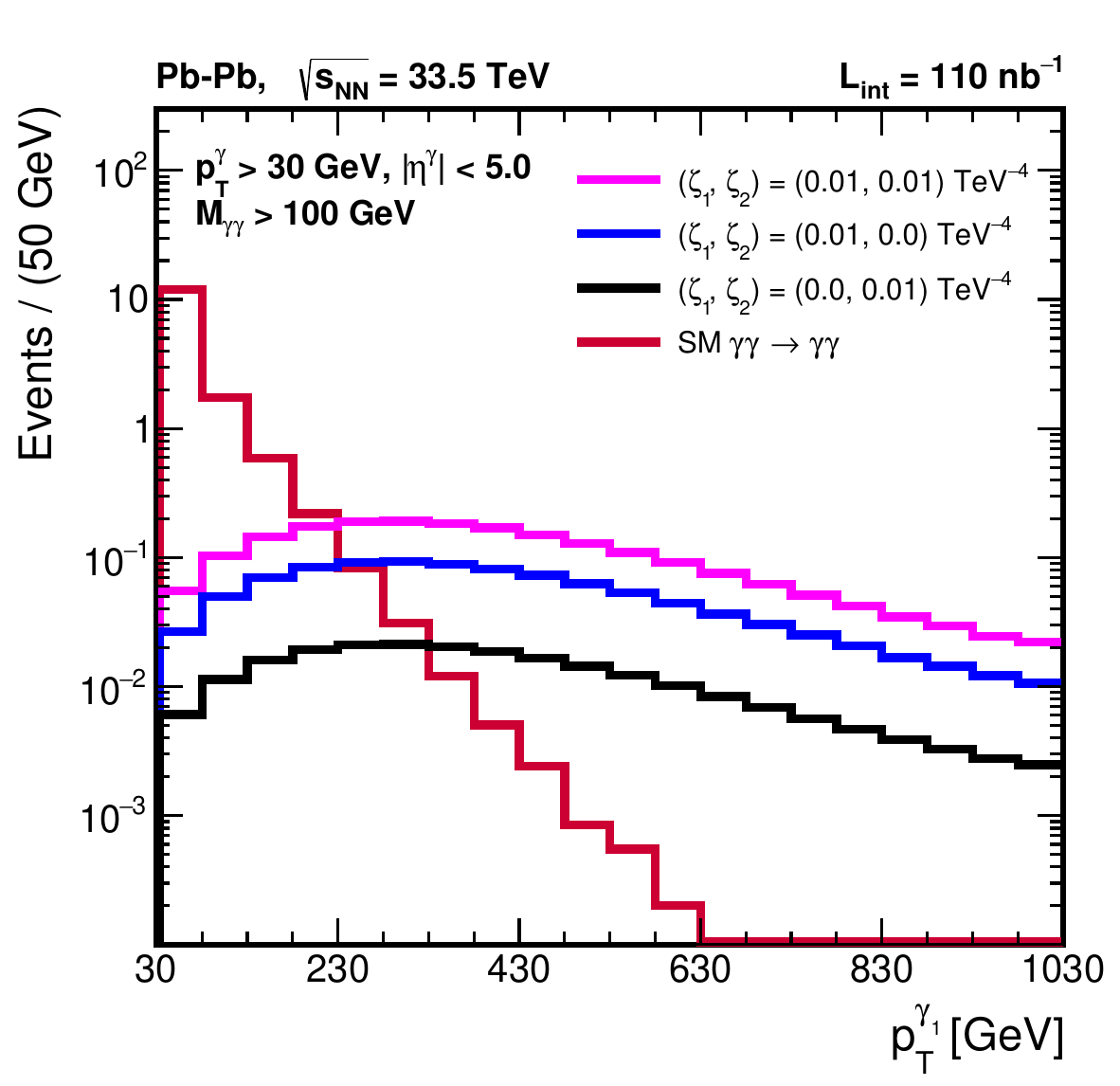}\hfill
    \includegraphics[width=0.32\textwidth]{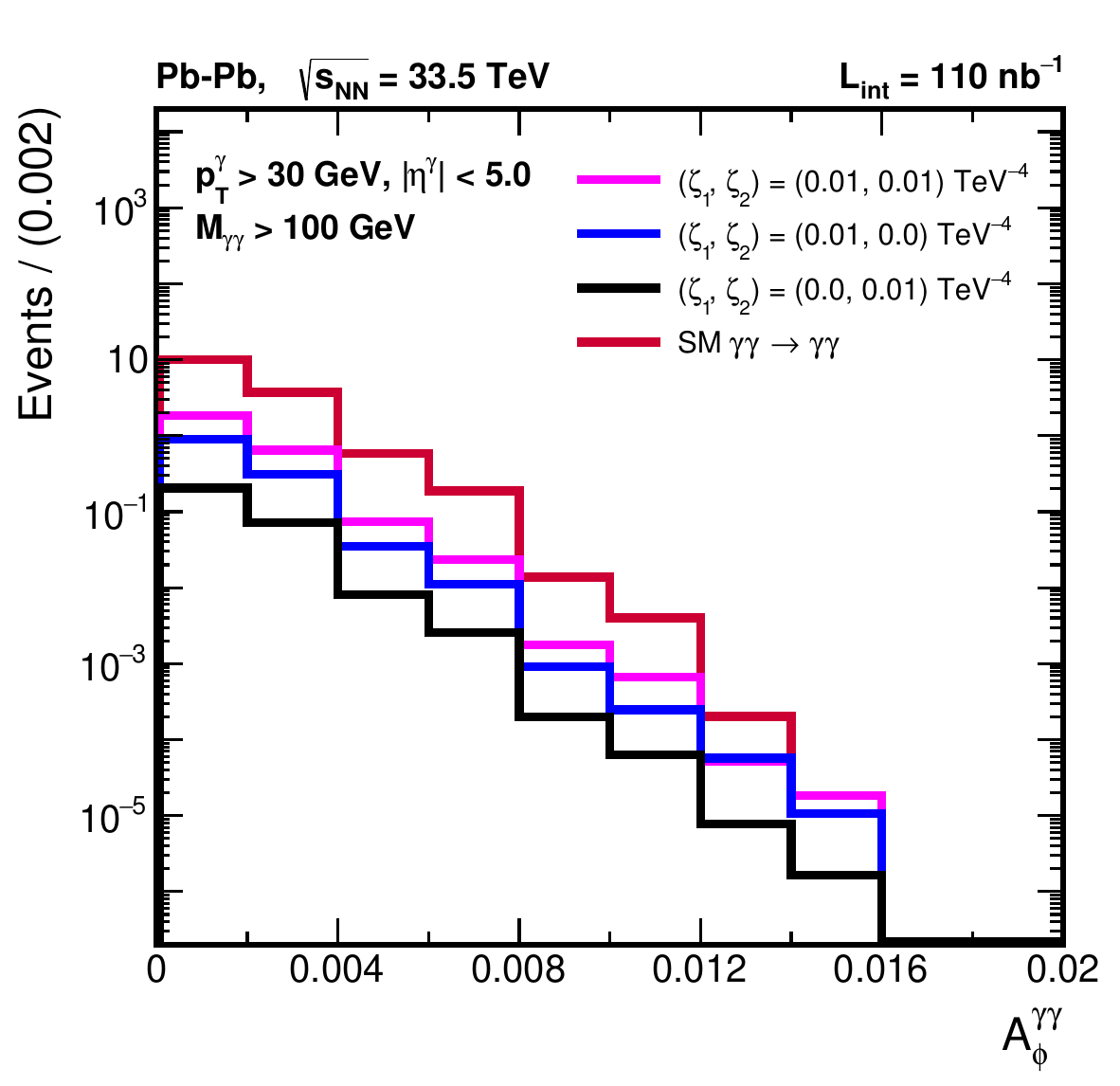}
    \includegraphics[width=0.32\textwidth]{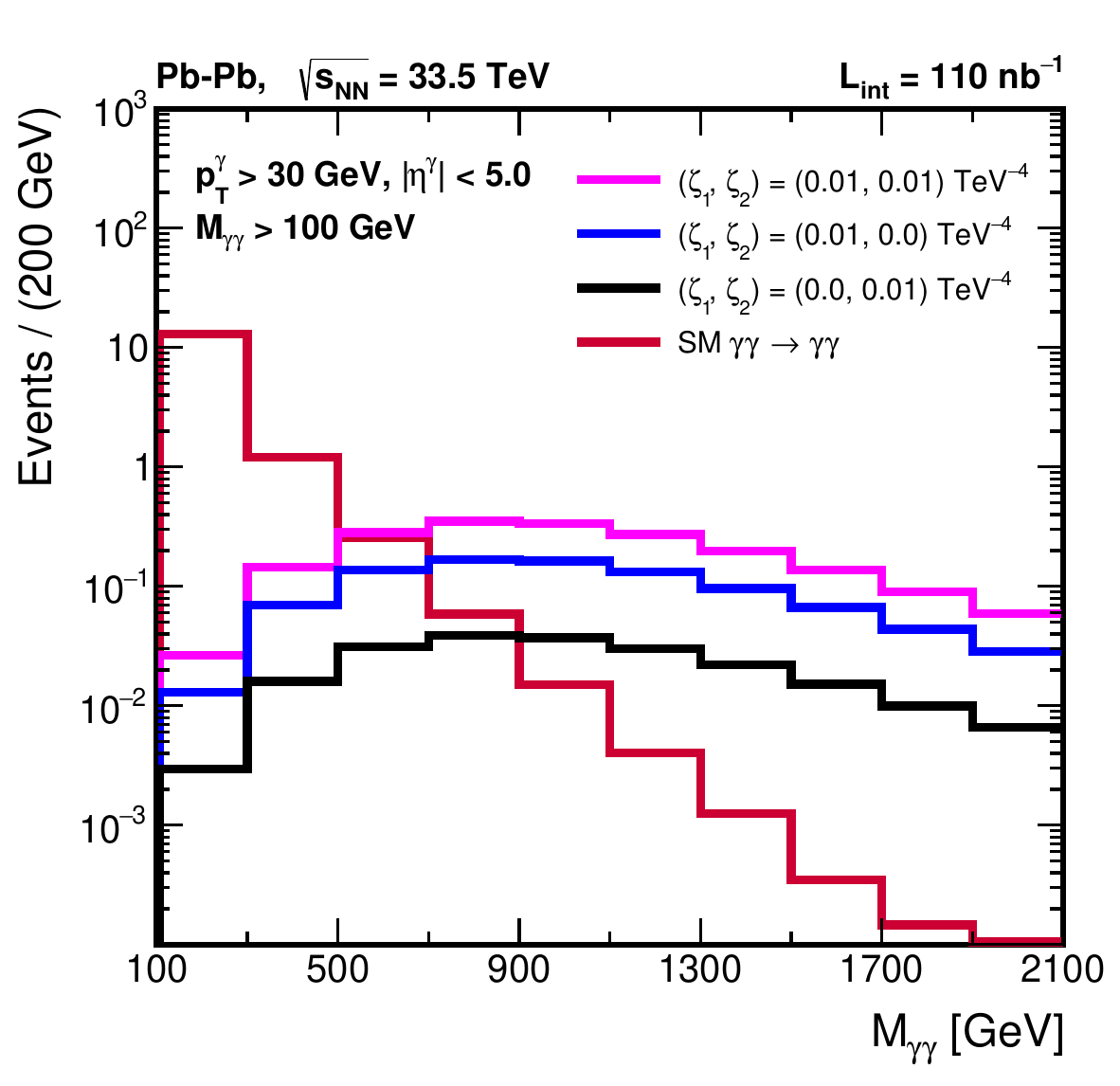}
    \caption{Kinematic distributions of the leading-photon transverse momentum,
    $\pT^{\gamma_1}$ (left), the diphoton acoplanarity, $A_{\phi}^{\gaga}$
    (centre), and the diphoton invariant mass, $m_{\gaga}$ (right), for the
    exclusive $\gaga\rightarrow\gaga$ process in Pb-Pb UPCs at the
    FCC-hh ($\sqrtsnn = 33.5$~TeV, $\LumiInt = 110$~nb$^{-1}$). The
    distributions are obtained after applying the generator-level requirements
    listed in Table~\ref{tab:fcchh_cut_table}. The red curves represent the
    loop-induced SM LbL contribution, while the blue, black, and magenta curves correspond 
    to the benchmark $\zeta_1$, $\zeta_2$, and $\zeta_1=\zeta_2$ anomalous-couplings, respectively.}
    \label{fig:fcchh_pbpb_kinematics}

\end{figure*}

\begin{figure*}[htbp]
    \centering
    \includegraphics[width=0.32\textwidth]{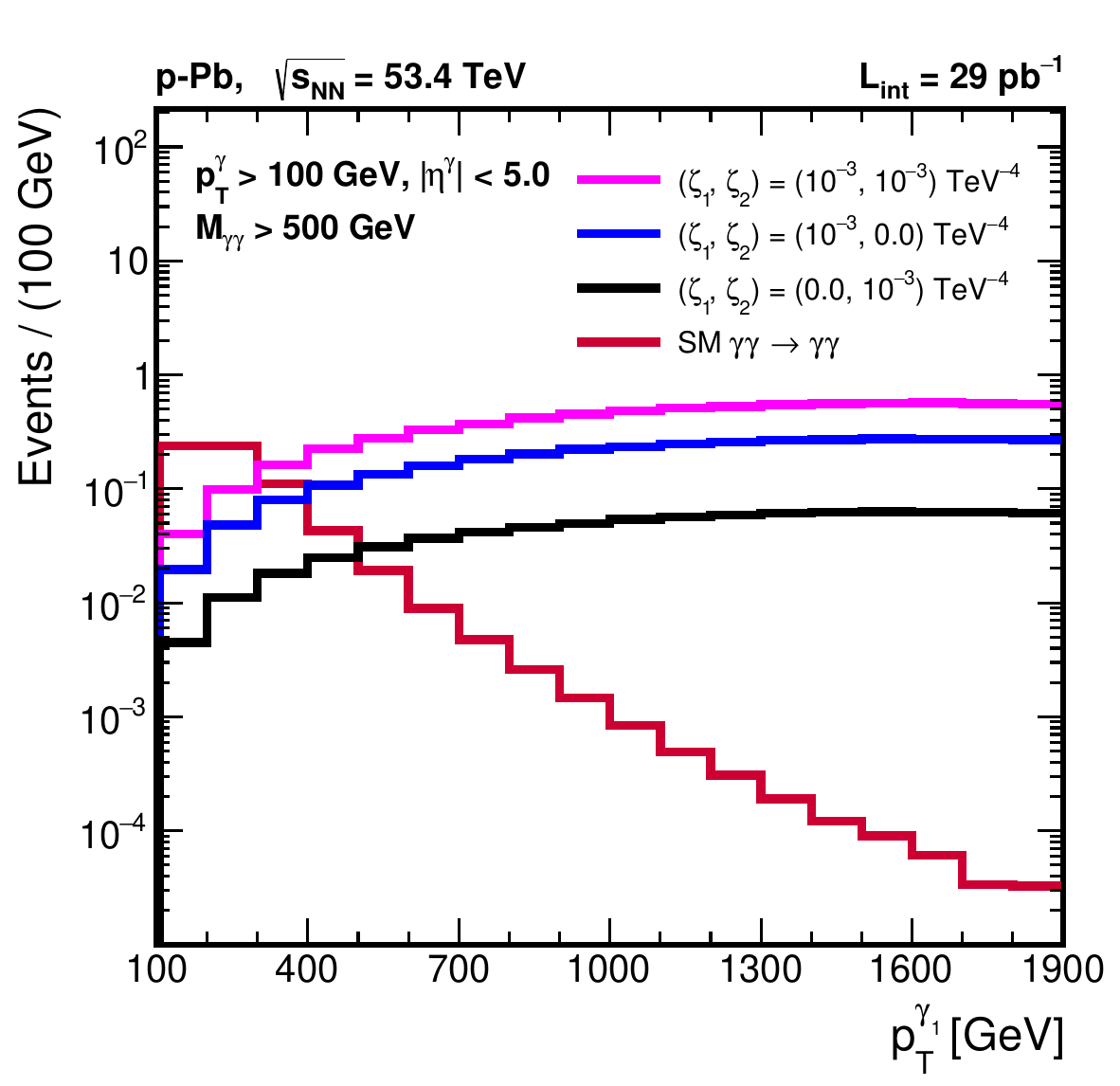}
    \includegraphics[width=0.32\textwidth]{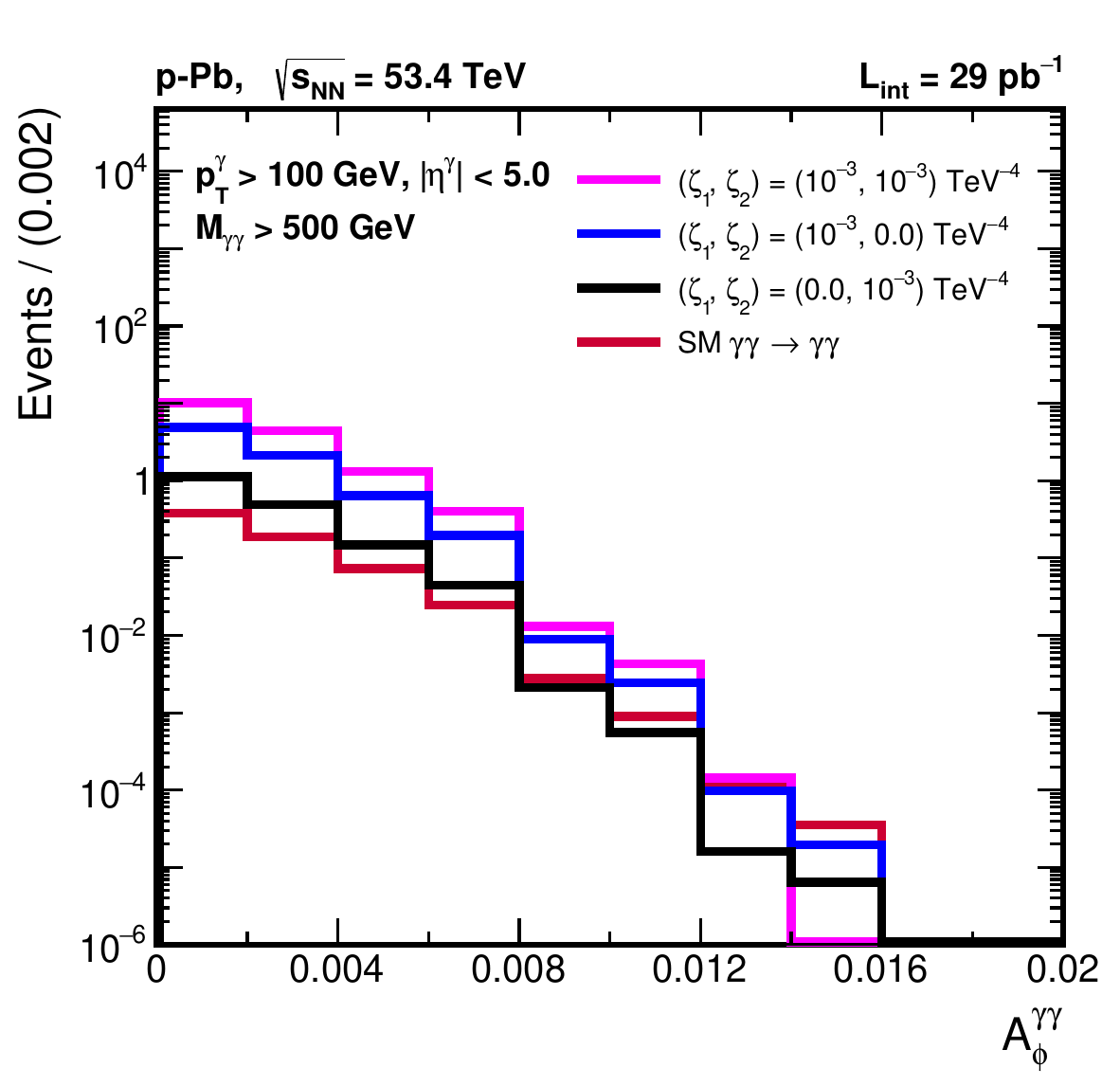}
    \includegraphics[width=0.32\textwidth]{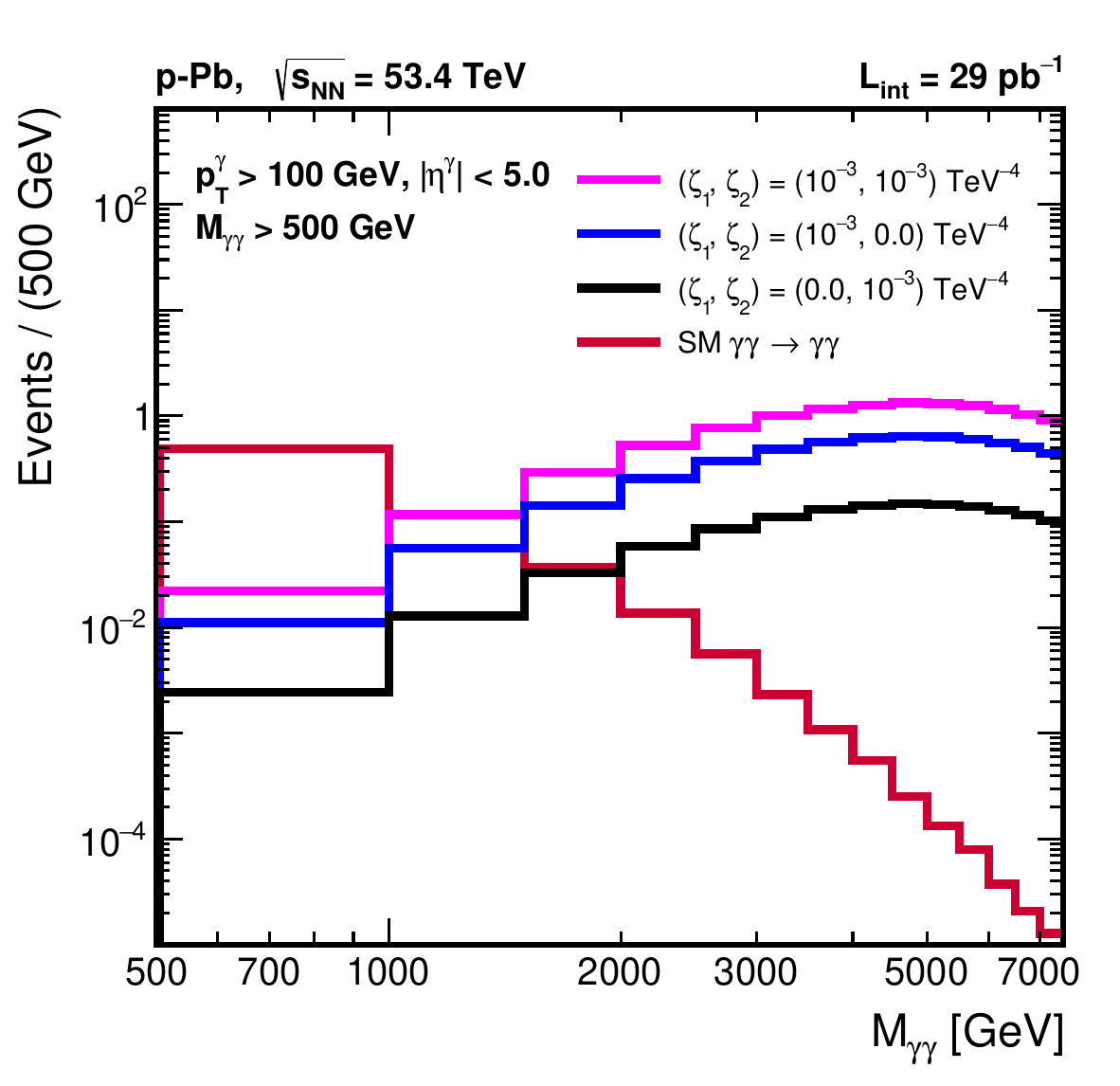}
    \caption{Kinematic distributions of the leading-photon transverse momentum,
    $\pT^{\gamma_1}$ (left), the diphoton acoplanarity, $A_{\phi}^{\gaga}$
    (centre), and the diphoton invariant mass, $m_{\gaga}$ (right), for the
    exclusive $\gaga\rightarrow\gaga$ process in p-Pb UPCs at the
    FCC-hh ($\sqrtsnn = 53.4$~TeV, $\LumiInt = 29$~pb$^{-1}$). The
    distributions are obtained after applying the generator-level requirements
    listed in Table~\ref{tab:fcchh_cut_table}. The red curves represent the
    loop-induced SM LbL contribution, while the blue, black, and magenta curves correspond 
    to the benchmark $\zeta_1$, $\zeta_2$, and $\zeta_1=\zeta_2$ anomalous-couplings, respectively.}
    \label{fig:fcchh_pPb_kinematics}

\end{figure*}

\begin{figure}[htbp]
    \centering
    \includegraphics[width=0.38\textwidth]{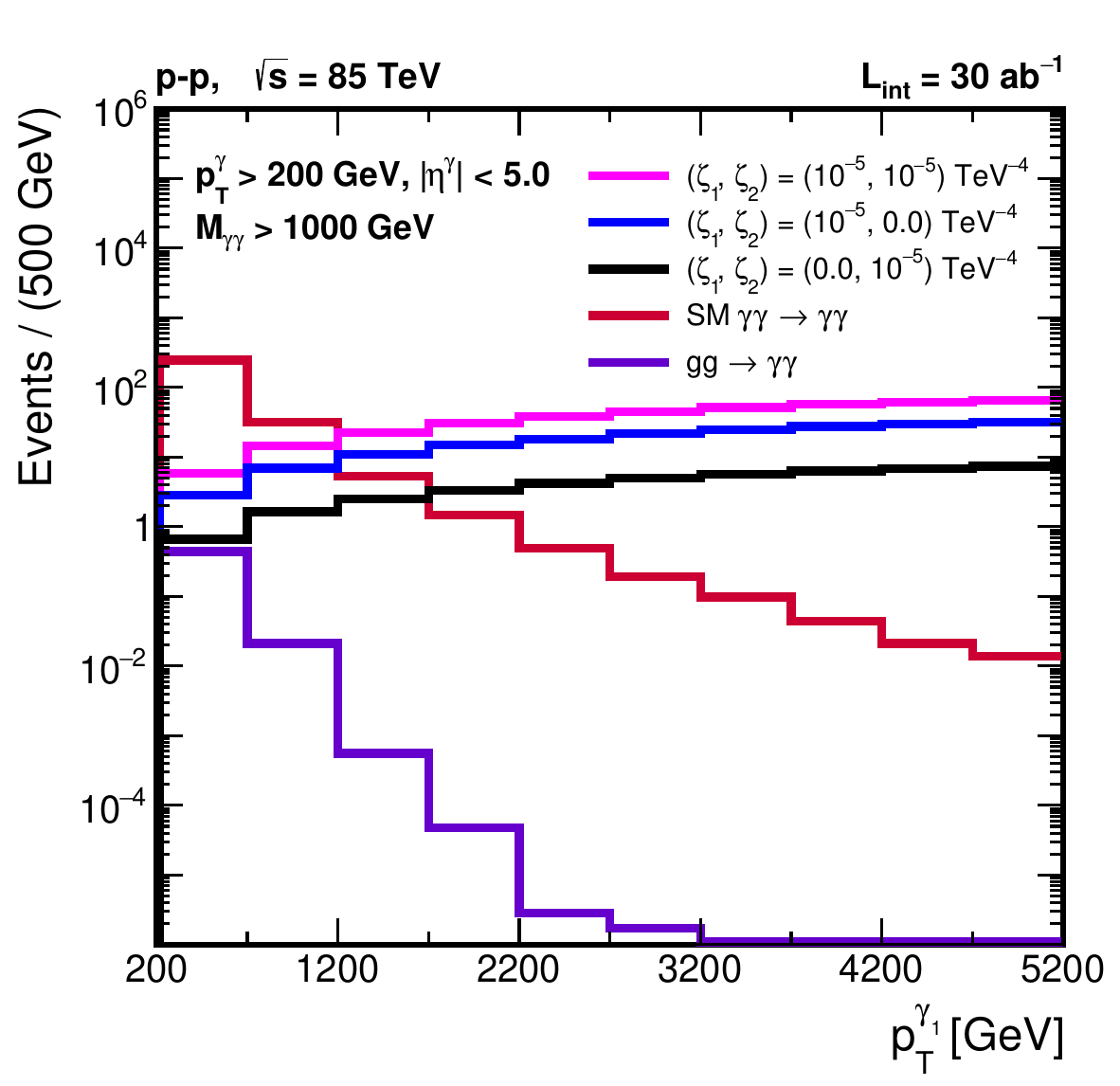}
    \includegraphics[width=0.38\textwidth]{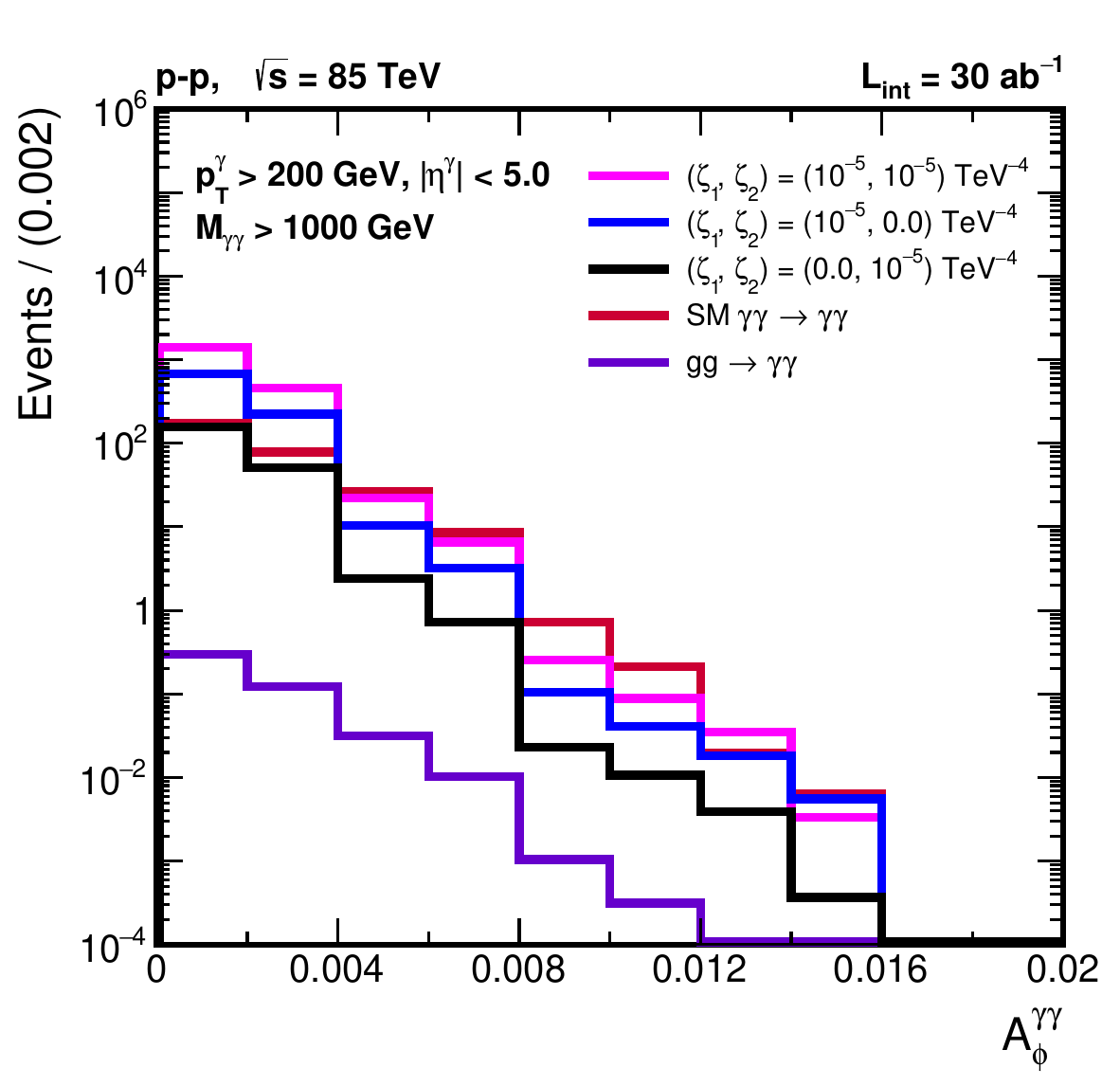}
    \includegraphics[width=0.38\textwidth]{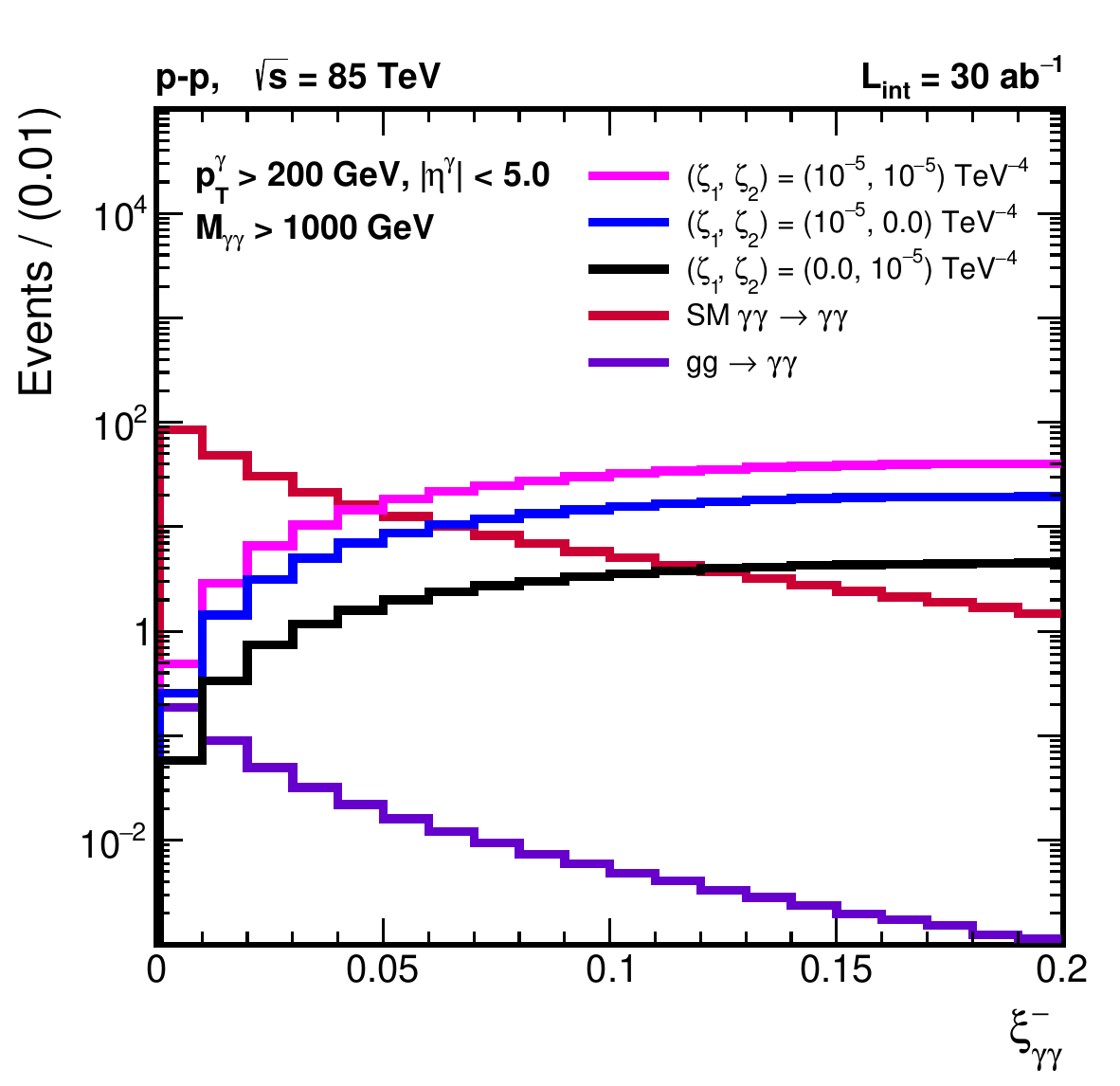}
    \includegraphics[width=0.38\textwidth]{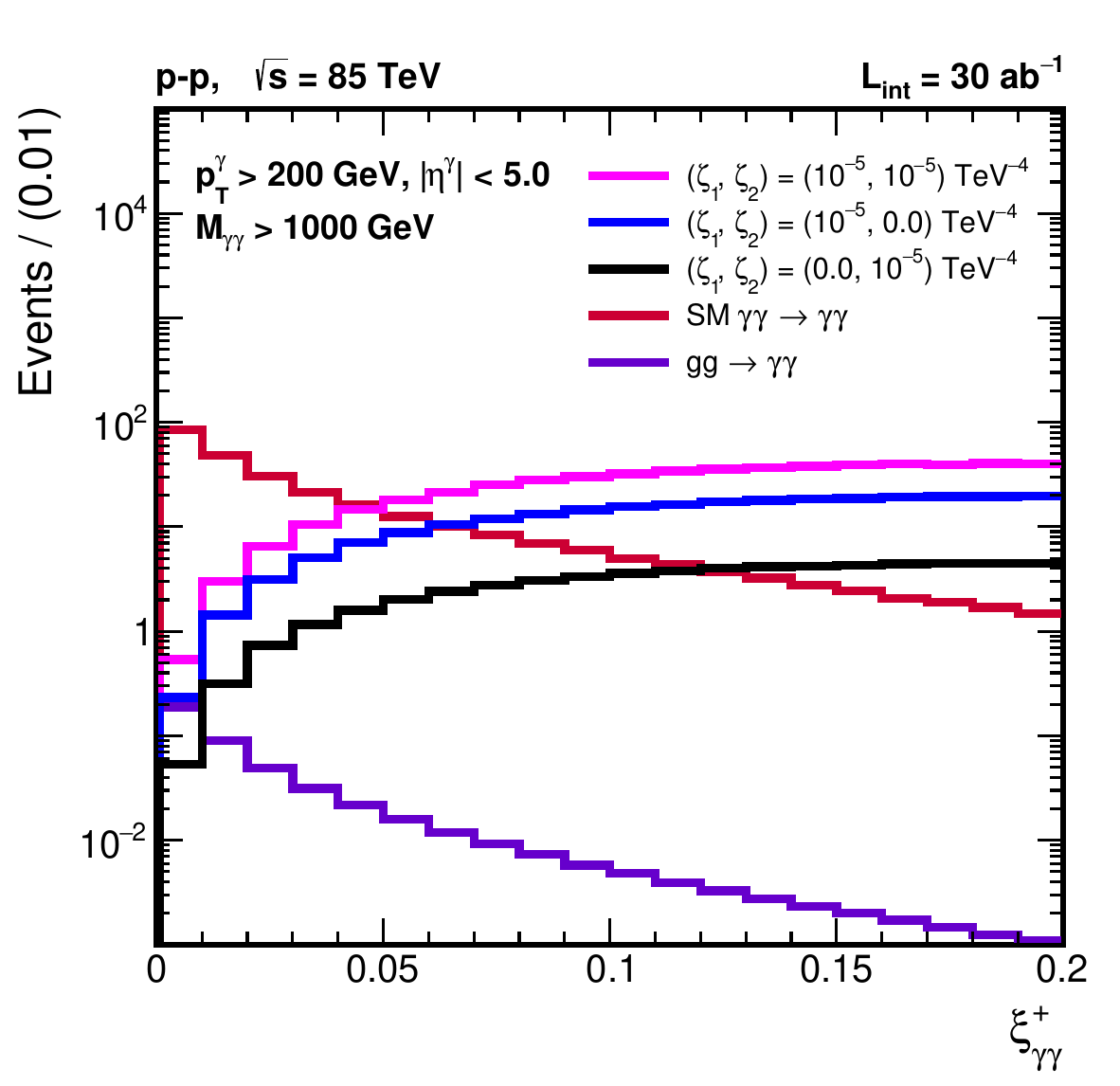}
\caption{Kinematic distributions for the single-photon $\pT^{\gamma}$,
acoplanarity $A^{\gaga}_{\phi}$, and the diphoton acceptance, $\xi^{\pm}_{\gaga}$ for the exclusive $\gaga\rightarrow\gaga$ and $gg\to\gaga$ process in p-p UPCs at the FCC-hh. 
The distributions are obtained after applying the generator-level requirements listed in Table~\ref{tab:fcchh_cut_table}. The red and violet curves show the SM backgrounds:
the loop-induced light-by-light scattering, $\gaga\rightarrow\gaga$,
and the central exclusive production, $gg\rightarrow\gaga$, respectively. while the blue, black, and magenta curves correspond 
to the benchmark $\zeta_1$, $\zeta_2$, and $\zeta_1=\zeta_2$ anomalous-couplings, respectively.}
    \label{fig:kinematic_pp_fcchh}
\end{figure}

\begin{figure}[htbp]
    \centering
    \includegraphics[width=0.38\textwidth]{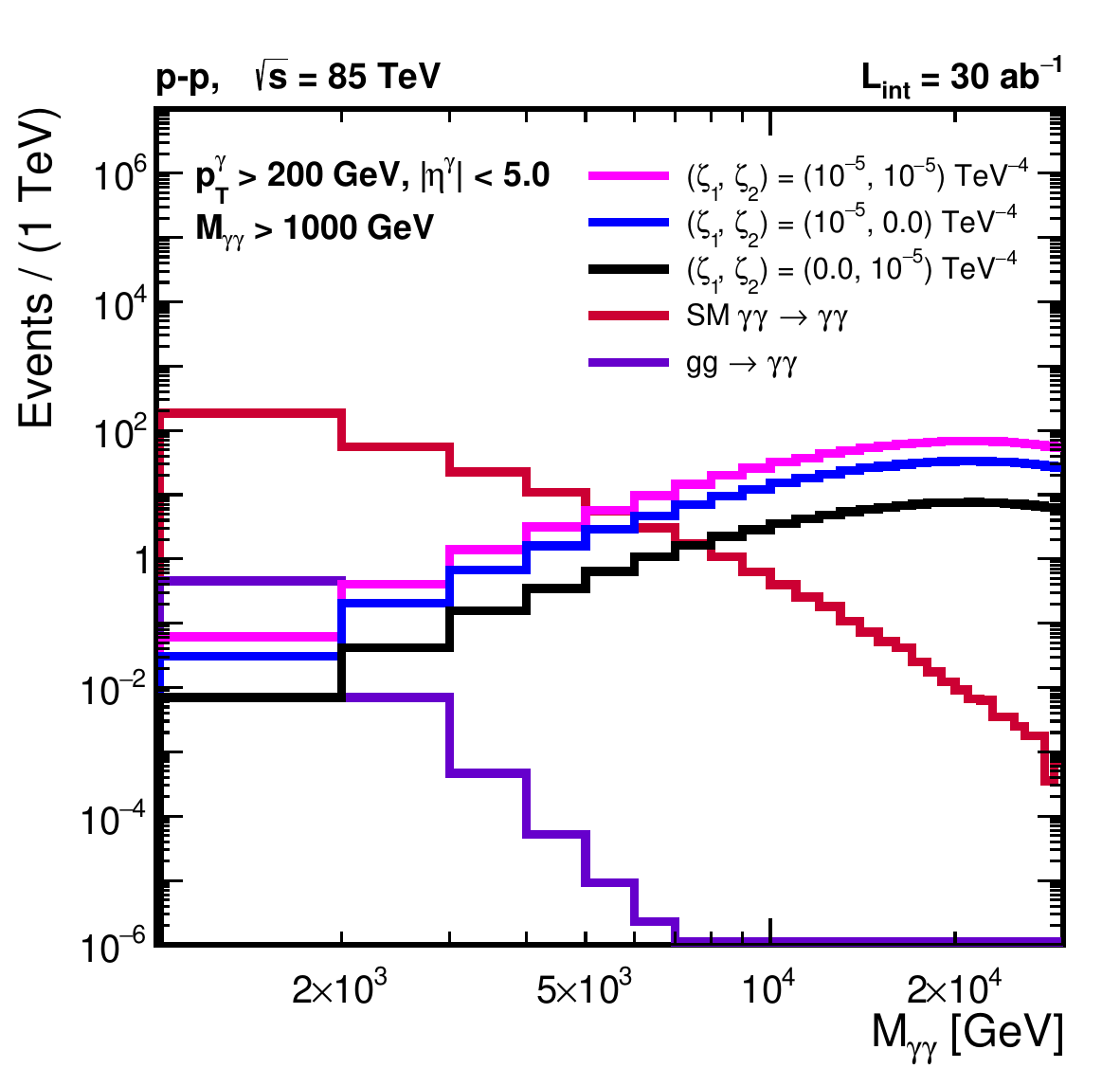}
    \includegraphics[width=0.38\textwidth]{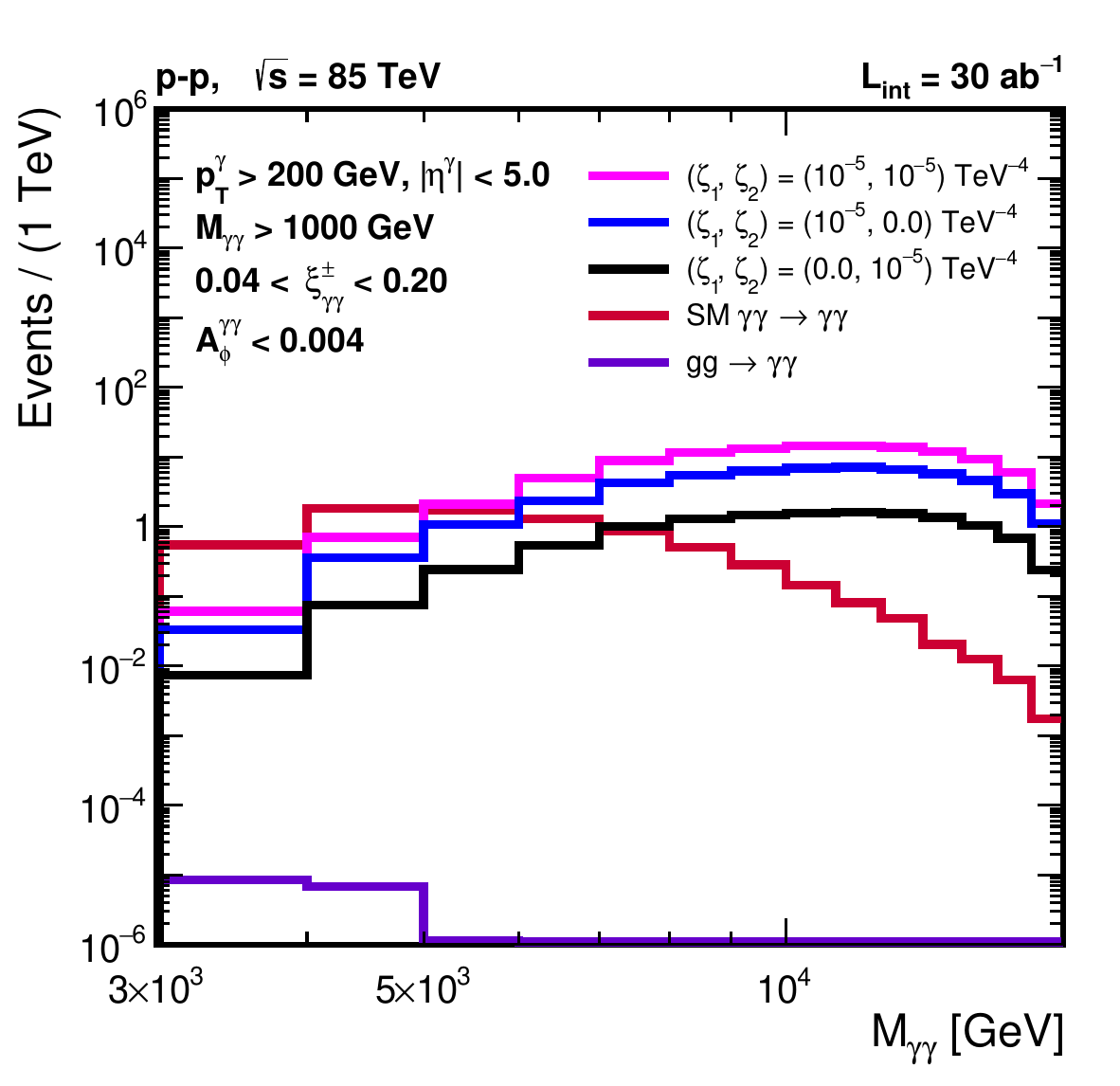}
    \caption{Diphoton invariant-mass distributions, $m_{\gaga}$, for the exclusive
$\gaga\rightarrow\gaga$ and $gg\rightarrow\gaga$ processes in
p-p collisions at the FCC-hh ($\sqrts = 85$~TeV, $\LumiInt = 30$~ab$^{-1}$).
The left panel shows the distributions after applying the generator-level
requirements listed in Table~\ref{tab:fcchh_cut_table}, while the right panel shows
them after additionally requiring both protons to be within the forward-proton
acceptance, $0.04 < \xi^{\pm}_{\gaga} < 0.20$, together with
$A_{\phi}^{\gaga} < 0.004$.}
    \label{fig:pp_fcchh_inv_mass_dist}
\end{figure}

The distributions of the leading-photon transverse momentum, the
diphoton acoplanarity and invariant mass for Pb-Pb and
p-Pb collisions at the FCC-hh are shown in
Figs.~\ref{fig:fcchh_pbpb_kinematics} and~\ref{fig:fcchh_pPb_kinematics},
respectively. The corresponding p-p distributions, including the
reconstructed $\xi^{\pm}_{\gaga}$, are displayed in
Fig.~\ref{fig:kinematic_pp_fcchh}, and the p-p invariant-mass spectra
before and after the forward-proton and acoplanarity requirements are
compared in Fig.~\ref{fig:pp_fcchh_inv_mass_dist}.


The qualitative features observed at the HL-LHC persist at the FCC-hh,
but over a much wider kinematic range. The SM LbL contribution is
concentrated at low $\pT^{\gamma_1}$ and $m_{\gaga}$ and falls
steeply with increasing energy, whereas the aQGC contributions
remain sizable up to the kinematic limit of each system. In Pb-Pb
collisions, the large coherent photon flux of the lead nuclei leads to
sizable event rates, but the $\gaga$ luminosity falls steeply
above about $1$~TeV. The aQGC contribution exceeds the SM cross section
above $m_{\gaga}\approx500$~GeV for the benchmark
$\zeta_1=10^{-2}$~TeV$^{-4}$, and becomes increasingly dominant towards
the upper end of the spectrum, where the SM background is strongly
suppressed. The p-Pb configuration
extends the invariant-mass reach to several TeV while retaining the
enhanced photon flux of the lead nucleus, thereby providing a broad
high-mass region in which the aQGC signal is essentially free of
SM background.

The largest separation between signal and background is obtained in
p-p collisions, where the diphoton invariant-mass spectrum extends into
the tens-of-TeV region. The forward-proton requirement
$0.04<\xi^{\pm}_{\gaga}<0.20$ selects the mass window
$3.4\lesssim m_{\gaga}\lesssim17$~TeV for centrally produced
systems (Fig.~\ref{fig:pp_fcchh_inv_mass_dist}, right). Within this
window, the CEP background is negligible, while the SM LbL contribution
falls steeply with increasing mass. For the benchmark
$\zeta_{1,2}=10^{-5}$~TeV$^{-4}$, the aQGC contribution exceeds the
SM yields above $m_{\gaga}\approx6$~TeV. The final requirement
$m_{\gaga}>6$~TeV therefore selects the region with the highest
signal-to-background ratio. Although the absolute event rates in p-p collisions are not the
largest among the three systems, the relative aQGC contribution in
the high-mass tail is much larger than in the heavy-ion
configurations. As at the HL-LHC, the shape differences between signal
and background, particularly in $m_{\gaga}$, provide the
discriminating power exploited in the statistical analysis.

\subsection{Expected sensitivities}
\label{subsec:fcchh_limits}

\begin{figure}[htbp!]
    \centering
    \includegraphics[width=0.8\textwidth]{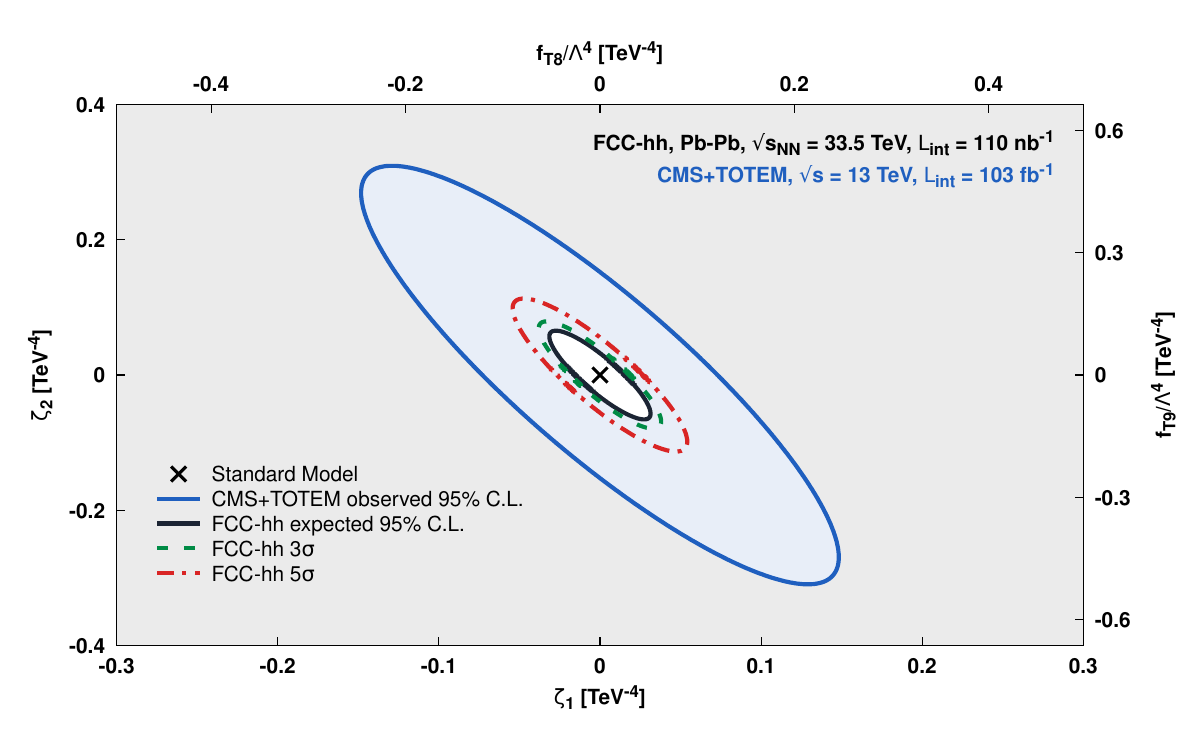}
    \caption{Expected sensitivity to the anomalous quartic gauge couplings in the $(\zeta_1,\zeta_2)$ plane for exclusive diphoton production in Pb-Pb ($\sqrtsnn = 33.5$~TeV, $\LumiInt = 110$~nb$^{-1}$) UPCs at the FCC-hh, compared to the present CMS+TOTEM limits (blue area). The top and right axes show the corresponding dimension-8 coefficients, $f_{T8}/\Lambda^4 = \zeta_1/c_W^4$ and $f_{T9}/\Lambda^4 = \zeta_2/c_W^4$.}
    \label{fig:contours_fcchh_pbpb}
\end{figure}

\begin{figure}[htbp!]
    \centering
    \includegraphics[width=0.8\textwidth]{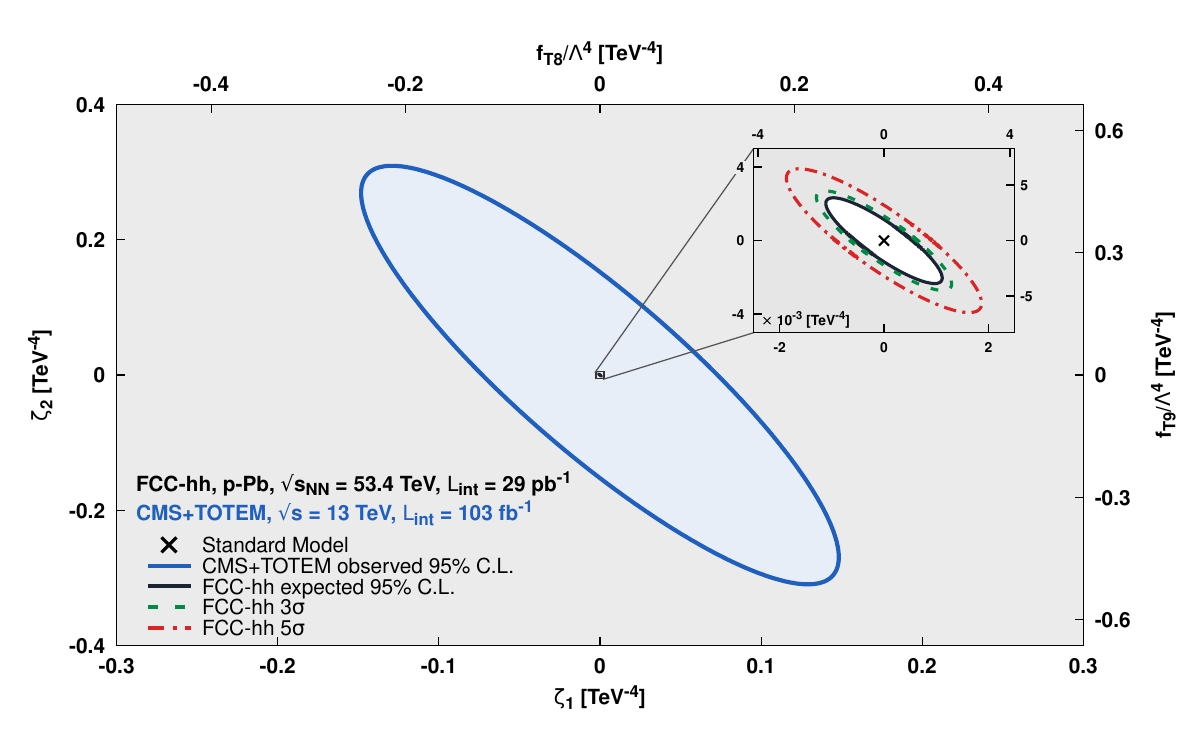}
    \caption{Expected sensitivity to the anomalous quartic gauge couplings in the $(\zeta_1,\zeta_2)$ plane for exclusive diphoton production in p-Pb ($\sqrtsnn = 53.4$~TeV, $\LumiInt = 29$~pb$^{-1}$) UPCs at the FCC-hh, compared to the present CMS+TOTEM limits (blue area). The top and right axes show the corresponding dimension-8 coefficients, $f_{T8}/\Lambda^4 = \zeta_1/c_W^4$ and $f_{T9}/\Lambda^4 = \zeta_2/c_W^4$.}
    \label{fig:contours_fcchh_pPb}
\end{figure}

\begin{figure}[htbp!]
    \centering
    \includegraphics[width=0.8\textwidth]{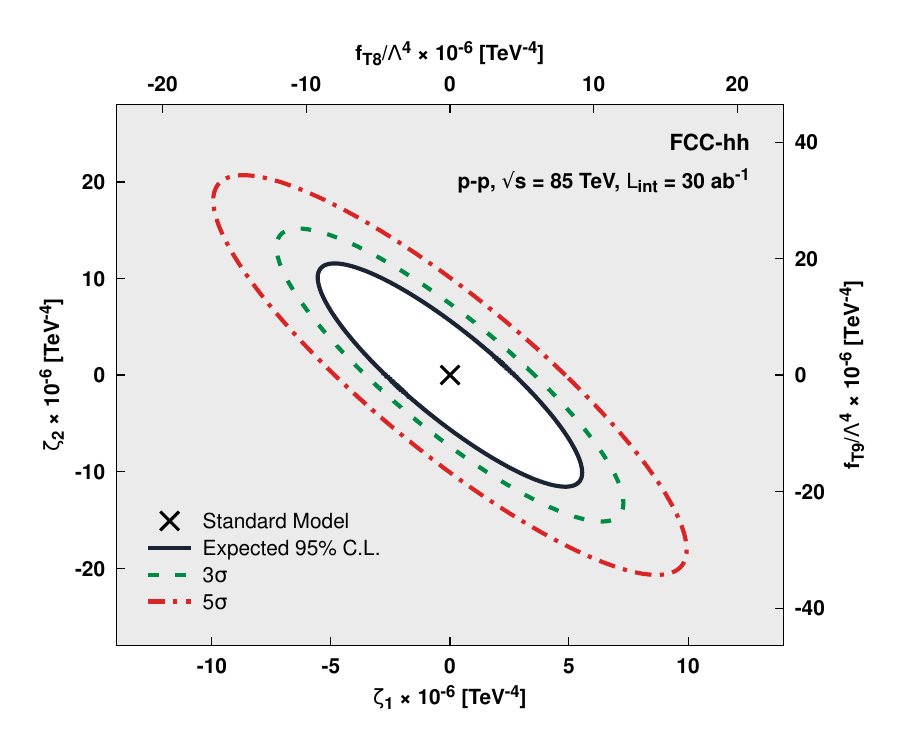}
    \caption{Expected sensitivity to the anomalous quartic gauge couplings in the $(\zeta_1,\zeta_2)$ plane for exclusive diphoton production in p-p ($\sqrts = 85$~TeV, $\LumiInt = 30$~ab$^{-1}$) UPCs at the FCC-hh. The top and right axes show the corresponding dimension-8 coefficients, $f_{T8}/\Lambda^4 = \zeta_1/c_W^4$ and $f_{T9}/\Lambda^4 = \zeta_2/c_W^4$.}
    \label{fig:contours_fcchh_pp}
\end{figure}

The expected two-dimensional sensitivities in the $(\zeta_1,\zeta_2)$ plane for the three FCC-hh configurations are shown in
Figs.~\ref{fig:contours_fcchh_pbpb} (Pb-Pb),\ref{fig:contours_fcchh_pPb} (p-Pb) \ref{fig:contours_fcchh_pp} (p-p), where the expected $95\%$ CL
exclusion contours are displayed together with the $3\sigma$ and
$5\sigma$ evidence/discovery contours. The upper and right axes give the
corresponding values of $f_{T8}/\Lambda^4$ and $f_{T9}/\Lambda^4$. As at
the HL-LHC, the contours are closed, tilted ellipses whose orientation
is determined by the operator structure of
Eq.~\eqref{eq:diff_xsec_aQGC}, while their size decreases
progressively from Pb-Pb to p-Pb and p-p collisions.
The achievable sensitivities in Pb-Pb UPCs are about a factor of five better than today's CMS+TOTEM limits in p-p collisions, whereas
p-Pb and, in particular, p-p collisions achieve much more stringent
aQGC bounds.

The precise one-parameter sensitivities are summarized in
Table~\ref{tab:fcchh_zeta_limits} for the three FCC-hh colliding systems. For Pb-Pb collisions at
$\sqrtsnn=33.5$~TeV with $\LumiInt=110$~nb$^{-1}$,
the expected $95\%$ CL limits are $|\zeta_1|<1.55\times10^{-2}$~TeV$^{-4}$
and $|\zeta_2|<3.23\times10^{-2}$~TeV$^{-4}$, an improvement by a factor
of about $500$ with respect to the HL-LHC Pb-Pb configuration. In this
case, the large coherent photon flux provides sizable event yields, but
the limited photon-photon \cm\ energy reach still results in the weakest
constraints among the three FCC-hh configurations. The p-Pb
configuration at $\sqrtsnn=53.4$~TeV with
$\LumiInt=29$~pb$^{-1}$ benefits from the extended
high-mass region and reaches $|\zeta_1|<5.50\times10^{-4}$~TeV$^{-4}$ and
$|\zeta_2|<1.15\times10^{-3}$~TeV$^{-4}$. The strongest constraints are
obtained in p-p collisions at $\sqrts=85$~TeV with
$\LumiInt=30$~ab$^{-1}$, for which the expected $95\%$ CL
limits are $|\zeta_1|<2.71\times10^{-6}$~TeV$^{-4}$ and
$|\zeta_2|<5.64\times10^{-6}$~TeV$^{-4}$, with $3\sigma$ ($5\sigma$)
evidence (discovery) reaches of $3.55\times10^{-6}$ ($4.85\times10^{-6}$)~TeV$^{-4}$
and $7.40\times10^{-6}$ ($1.01\times10^{-5}$)~TeV$^{-4}$, respectively.
The FCC-hh p-p configuration thus improves the sensitivity by almost
four orders of magnitude relative to the FCC-hh Pb-Pb configuration
and by a factor of about $500$ relative to the HL-LHC p-p
configuration. As expected from Eq.~\eqref{eq:diff_xsec_aQGC}, the
sensitivity to $\zeta_2$ is weaker than that to $\zeta_1$ by a factor
of $2.1$ in all cases.

\begin{table}[htbp!]
\centering
 \caption{Expected sensitivities on the anomalous neutral quartic gauge couplings $\zeta_{1}$ and $\zeta_{2}$ [TeV$^{-4}$] from LbL scattering, in Pb-Pb, p-Pb, and p-p UPCs at the FCC-hh, for the indicated nucleon-nucleon \cm\ energies ($\sqrtsnn$) and integrated luminosities ($\LumiInt$).}
\label{tab:fcchh_zeta_limits}
\begin{ruledtabular}
    \begin{tabular}{c c c c c c}
         Collision  & Parameters  & Couplings [TeV$^{-4}$]  & $3\sigma$  & $5\sigma$  & $95\%$ CL  \\
         \hline
          \multirow{2}{*}{Pb-Pb}  & $\sqrtsnn = 33.5$~TeV  & $(\zeta_1,\zeta_2)$  & $(1.87\times10^{-2},~0.0)$  & $(2.67\times10^{-2},~0.0)$  & $(1.55\times10^{-2},~0.0)$ \\
           & $\mathcal{L}_{\mathrm{int}} = 110$~nb$^{-1}$  & $(\zeta_1,\zeta_2)$ & $(0.0,~3.91\times10^{-2})$  & $(0.0,~5.58\times10^{-2})$  & $(0.0,~3.23\times10^{-2})$\\
         \hline
        \multirow{2}{*}{p-Pb}  & $\sqrtsnn = 53.4$~TeV  & $(\zeta_1,\zeta_2) $  & $(6.39\times10^{-4},~0.0)$  & $(9.24\times10^{-4},~0.0)$  & $(5.50\times10^{-4},~0.0)$ \\
          & $\mathcal{L}_{\mathrm{int}} = 29$~pb$^{-1}$  & $(\zeta_1,\zeta_2)$ & $(0.0,~1.34\times10^{-3})$  & $(0.0,~1.93\times10^{-3})$  & $(0.0,~1.15\times10^{-3})$\\
         \hline
          \multirow{2}{*}{p-p}  & $\sqrts = 85$~TeV  & $(\zeta_1,\zeta_2)$  & $(3.55\times10^{-6},~0.0)$  & $(4.85\times10^{-6},~0.0)$  & $(2.71\times10^{-6},~0.0)$ \\
          & $\mathcal{L}_{\mathrm{int}} = 30$~ab$^{-1}$  & $(\zeta_1,\zeta_2)$ & $(0.0,~7.40\times10^{-6})$  & $(0.0,~1.01\times10^{-5})$  & $(0.0,~5.64\times10^{-6})$\\
     \end{tabular}
\end{ruledtabular}
\end{table}

\begin{table}[hbpt!]
\caption{Expected $3\sigma$, $5\sigma$, and 95\% CL sensitivity reach on the dimension-8 aQGCs at the FCC-hh in LbL measurements at Pb-Pb, p-Pb, and p-p UPCs. The values in each
entry indicate the $3\sigma$ ($5\sigma$) [95\% CL]  sensitivities,
respectively. 
\label{tab:tensor_couplings_alllimits_nosys}}
\begin{ruledtabular}
\begin{tabular}{l|c|c|c}
Colliding System
 & Pb-Pb
 & p-Pb
 & p-p \\
\hline
\cm\ energy
 & $\sqrtsnn=33.5$ TeV
 & $\sqrtsnn=53.4$ TeV
 & $\sqrts=85$ TeV \\
 Integrated Luminosity
 &  $\LumiInt=110$ nb$^{-1}$
 &  $\LumiInt=29$ pb$^{-1}$
 &  $\LumiInt=30$ ab$^{-1}$ \\
\hline
Coefficient [TeV$^{-4}$]
 & $3\sigma\;(5\sigma)\;[95\%~\mathrm{CL}]$
 & $3\sigma\;(5\sigma)\;[95\%~\mathrm{CL}]$
 & $3\sigma\;(5\sigma)\;[95\%~\mathrm{CL}]$ \\
\hline

\makecell[l]{$f_{T0}/\Lambda^{4}$\\$f_{T1}/\Lambda^{4}$}
 & $3.76\;(5.36)\;[3.11]\times10^{-1}$
 & $1.28\;(1.85)\;[1.10]\times10^{-2}$
 & $7.13\;(9.73)\;[5.43]\times10^{-5}$
\\
\hline

$f_{T2}/\Lambda^{4}$
 & $7.85\;(11.2)\;[6.49]\times10^{-1}$
 & $2.68\;(3.87)\;[2.31]\times10^{-2}$
 & $1.48\;(2.03)\;[1.13]\times10^{-4}$
\\
\hline

\makecell[l]{$f_{T5}/\Lambda^{4}$\\$f_{T6}/\Lambda^{4}$}
 & $1.08\;(1.54)\;[0.893]\times10^{-1}$
 & $3.69\;(5.33)\;[3.17]\times10^{-3}$
 & $2.05\;(2.79)\;[1.56]\times10^{-5}$
\\
\hline

$f_{T7}/\Lambda^{4}$
 & $2.26\;(3.22)\;[1.87]\times10^{-1}$
 & $7.70\;(11.1)\;[6.63]\times10^{-3}$
 & $4.27\;(5.82)\;[3.25]\times10^{-5}$
\\
\hline

$f_{T8}/\Lambda^{4}$
 & $3.10\;(4.42)\;[2.57]\times10^{-2}$
 & $1.06\;(1.53)\;[0.912]\times10^{-3}$
 & $5.89\;(8.03)\;[4.49]\times10^{-6}$
\\
\hline

$f_{T9}/\Lambda^{4}$
 & $6.48\;(9.25)\;[5.36]\times10^{-2}$
 & $2.21\;(3.20)\;[1.90]\times10^{-3}$
 & $1.23\;(1.67)\;[0.934]\times10^{-5}$
\\
\end{tabular}
\end{ruledtabular}
\end{table}

The corresponding sensitivities to the dimension-8 coefficients
$f_{T,i}/\Lambda^4$, with $i=0,1,2,5,6,7,8,9$, obtained from
Eq.~\eqref{eq:zeta_fTi_general} assuming one nonzero coefficient at a
time, are listed in Table~\ref{tab:tensor_couplings_alllimits_nosys}.
Since $f_{T0}$ and $f_{T1}$, as well as $f_{T5}$ and $f_{T6}$,
contribute identically to the four-photon vertex, they are subject to
the same bounds. The strongest constraints are obtained for $f_{T8}$
and $f_{T9}$, which enter with the largest weight $c_W^4$, followed by
$f_{T5,6}$ and $f_{T7}$, weighted by $s_W^2c_W^2$, while the
coefficients $f_{T0,1,2}$, suppressed by the factor $s_W^4$, are the
least constrained. In p-p
collisions, the expected $95\%$ CL limits reach
$|f_{T8}/\Lambda^4|<4.49\times10^{-6}$~TeV$^{-4}$ and
$|f_{T9}/\Lambda^4|<9.34\times10^{-6}$~TeV$^{-4}$, and range from
$1.56\times10^{-5}$ to $1.13\times10^{-4}$~TeV$^{-4}$ for the remaining
coefficients. This translation provides a direct connection between the
present projections and constraints obtained in other channels using
the conventional dimension-8 operator basis.

It is also instructive to compare our results with other
phenomenological studies of anomalous quartic gauge couplings at the
FCC-hh. Reference~\cite{Inan:2025kmr} investigated
$\gaga\to\gaga$ production in Pb-Pb collisions at the
FCC-hh and obtained, for $m_{\gaga}>500$~GeV and without
systematic uncertainties, the $95\%$ CL bounds
$|f_{T8}/\Lambda^4|<0.060$~TeV$^{-4}$ and
$|f_{T9}/\Lambda^4|<0.13$~TeV$^{-4}$. For the same invariant-mass
threshold, our Pb-Pb projections,
$|f_{T8}/\Lambda^4|<2.57\times10^{-2}$~TeV$^{-4}$ and
$|f_{T9}/\Lambda^4|<5.36\times10^{-2}$~TeV$^{-4}$, are stronger by a
factor of about $2.3$--$2.4$. A direct numerical comparison should, however,
be made with caution, since the two analyses differ in several aspects.
Reference~\cite{Inan:2025kmr} assumes a $100$~TeV p-p FCC-hh and employs a
different EPA treatment of the nuclear photon spectrum, whereas the
present analysis uses the impact-parameter-dependent \gammaUPC\
ChFF photon fluxes  and the corresponding survival probability. In
addition, the collision energies, integrated luminosities, kinematic
requirements, detector treatment, and statistical procedures are not
identical. The comparison should therefore be regarded as a cross-check
of the expected sensitivity scale rather than as a one-to-one
reproduction of the quoted limits.

\section{Summary of the aQGC limits}
\label{sec:comparison}

The expected $95\%$ CL sensitivities obtained in this work for all
six configurations are summarized in
Table~\ref{tab:comparison_summary}, together with the improvement
factors relative to the CMS+TOTEM limits. At the HL-LHC, the p-p
configuration with $6$~ab$^{-1}$ yields
$|\zeta_1|<1.43\times10^{-3}$~TeV$^{-4}$ and
$|\zeta_2|<2.99\times10^{-3}$~TeV$^{-4}$, an improvement by a factor of
about $50$ for both couplings. Since the signal scales as $\zeta^2$, a purely statistical gain from
the larger data sample would improve the limits only as
$\LumiInt^{-1/4}$ in the background-dominated regime.
The main source of the improvement is therefore the higher photon-photon \cm\ energy reach combined with
the tighter selection, which allows the analysis to probe a region in
which the SM LbL background is strongly suppressed and the
energy-enhanced aQGC contribution dominates. The HL-LHC heavy-ion
configurations, in contrast, do not reach the sensitivity of the
existing p-p limits, with p-Pb collisions falling short by a factor of
about $3.5$ and Pb-Pb collisions by about two orders of magnitude.

\begin{table}[htbp!]
\centering
\caption{Summary of the expected one-parameter 95\% CL sensitivities
to $|\zeta_1|$ and $|\zeta_2|$ obtained in this work, and their ratios
to the current CMS+TOTEM limits, $|\zeta_1|<0.073$~TeV$^{-4}$ and
$|\zeta_2|<0.15$~TeV$^{-4}$~\cite{TOTEM:2023ewz}. Ratios larger than
unity indicate an improvement over the current limits.}
\label{tab:comparison_summary}
\begin{ruledtabular}
\begin{tabular}{llcccc}
Collider & System & $|\zeta_1|$ [TeV$^{-4}$] & $|\zeta_2|$ [TeV$^{-4}$]
 & $\zeta_1^\mathrm{CMS+TOTEM}/\zeta_1$ & $\zeta_2^\mathrm{CMS+TOTEM}/\zeta_2$ \\
\hline
\multirow{3}{*}{HL-LHC}
 & Pb-Pb & $8.03$ & $16.8$ & $9.1\times10^{-3}$ & $8.9\times10^{-3}$ \\
 & p-Pb  & $0.260$ & $0.543$ & $0.28$ & $0.28$ \\
 & p-p    & $1.43\times10^{-3}$ & $2.99\times10^{-3}$ & $51$ & $50$ \\
\hline
\multirow{3}{*}{FCC-hh}
 & Pb-Pb & $1.55\times10^{-2}$ & $3.23\times10^{-2}$ & $4.7$ & $4.6$ \\
 & p-Pb  & $5.50\times10^{-4}$ & $1.15\times10^{-3}$ & $1.3\times10^{2}$ & $1.3\times10^{2}$ \\
 & p-p    & $2.71\times10^{-6}$ & $5.64\times10^{-6}$ & $2.7\times10^{4}$ & $2.7\times10^{4}$ \\
\end{tabular}
\end{ruledtabular}
\end{table}

The FCC-hh projections extend this improvement considerably further.
All three FCC-hh configurations surpass the current limits, by
factors of about $5$ for Pb-Pb, $130$ for p-Pb, and $2.7\times10^{4}$
for p-p collisions. The comparison between the HL-LHC and FCC-hh projections
shows that, for each collision system, the increase in beam energy
alone improves the sensitivity by a factor of about $500$, illustrating
that the gain is driven primarily by the substantially larger
$\gaga$ invariant-mass reach. In p-p collisions at the FCC-hh, the
diphoton mass spectrum extends into the tens-of-TeV region, so that the
aQGC contribution is probed in a regime where the SM backgrounds
are strongly suppressed, leading to sensitivities at the
$\mathcal{O}(10^{-6})$~TeV$^{-4}$ level.

The present analysis extends previous phenomenological studies in
several respects. First, Pb-Pb, p-Pb, and p-p collisions are treated
within a common UPC framework at two collider energies, which
allows the roles of $\gamma$ flux, hadronic survival probabilities, photon-photon \cm\ energy reach, and integrated
luminosity to be disentangled. Second, the analysis includes the
transverse-momentum smearing of the incoming photons, a fast detector
simulation, and, for p-p collisions, the forward-proton acceptance and
the CEP background. Third, the sensitivity is evaluated directly in
terms of the four-photon couplings $\zeta_1$ and $\zeta_2$, including
their correlation, and is translated into bounds on the full set of
contributing coefficients $f_{T,i}/\Lambda^4$.

\section{Conclusions}
\label{sec:conclusions}

We have investigated the sensitivity of exclusive light-by-light (LbL) scattering,
$\gaga\to\gaga$, in Pb-Pb, p-Pb, and p-p ultraperipheral collisions (UPCs) at the CERN 
HL-LHC and FCC-hh to anomalous neutral quartic
gauge couplings (aQGCs). Possible deviations from the SM due to new heavy 
degrees of freedom are parametrized as virtual corrections to the LbL box 
through two dimension-8 effective four-photon couplings, $\zeta_1$ and $\zeta_2$. 
The resulting constraints are also translated into bounds on the conventional coefficients $f_{T,i}/\Lambda^4$.
The aQGC interaction has been implemented in
\mgshort\ through a \textsc{FeynRules}-generated UFO
model, and the photon fluxes have been computed with the
\gammaUPC\ framework using the charge form factor,
including their impact-parameter dependence, and the hadronic survival
probabilities. The SM LbL background and the aQGC signal have been
treated consistently within the same framework. In addition, for p-p
collisions, the central exclusive production (CEP) 
$gg\to\gaga$ background, computed with \superchic, has also been
included. The simulation chain accounts for the transverse momenta of
the incoming photons through $k_T$ smearing and for HL-LHC and
FCC-hh detector effects through the parametrized \delphes\ response.

The diphoton invariant mass has been identified as the most powerful
discriminating observable for aQGC searches. In all collision systems, the SM LbL
contribution falls steeply with increasing $m_{\gaga}$, whereas
the aQGC contribution, whose cross section grows as $s^3$,
dominates in the high-mass region. Tight diphoton acoplanarity requirements
preserve the LbL and aQGCs signals while suppressing any nonexclusive backgrounds.
In p-p collisions, the detection of the forward protons further enables measurements 
under high-pileup conditions while restricting the analysis to the multi-TeV region, where sensitivity is maximal.

At the HL-LHC, the expected $95\%$ CL limits are
$|\zeta_1|<8.03$ ($0.260$)~TeV$^{-4}$ and $|\zeta_2|<16.8$
($0.543$)~TeV$^{-4}$ for Pb-Pb (p-Pb) collisions. The p-p
configuration with forward-proton tagging provides the best
sensitivity, $|\zeta_1|<1.43\times10^{-3}$~TeV$^{-4}$ and
$|\zeta_2|<2.99\times10^{-3}$~TeV$^{-4}$, improving the current
CMS+TOTEM limits by a factor of about $50$. At the FCC-hh, the
sensitivities improve by a further factor of about $500$ in each
collision system, reaching $\mathcal{O}(10^{-2})$~TeV$^{-4}$ in Pb-Pb,
$\mathcal{O}(10^{-4}$--$10^{-3})$~TeV$^{-4}$ in p-Pb, and
$|\zeta_1|<2.71\times10^{-6}$~TeV$^{-4}$ and
$|\zeta_2|<5.64\times10^{-6}$~TeV$^{-4}$ in p-p collisions, which
corresponds to an improvement of more than four orders of magnitude
with respect to the current limits. In all configurations, the
sensitivity to $\zeta_1$ is stronger than that to $\zeta_2$ by a factor
of $\sqrt{48/11}\simeq2.1$, and the two-dimensional contours exhibit a
characteristic correlation fixed by the operator structure of the
four-photon interaction.

Our results show that the sensitivity of UPCs to anomalous four-photon
interactions depends on the photon flux, the photon-photon energy
reach, and the integrated luminosity. Although Pb-Pb collisions
benefit from the largest coherent photon fluxes, the energy-enhanced
nature of the dimension-8 interactions makes the $\gaga$ 
\cm\ energy reach the most
important of these factors. Consequently, p-p collisions with
forward-proton tagging provide the most sensitive probe, and p-Pb
collisions represent an intermediate option. Exclusive LbL scattering
at the HL-LHC and, in particular, at the FCC-hh is therefore a highly
sensitive probe of anomalous neutral quartic gauge interactions.

\section*{Acknowledgements}
This work was supported by the Turkish Energy, Nuclear and Mineral
Research Agency (TENMAK), Grant No.~2025TENMAK(CERN)A5.H3.F2-05. The
numerical calculations reported in this paper were partially performed
at T\"{U}B\.{I}TAK ULAKB\.{I}M, High Performance and Grid Computing
Center (TRUBA resources). We also thank CERN for the computing resources used
in this work, in particular the lxplus interactive service, the
HTCondor batch system, and the EOS storage.

\input{main.bbl}

\end{document}

%% file: main.bbl
\providecommand{\href}[2]{#2}\begingroup\raggedright\endgroup